\PassOptionsToPackage{table}{xcolor}
\documentclass[prb,twocolumn,showpacs,superscriptaddress,floatfix]{revtex4-2}
\usepackage{graphicx}
\usepackage{bbm}
\PassOptionsToPackage{bookmarks=true, colorlinks=true, linkcolor=blue, urlcolor=blue, citecolor=blue, bookmarks=true, hyperindex=true}{hyperref}
\usepackage{amsmath,amssymb,amsfonts,mathrsfs,amsbsy,amsthm,physics}
\usepackage{bbm,bm}
\usepackage{graphicx}
\usepackage[inline]{enumitem}
\usepackage[normalem]{ulem}
\usepackage{comment}
\usepackage{float} 
\usepackage{tikz}

\usepackage{booktabs}
\usepackage{makecell}
\usepackage{xcolor}

\definecolor{RMTcolor}{RGB}{225,240,250}
\definecolor{SWAPcolor}{RGB}{252,236,215}
\definecolor{Specialcolor}{RGB}{238,232,247}
\definecolor{Refcolor}{RGB}{242,242,242}

\definecolor{purpleOne}{HTML}{C2C3DF}
\definecolor{purpleTwo}{HTML}{9B97C6}
\definecolor{purpleThree}{HTML}{776CB1}
\definecolor{purpleFour}{HTML}{5A3395}
\definecolor{purpleFive}{HTML}{3F007D}

\newcommand{\fullrowcolor}[1]{%
    \rowcolor{#1}[\dimexpr\tabcolsep+0.5pt\relax]
                    [\dimexpr\tabcolsep+0.5pt\relax]%
}

\usepackage{standalone,gensymb,tensor}
\usepackage[T1]{fontenc}
\usepackage{hyperref}
\usepackage{scalerel, physics}
\usepackage{wasysym}
\usepackage{comment}
\usepackage{graphicx}
\usepackage{mathtools}
\usepackage{soul}
\usepackage{xparse}
\usepackage{dsfont}
\usepackage{ifthen}
\usepackage{tensor}
\usepackage{tikz}
\usepackage{pgfplots}
\usepackage{tikz-network}
\usepackage{simplewick} 
\usepackage{ mathrsfs }

\usetikzlibrary{patterns,decorations.pathreplacing}
\theoremstyle{break}        

\theoremstyle{break}

\usepackage{color}
\definecolor{alessandrored}{RGB}{250, 153, 140}
\definecolor{OliveGreen}{RGB}{85,107,47}
\definecolor{NavyBlue}{RGB}{0,0,128}
\definecolor{alessandrogreen}{RGB}{17, 127, 35}
\definecolor{jonasgreen}{RGB}{81, 160, 37}
\usepackage{tensor}
\usepackage{xifthen}
\usepackage{xargs}

\definecolor{blue1}{RGB}{0, 0, 255}
\definecolor{blue2}{RGB}{0, 150, 255}
\definecolor{blue3}{RGB}{0, 71, 171}
\definecolor{blue4}{RGB}{100, 149, 237}
\definecolor{blue5}{RGB}{93, 63, 211}

\definecolor{red1}{RGB}{238, 75, 43}
\definecolor{red2}{RGB}{233, 116, 81}
\definecolor{red3}{RGB}{222, 49, 99}
\definecolor{red4}{RGB}{250, 160, 160}
\definecolor{red5}{RGB}{236, 88, 0}

\definecolor{green1}{RGB}{80, 180, 152}

\newcommandx{\fineq}[5][1=-.8ex,2=1,3=1,5=0]{
	\begin{tikzpicture}[baseline={([yshift=#1]current  bounding  box.center)}, scale = #2, every node/.style={scale = #3},rotate around={#5:(0,0)},every node/.style={transform shape}]
		#4
	\end{tikzpicture}
}

\definecolor{bertinired}{RGB}{232,102,102}
\definecolor{bertiniblue}{RGB}{101,147,245}
\definecolor{bertinigreyblue}{RGB}{101,147,245}
\definecolor{bertinigreyred}{RGB}{232,102,102}
\definecolor{bertinivioletc}{RGB}{45,130,60}
\definecolor{bertinigreen}{RGB}{166,218,149}
\definecolor{bertiniorange}{RGB}{255, 116, 23}
\definecolor{OliveGreen}{RGB}{85,107,47}
\definecolor{NavyBlue}{RGB}{0,0,128}
\definecolor{bertiniviolet}{RGB}{210,145,178}
\definecolor{bertinigrey1}{RGB}{98,98,98}
\definecolor{bertinigrey2}{RGB}{211,211,211}
\definecolor{bertinigrey3}{RGB}{192,192,192}
\definecolor{bertinigrey4}{RGB}{169,169,169}

\newcommandx{\tikzdiagup}{
	\tikz {\draw[thick] (0,0)--(0.15,0.15); \draw (0,0) rectangle (0.15,0.15);}
}

\newcommandx{\gatecross}[1][1=0.5]{
	\pgfmathparse{#1/2.0}
	\let\x\pgfmathresult
	\draw[thick] (-\x,-\x) -- (\x,\x);
	\draw[thick] (\x,-\x) -- (-\x,\x);
}
\newcommandx{\gatesqu}[2][1=0.25,2=]{
	\pgfmathparse{#1/2.0}
	\let\x\pgfmathresult
	\ifthenelse{\equal{#2}{}}{
		\draw[thick, fill=white, rounded corners=2pt] (-\x,\x) rectangle (\x,-\x);
	}{
		\draw[thick, fill=#2, rounded corners=2pt] (-\x,\x) rectangle (\x,-\x);
	}
}

\newcommandx{\gatemark}[2][1=0.075,2=tr]{
	\pgfmathparse{#1}
	\let\l\pgfmathresult
	\ifthenelse{\equal{#2}{topleft}}{
		\draw[thick] (0,\l) -- ++(-\l,0) --++ (0,-\l);
	}{}
	\ifthenelse{\equal{#2}{topright}}{
		\draw[thick] (0,\l) -- ++(\l,0) --++ (0,-\l);
	}{}
	
	\ifthenelse{\equal{#2}{bottomleft}}{
		\draw[thick] (0,-\l) -- ++(-\l,0) --++ (0,\l);
	}{}
	\ifthenelse{\equal{#2}{bottomright}}{
		\draw[thick] (0,-\l) -- ++(\l,0) --++ (0,\l);
	}{}
	
}

\newcommandx{\squaregate}[3][1=0,2=0,3=white]
{
	\begin{scope}[shift={(#1,#2)},rounded corners= 2pt]
		\draw[thick,fill=#3] (-.13,-.13) rectangle (.15,.15);
	\end{scope}
}

\newcommandx{\roundgate}[6][1=0,2=0,3=1,4=topright,5=white,6=-1]{
	\pgfmathparse{#3}
	\let\l\pgfmathresult
	\begin{scope}[shift={(#1,#2)}]
		\gatecross[\l]
			\pgfmathparse{\l/2.0}
		\let\s\pgfmathresult
		\gatesqu[\s][#5]
		\pgfmathparse{\l*0.15}
		\let\m\pgfmathresult
	\ifthenelse{\equal{#6}{-1}}{		\gatemark[\m][#4]
	}{	\node at ({0},{0}) {\scalebox{1.3}{$#6$}};}
\end{scope}
}

\newcommandx{\wcirc}[2]{\begin{scope}
		\draw[fill=white] (#1,#2) circle (0.15);	\end{scope}} 
\newcommandx{\wcircc}[2]{\begin{scope}
		\draw[fill=white] (#1,#2) circle (0.13);	\end{scope}} 
\newcommandx{\wsqr}[2]{\begin{scope}
		\draw[fill=white,shift={(#1,#2)}] (-.13,.13) rectangle (.13,-.13);	\end{scope}} 
\newcommandx{\wsqrr}[2]{\begin{scope}
		\draw[fill=white,shift={(#1,#2)}] (-.11,.11) rectangle (.11,-.11);	\end{scope}}
\newcommandx{\bcirc}[2]{\begin{scope}
		\draw[fill=black] (#1,#2) circle (0.15);	\end{scope}} 
\newcommandx{\thetastate}[4][1=0,2=0,3=1,4=]{
	\pgfmathparse{#3/2}
	\let\l\pgfmathresult
	\pgfmathparse{\l*0.15}
	\let\m\pgfmathresult
	\begin{scope}[shift={(#1,#2)}]
		\draw[thick] (0,0)--(\l,\l);
		\draw[thick] (0,0)--(-\l,\l);
		\ifthenelse{\equal{#4}{}}{
			\draw[fill=white] (0,0) circle (0.15);
		}{
			\draw[thick, fill=#4] (0,0) circle (0.15);
		}
	\end{scope}
}

\newcommandx{\thetastateflipped}[4][1=0,2=0,3=1,4=]{
	\pgfmathparse{#3/2}
	\let\l\pgfmathresult
	\pgfmathparse{\l*0.15}
	\let\m\pgfmathresult
	\begin{scope}[shift={(#1,#2)}]
		\draw[thick] (0,0)--(\l,-\l);
		\draw[thick] (0,0)--(-\l,-\l);
		\ifthenelse{\equal{#4}{}}{
			\draw[fill=white] (0,0) circle (0.15);
		}{
			\draw[thick, fill=#4] (0,0) circle (0.15);
		}
	\end{scope}
}

\newcommandx{\vertgate}[5][1=0,2=0,3=4,4=bertiniorange,5=topright]
{
	\begin{scope}[shift={(#1,#2)}]
		\ifthenelse{\equal{#3}{1}}{
			\roundgate[0][0][1][#5][#4]
		}{
			\foreach \n[evaluate=\n as \y using {2*\n-2}] in {1,...,#3}{
				\roundgate[0][\y][1][#5][#4]
			}
		}
	\end{scope}
}

\newcommandx{\tsfmatV}[8][1=0,2=0,3=l,4=4,5=tr,6=init,7=bertiniorange,8=topright]{
	\begin{scope}[shift={(#1,#2)}]
		\ifthenelse{\equal{#3}{l}}{
			\pgfmathsetmacro{\flag}{0}
		}{
			\pgfmathsetmacro{\flag}{1}
		}
		
		\foreach \y[evaluate=\y as \x using {mod(\y+\flag,2)}] in {1,...,#4}{
			\roundgate[\x][\y][1][#8][#7]
		}
		\ifthenelse{\equal{#5}{tr}}{
			\foreach \y[evaluate=\y as \x using {mod(\y+\flag,2)}] in {#4}{
				\draw [fill=white] (\x-0.5,\y+0.5) circle (0.15);
				\draw [fill=white] (\x+0.5,\y+0.5) circle (0.15);
			}
		}{}
		\ifthenelse{\equal{#6}{init}}{
			\thetastate[\flag][0][1][#7]
		}{}
	\end{scope}
}

\newcommandx{\leftriangle}[5][1=0,2=0,3=4,4=bertiniorange,5=topright]{
	\begin{scope}[shift={(#1,#2)}]
		\pgfmathsetmacro{\t}{#3}
		\pgfmathsetmacro{\steps}{ceil(\t/2)}
		\foreach \i[evaluate=\i as \x using -\t+2*\i-1, evaluate=\i as \ylim using \t-2*\i+2] in {1,...,\steps}{
			\foreach \y[evaluate=\y as \thisx using {\x+\y-1}] in {1,...,\ylim}{
				\roundgate[\thisx][\y][1][#5][#4]
			}
		}
	\end{scope}
}

\newcommandx{\rightriangle}[5][1=0,2=0,3=4,4=bertiniorange,5=topright]{
	\begin{scope}[shift={(#1,#2)}]
		\pgfmathsetmacro{\t}{#3}
		\pgfmathsetmacro{\steps}{ceil(\t/2)}
		\foreach \i[evaluate=\i as \x using -\t+2*\i-1, evaluate=\i as \ylim using \t-2*\i+2] in {1,...,\steps}{
			\foreach \y[evaluate=\y as \thisx using {-\x-\y+1}] in {1,...,\ylim}{
				\roundgate[\thisx][\y][1][#5][#4]
			}
		}
	\end{scope}
}

\newcommandx{\eigenVL}[8][1=0,2=0,3=l,4=5,5=tr,6=init,7=bertiniorange,8=topright]{
	\begin{scope}[shift={(#1,#2)}]
		\pgfmathsetmacro{\t}{#4}
		\leftriangle[0][0][\t][#7][#8]
		
		\ifthenelse{\equal{#6}{init}}{
			\drawinitstate[0][0][l][\t][#7]
		}{}
		
		\ifthenelse{\equal{#5}{tr}}{
			\draw[fill=white] \foreach \x in {0,...,\t} {(\x-0.5-\t,0.5+\x) circle (0.15)};
			\ifthenelse{\equal{#3}{r}}{
				\draw[fill=white] (0.5,\t+0.5) circle (0.15);
			}{}
		}{}
		\ifthenelse{\equal{#5}{parttr}}{
			\draw[fill=white] \foreach \x in {0,...,\t} {(\x-0.5-\t,0.5+\x) circle (0.15)};
		}{}
	\end{scope}
}

\newcommandx{\eigenVR}[8][1=0,2=0,3=l,4=5,5=tr,6=init,7=bertiniorange,8=topright]{
	\begin{scope}[shift={(#1,#2)}]
		\pgfmathsetmacro{\t}{#4}
		\rightriangle[0][0][\t][#7][#8]
		
		\ifthenelse{\equal{#6}{init}}{
			\drawinitstate[0][0][r][\t][#7]
		}{}
		
		\ifthenelse{\equal{#5}{tr}}{
			\draw[fill=white] \foreach \x in {0,...,\t}{(-\x+0.5+\t,0.5+\x) circle (0.15)};
			\ifthenelse{\equal{#3}{l}}{
				\draw[fill=white] (-0.5,\t+0.5) circle (0.15);
			}{}
		}{}
	\end{scope}
}

\newcommandx{\tra}[2][1]{\underset{#1}{\text{tr}}\left[#2\right]}

\newcommandx{\tsfmatDgate}[7][1=0,2=0,3=l,4=4,5=tr,6=bertiniorange,7=topright]
{
	\begin{scope}[shift={(#1,#2)}]
		\ifthenelse{\equal{#3}{l}}{
			\pgfmathsetmacro{\flag}{-1}
		}{
			\pgfmathsetmacro{\flag}{1}
		}
		\pgfmathsetmacro{\t}{#4}
		\foreach \i[evaluate=\i as \x using {\flag*\i}, evaluate=\i as \y using \i] in {1,...,\t}{
			\roundgate[\x][\y][1][#7][#6]
		}
		
		\ifthenelse{\equal{#5}{tr}}{
			\foreach \i[evaluate=\i as \x using {\flag*\i}, evaluate=\i as \y using \i] in {\t}{
				\draw [fill=white] (\x-0.5,\y+0.5) circle (0.15);
				\draw [fill=white] (\x+0.5,\y+0.5) circle (0.15);
			}  
		}{}
	\end{scope}
	
}

\newcommandx{\tsfmatD}[8][1=0,2=0,3=l,4=4,5=tr,6=init,7=bertiniorange,8=topright]{
	\begin{scope}[shift={(#1,#2)}]
		\ifthenelse{\equal{#6}{init}}{
			\thetastate[0][0][1][#7]
		}{}
		
		\ifthenelse{\equal{#3}{l}}{
			\pgfmathsetmacro{\flag}{-1}
		}{
			\pgfmathsetmacro{\flag}{1}
		}
		
		\pgfmathsetmacro{\t}{#4}
		\foreach \i[evaluate=\i as \x using {\flag*\i}, evaluate=\i as \y using \i] in {1,...,\t}{
			\roundgate[\x][\y][1][#8][#7]
		}
		
		\ifthenelse{\equal{#5}{tr}}{
			\foreach \i[evaluate=\i as \x using {\flag*\i}, evaluate=\i as \y using \i] in {\t}{
				\draw [fill=white] (\x-0.5,\y+0.5) circle (0.15);
				\draw [fill=white] (\x+0.5,\y+0.5) circle (0.15);
			}  
		}
		\ifthenelse{\equal{#5}{parttr}}{
			\foreach \i[evaluate=\i as \x using {\flag*\i}, evaluate=\i as \y using \i] in {\t}{
				\draw [fill=white] (\x+0.5*\flag,\y+0.5) circle (0.15);
			}  
		}
		{}
	\end{scope}
}

\newcommandx{\drawinitstate}[5][1=0,2=0,3=l,4=4,5=bertiniorange]{
	\pgfmathsetmacro{\t}{#4}
	\begin{scope}[shift={(#1,#2)}]
		\pgfmathsetmacro{\steps}{ceil((\t-1)/2)}
		\ifthenelse{\equal{#3}{l}}{
			\foreach \i[evaluate=\i as \x using -\t+2*\i] in {0,...,\steps}{
				\thetastate[\x][0][1][#5]
			}
		}{
			\foreach \i[evaluate=\i as \x using -\t+2*\i] in {0,...,\steps}{      
				\thetastate[-\x][0][1][#5]
			}
		}
	\end{scope}
}

\newcommandx{\drawinitstateflipped}[5][1=0,2=0,3=l,4=4,5=bertiniorange]{
	\pgfmathsetmacro{\t}{#4}
	\begin{scope}[shift={(#1,#2)}]
		\pgfmathsetmacro{\steps}{ceil((\t-1)/2)}
		\ifthenelse{\equal{#3}{l}}{
			\foreach \i[evaluate=\i as \x using -\t+2*\i] in {0,...,\steps}{
				\thetastateflipped[\x][0][1][#5]
			}
		}{
			\foreach \i[evaluate=\i as \x using -\t+2*\i] in {0,...,\steps}{      
				\thetastateflipped[-\x][0][1][#5]
			}
		}
	\end{scope}
}

\newcommandx{\eigenDL}[6][1=0,2=0,3=l,4=4,5=bertiniorange,6=topright]{
	\begin{scope}[shift={(#1,#2)}]
		\pgfmathsetmacro{\t}{#4}
		\ifthenelse{\equal{#3}{l}}{
			\eigenVL[0][0][l][\t][tr][init][#5][#6]
			\pgfmathsetmacro{\t}{#4-1}
			\rightriangle[1][0][\t][#5][#6]
			\drawinitstate[1][0][r][\t][#5]
		}{
			\begin{scope}[shift={(-0.5,0.5)}]
				\foreach \i[evaluate=\i as \x using \i, evaluate=\i as \y using \i] in {0,...,\t}{      
					\draw (\x,\y)--++(0.5,0);
					\draw[fill=white] (\x,\y) circle (0.15);
				}
			\end{scope}
		}
	\end{scope}
}

\newcommandx{\eigenDR}[6][1=0,2=0,3=l,4=4,5=bertiniorange,6=topright]{
	\begin{scope}[shift={(#1,#2)}]
		\pgfmathsetmacro{\t}{#4}
		\ifthenelse{\equal{#3}{r}}{
			\eigenVR[0][0][r][\t][tr][init][#5][#6]
			\pgfmathsetmacro{\t}{#4-1}
			\leftriangle[-1][0][\t][#5][#6]
			\drawinitstate[-1][0][l][\t][#5]
		}{
			\begin{scope}[shift={(0.5,0.5)}]
				\foreach \i[evaluate=\i as \x using \i, evaluate=\i as \y using \t-\i] in {0,...,\t}{      
					\draw (\x,\y)--++(0.5,0);
					\draw[fill=white] (\x+0.5,\y) circle (0.15);
				}
			\end{scope}
		}
	\end{scope}
}

\newcommandx{\idonpurity}[2][1=0,2=0]
{
	\begin{scope}[shift={(#1,#2)}]
		\draw[thick] (-0.5,0)--++(-0.1,0.1)--++(0,0.2)--++(0.1,-0.1);
		\draw[thick] (-0.5,0.4)--++(-0.1,0.1)--++(0,0.2)--++(0.1,-0.1);
		\draw[thick] (0.5,0)--++(0.1,0.1)--++(0,0.2)--++(-0.1,-0.1);
		\draw[thick] (0.5,0.4)--++(0.1,0.1)--++(0,0.2)--++(-0.1,-0.1);
	\end{scope}
}

\newcommandx{\swaponpurity}[2][1=0,2=0]
{
	\begin{scope}[shift={(#1,#2)}]
		\draw[thick] (-0.5,0)--++(-0.2,0.2)--++(0,0.6)--++(0.2,-0.2);
		\draw[thick] (-0.5,0.2)--++(-0.075,0.075)--++(0,0.2)--++(0.075,-0.075);
		\draw[thick] (+0.5,0)--++(+0.2,0.2)--++(0,0.6)--++(-0.2,-0.2);
		\draw[thick] (+0.5,0.2)--++(+0.075,0.075)--++(0,0.2)--++(-0.075,-0.075);
	\end{scope}
}

\newcommandx{\hook}[4][1=0,2=0,3=t,4=l]{
	\begin{scope}[shift={(#1,#2)}]
		\ifthenelse{\equal{#3}{t}}{
			\ifthenelse{\equal{#4}{l}}{\draw[thick] (0.5,-0.5) arc (45:-90:0.15);}{\draw[thick] (0.5,-0.5) arc (45:270:0.15);}
		}{\ifthenelse{\equal{#4}{l}}{\draw[ thick] (0.5,-0.5) arc (-45:90:0.15);}{\draw[ thick] (0.5,-0.5) arc (315:90:0.15);}
		}
	\end{scope}
}

\newcommandx{\hhook}[4][1=0,2=0,3=t,4=l]{
	\begin{scope}[shift={(#1,#2)}]
		\ifthenelse{\equal{#3}{t}}{
			\ifthenelse{\equal{#4}{l}}{\draw[thick] (0.5,-0.5) arc (-45:175:0.15);}{\draw[thick] (0.5,-0.5) arc (225:0:0.15);}
		}{\ifthenelse{\equal{#4}{l}}{\draw[ thick] (0.5,-0.5) arc (-45:180:-0.15);}{\draw[ thick] (0.5,-0.5) arc (45:-180:0.15);}
		}
	\end{scope}
}

\newcommandx{\Pproj}[3][3=$P_\Lambda$]{
\begin{scope}[shift={(#1-.5,#2-1)}]
\draw[thick,fill=white] (0,0)rectangle (1,2);
\draw[thick] (0,1.5)--(-.5,1.5);
\draw[thick] (1,1.5)--(1.5,1.5);
\draw[thick] (0,.5)--(-.5,.5);
\draw[thick] (1,.5)--(1.5,.5);
\node[scale=2] at (.5,1) {#3};
\end{scope}}

\definecolor{FcolU}{rgb}{0.71,0.78,0.91}
\definecolor{colLines}{rgb}{0.31,0.31,0.31}
\definecolor{colVMPSLines}{rgb}{0.11,0.11,0.11}
\definecolor{IcolUc}{rgb}{0.71,0.41,0.42}
\definecolor{IcolU}{rgb}{0.71,0.8,0.76}
\definecolor{IcolVMPSc}{rgb}{0.73,0.69,0.7}
\definecolor{IcolVMPS}{rgb}{0.81,0.77,0.78}
\definecolor{colObs}{rgb}{1.,1.,1.}

\newcommandx{\eightlegs}[2][1=0,2=0]{
	\begin{scope}[shift={(#1,#2)}]
		\foreach \x in {1,...,8}{
			\draw (\x, 0)--++(0,0.25);
			\draw[fill] (\x,0) circle (0.05);
		}
		\foreach \x in {1,3}{
			\pgfmathsetmacro\result{2*\x-1} 
			\node () at (\result,-0.5) {$i_{\x}$};
			\pgfmathsetmacro\result{2*\x}
			\node () at (\result,-0.5) {$j_{\x}$};	
		}
		\foreach \x in {2,4}{
			\pgfmathsetmacro\result{2*\x} 
			\node () at (\result,-0.5) {$i_{\x}$};
			\pgfmathsetmacro\result{2*\x-1}
			\node () at (\result,-0.5) {$j_{\x}$};	
		}
	\end{scope}
}

\newcommandx{\MPSinitialstate}[5][1=0,2=0,3=bertiniorange,4=topright,5=-1]{
\begin{scope}[shift={(#1,#2)},rounded corners=1.5pt]
	\draw[black,thick,fill=#3] 
	(-0.25,.25)--++(.5,0)--++(0,-.3)--++(-.5,0)--cycle;
	\draw[thick] (-.25,.25)--++(-.25,.25);
	\draw[thick] (.25,.25)--++(.25,.25);
	\draw[very thick] (-1,.-.05)--++(2,0);
\ifthenelse{\equal{#5}{-1}}{
	\ifthenelse{\equal{#4}{topright}}{\draw[thick,rounded corners=0.3]
	(-.1,.15)--++(.2,0)--++(0,-0.1); }{}
	\ifthenelse{\equal{#4}{topleft}}{\draw[thick,rounded corners=0.3]
	(.1,.15)--++(-.2,0)--++(0,-0.1); }{}
	\ifthenelse{\equal{#4}{bottomleft}}{\draw[thick,rounded corners=0.3]
	(.1,-.15)--++(-.2,0)--++(0,0.1); }{}	\ifthenelse{\equal{#4}{bottomright}}{\draw[thick,rounded corners=0.3]
	(-.1,-.15)--++(.2,0)--++(0,0.1); }{}}{			\node at ({0},{0.085}) {\scalebox{1.}{{$#5$}}};}
\end{scope}
}

\newcommandx{\Cmatrix}[6][1=0,2=0,3=2,4=bertiniorange,5=,6=topright]{
	\pgfmathsetmacro\result{#3-1} 
	\begin{scope}[shift={(#1,#2)}]
		\foreach \i in {0,...,\result}
		{\foreach \j in {0,...,\i}
			{\roundgate[\i+\j][\i-\j][1][#6][#4]}
		}
		\ifthenelse{\equal{#5}{init}}{
			\foreach \i in {0,...,#3}
			{
				\MPSinitialstate[-1+2*\i][-1][#4]
			}
		}{}
	\end{scope}
}

\renewcommand{\bcirc}{\fineq[-0.8ex][0.7][1]{\cstate[0][0][][black]}}

\newcommandx{\cstate}[4][1=0,2=0,3= ,4=white]{
	\begin{scope}[shift={(0,0)}]
				\draw[fill=#4,thick] (#1,#2) circle (0.13);
				\node[scale=1.1] at (#1,#2) {$#3$};
\end{scope}
}
\newcommandx{\sqrstate}[4][1=0,2=0,3= ,4=white]{
	\begin{scope}[shift={(#1,#2)}]
		\draw[thick,fill=#4] (-0.13,-0.13) rectangle (0.13,0.13) ;
		\node[scale=1.1] at (0,0) {$#3$};
	\end{scope}
}
\newcommandx{\pairproduct}[2][1=0,2=0]
{\begin{scope}[shift={(#1 ,#2)}]
\draw[thick] (-.5,.5) arc(-135:-45:1/1.414);
\sqrstate[0][.5-.1414][][black]	
\end{scope}
}
\newcommandx{\bellpair}[2][1=0,2=0]
{\begin{scope}[shift={(#1 ,#2)}]
		\draw[thick] (-.5,.5) arc(-135:-45:1/1.414);
	\end{scope}
}
\newcommandx{\charge}[3][1=0,2=0,3=black]
{
	\ifthenelse{\equal{#3}{blue}}{\def \chargecolor{bertinigreyblue}
	}{
	\ifthenelse{\equal{#3}{red}}{\def \chargecolor{bertinigreyred}}{\def \chargecolor {#3}}}
\begin{scope}[shift={(#1 ,#2)}]
	\draw[ fill=\chargecolor] circle (0.08);        
\end{scope}
}
\newcommandx{\trianglediag}[7][1=0,2=0,3=1,4=bertiniorange,5= ,6=-1,7=topright]
{\begin{scope}[shift={(#1 ,#2)}]
	\foreach \i in {0,...,#3}
	{	\foreach \j in {0,...,\i}
		{	\roundgate[-\j+2*\i][\j][1][topright][#4][#6]
		}
	}
	\foreach \i in {-1,...,#3}
	{\ifthenelse{\equal{#5}{bellpair}}{\bellpair[\i*2+1][-1]}{\ifthenelse{\equal{#5}{pairproduct}}{\pairproduct[\i*2+1][-1]}{\MPSinitialstate[\i*2+1][-1][#4][#7][#6]}}}
\end{scope}
}
\newcommandx{\projectorleg}[4][1=0,2=0,3=R,4=left]
{
	\begin{scope}[shift={(#1 ,#2)}]
		{\ifthenelse{\equal{#3}{R}}{		\draw[thick] (-.25,-.25)--++(.5,.5);}{\ifthenelse{\equal{#3}{L}}{		\draw[thick] (-.25,.25)--++(.5,-.5);}{\draw[thick] (-.25,0)--++(.5,0);}}
		}
	\draw[thick, fill=white] circle (0.13);
	\ifthenelse{\equal{#4}{right}}{
		\draw[thick] (.0,.07)--++(.07,0)--++(0,-.07);
		\node[scale=0.5] at (0,-.02) {$\alpha$};
	}{}
	\ifthenelse{\equal{#4}{left}}{	
	\draw[thick] (0,.07)--++(-.07,0)--++(0,-.07);
	\node[scale=0.5] at (0,-.03) {$\beta$};
	}{}
	\end{scope}
}
\usetikzlibrary{patterns,decorations.pathreplacing}

\newcommand{\be}{\begin{equation}}
\newcommand{\ee}{\end{equation}}

\colorlet{bertiniblue}{blue!35}
\definecolor{disorderCoral}{HTML}{D98982}
\definecolor{disorderOchre}{HTML}{D8B365}
\definecolor{disorderSage}{HTML}{91B59A}
\definecolor{disorderMauve}{HTML}{B49AC4}
\definecolor{disorderTeal}{HTML}{73AAA8}
\definecolor{disorderRose}{HTML}{CA93AE}

\theoremstyle{plain}        

\newtheorem{lemma}{Lemma}

\definecolorseries{foo}{hsb}{step}[hsb]{0,1,1}[hsb]{.618,0,0}

\definecolor{blueCustom}{HTML}{0072B2}   
\definecolor{orangeCustom}{HTML}{E69F00} 

\usepackage{makecell}

\newcommand{\beq}{\begin{eqnarray}}
\newcommand{\eeq}{\end{eqnarray}}

\def\H1{\widehat{H}_1}

\renewcommand{\i}{\ensuremath{\mathrm{i}}}

\newcommand{\ri}{{\rm i}}

\definecolor{myred1}{RGB}{255,36,0}
\definecolor{myred2}{RGB}{205,92,92}
\definecolor{myred3}{RGB}{178,34,34}
\definecolor{myred4}{RGB}{164,90,82}
\definecolor{myred5}{RGB}{255,8,0}
\definecolor{myred6}{RGB}{202,52,51}
\definecolor{myred7}{RGB}{66,13,9}
\definecolor{myred8}{RGB}{141,2,31}
\definecolor{myred9}{RGB}{250,128,114}
\definecolor{myred10}{RGB}{237,41,57}
\definecolor{myorange}{RGB}{202,52,51}

\theoremstyle{remark}

\begin{document}

\title{Spectral chaos in discrete classical systems}

\author{Pavel Orlov}
\affiliation{Faculty of Mathematics and Physics, University of Ljubljana, Jadranska 19, SI1000 Ljubljana, Slovenia}

\author{D\'avid X. Horv\'ath}
\affiliation{School of Physics and Astronomy, University of Birmingham, Edgbaston, Birmingham, B15 2TT, UK}

\author{Katja Klobas}
\affiliation{School of Physics and Astronomy, University of Birmingham, Edgbaston, Birmingham, B15 2TT, UK}

\author{Toma{\v z} Prosen}
\affiliation{Faculty of Mathematics and Physics, University of Ljubljana, Jadranska 19, SI1000 Ljubljana, Slovenia}

\author{Bruno Bertini}
\affiliation{School of Physics and Astronomy, University of Birmingham, Edgbaston, Birmingham, B15 2TT, UK}

\begin{abstract}
The agreement between the spectral correlations of a dynamical system and those of an appropriate random-matrix ensemble is widely regarded as a hallmark of quantum chaos. Here we formulate and study an analogous notion for reversible, classical many-body dynamics with a finite discrete phase space. In this setting, the dynamics are represented by a permutation and its spectral statistics are equivalently encoded in the statistics of periodic orbits. We introduce random-permutation ensembles with and without time-reversal symmetry and derive their orbit statistics analytically using Weingarten calculus. We then consider spatially local permutation circuits. For a special class of systems, which we dub \emph{dual-permutation circuits}, we establish an analytical connection with random permutations, with the temporal symmetry of the dynamics playing a central organising role. For more general permutation circuits, our numerical analysis shows that the orbit statistics approach the random-permutation predictions beyond a many-body Thouless  time. Our results demonstrate that random-ensemble spectral universality can emerge entirely within local, reversible classical many-body dynamics and establish spectral chaos as a universal chaos quantifier in systems with discrete phase space.  
\end{abstract}

\maketitle

\section{Introduction}

A key feature of chaotic dynamics is the emergence of universal statistical behaviour that is insensitive to the microscopic details of the physical system. One of the most prominent manifestations of such universality is \emph{spectral chaos}~\cite{casati1980connection, BGS, Berry, Haake}. Namely, the fact that the spectral correlations of the operator governing the system's dynamics agree with those of the random-matrix ensemble with the same anti-unitary symmetries (e.g.\ time-reversal). This operator can be the Hamiltonian or, more generally, the unitary propagator accounting for both continuous-time and discrete-time evolutions. This paradigm has extended far beyond the semiclassical setting and has become so central that random-matrix spectral statistics are often regarded as \emph{the} defining signature of quantum chaos, including interacting many-body systems with no simple classical counterpart, such as spin chains and fermionic systems~\cite{Oganesyan,Santos_2010,D_Alessio_2016}.

A natural question is then whether an analogous notion of chaos can be formulated also for classical dynamics, therefore providing a  unification of the concepts of classical and quantum chaos. One possible route is to consider the spectral statistics of the Frobenius--Perron operator (the one governing the evolution of classical probability densities). Indeed, for invertible, measure-preserving systems, such an operator is unitary on the appropriate $L^2$ space. There are, however, two immediate difficulties. First, for systems with a continuous phase space the Frobenius--Perron operator is generically infinite-dimensional and its spectral analysis belongs to the realm of operator theory and functional analysis rather than finite-dimensional matrix theory~\cite{Baladi2000}. Second, and more fundamentally, even if suitable spectral correlations can be defined, it is not clear what is the ensemble that should play the role of the random-matrix ones.

To overcome these difficulties, one can consider classical systems with a discrete phase space, consisting of a finite number of classical configurations. Any deterministic, reversible dynamics on such a phase space is a bijection and can therefore be represented as a permutation over the set of classical configurations. The corresponding Frobenius--Perron operator is then a finite-dimensional permutation matrix, whose spectrum is completely determined by the decomposition of the dynamics into periodic orbits (i.e.\ cycles). At the same time, a natural random-ensemble benchmark is provided by the ensemble of random permutations. This makes finite reversible dynamics on discrete phase spaces a particularly natural setting for formulating and studying spectral chaos in classical systems. In fact, although these systems are classical, no consistent characterisation of their chaoticity is currently known as their discrete phase space prevents the application of the standard notions of classical chaos based on Lyapunov exponents and Kolmogorov-Sinai entropy. Spectral chaos can provide one. 
  
More specifically, here we characterise spectral chaos in a family of classical systems where the discrete classical degrees of freedom are organised in a spatial lattice and are updated by spatially local permutation gates. These systems, known as \emph{local permutation circuits}, are the natural classical counterpart of \emph{local quantum circuits}, where the setting is the same but the evolution is implemented by local unitary matrices. Quantum circuits have recently emerged as minimal models of quantum many-body dynamics enabling analytical understanding of many-body interactions~\cite{potter2022entanglement, Fisher_2023, Bertini_2026}, while permutation circuits have proved to be a useful platform for exploring connections between classical and quantum dynamics. These include similarities in information dynamics~\cite{iaconis2019anomalous, iaconis2021quantum, Pizzi_2022, han2023entanglement, Pizzi2024, feng2025dynamics, szaszschagrin2025entanglement}, operator spreading~\cite{Bertini_2025}, the generation of operator entanglement~\cite{Bertini_2026_LOE, mcdonough2025bridging}, Ruelle--Pollicott-type spectral structures~\cite{Sharipov_2026,duh2026}, and thermalisation mechanisms~\cite{buca2021rule, klobas2021exact, klobas2021exact2, klobas2024non, orlov2026}.

Most importantly for our discussion, quantum circuits have also enabled a new level of understanding of spectral  chaos~\cite{Bertini_2026, bertini2026nonequilibrium}. In particular, the combination of methods developed for random quantum circuits~\cite{Nahum_2017,Fisher_2023} and space--time duality~\cite{Akila_2016, Bertini_2018, Bertini_2026} has made it possible to directly derive spectral correlations in a variety of circuit models, establishing their random-matrix behaviour analytically~\cite{Kos_2018,Chan_2018,Chan_2018_2, friedman2019spectral, garratt2021local, bertini2022exact, chan2022many, shivam2023many, riddell2024structural, fritzsch2025eigenstate, yoshimura2025operator} and in special cases even mathematically rigorously~\cite{Bertini_2018, Bertini_2021}. This immediately raises the question of whether permutation circuits also exhibit spectral chaos and whether the latter can be characterised. 

In this vein, Ref.~\cite{trunin2026crystalline} has recently shown that quantum circuits that are very close to permutation circuits generate random matrix spectral statistics but the latter are described by non-standard random matrix ensembles. Instead, in this work we address the question by directly characterising the spectral statistics of local permutation circuits, or, equivalently, the statistics of their periodic orbits, and comparing them with those two random-permutation ensembles: the ensemble of all possible permutations drawn with equal probability (RPE) and the one it induces on time-reversal invariant permutations (TRPE). We show that for a special class of permutation circuits, which we dub \emph{dual-permutation circuits}, the emergence of random permutation orbit statistics can be established analytically. The key step is to recognise that the two settings share the same temporal symmetry group, generated by time translations and, when present, time reversal. This common symmetry structure provides a natural organising principle for the analytical characterisation of the spectral statistics. We also study more general permutation circuits numerically and show that, generically, their orbit statistics approach the random-permutation predictions but only for periods exceeding a many-body Thouless time, in close analogy with the emergence of random-matrix spectral statistics in quantum many-body systems~\cite{Chan_2018_2, friedman2019spectral}. Taken together, our results demonstrate that spectral chaos is not an intrinsically quantum phenomenon: spectral universality associated with ensembles of random evolutions can emerge entirely within spatially local, reversible classical many-body dynamics.

\textit{Outline.} The paper is organised as follows. In Sec.~\ref{sec:summary}, we introduce the setting and summarise our main results. In Sec.~\ref{sec:random-perm}, we derive the statistics of periodic orbits in random permutations. In Sec.~\ref{sec:circuits}, we introduce ensembles of permutation circuits and discuss space-time duality as a tool for studying their orbit statistics. We proceed in Sec.~\ref{Sec-DR-circuits} by exploiting this duality to derive the orbit statistics of dual-permutation circuits. Section~\ref{sec:numerics} is devoted to a numerical study of permutation circuits. Finally, in Sec.~\ref{sec:concl}, we present our conclusions and discuss directions for future research.

\tableofcontents

\section{Setting and Main Results}\label{sec:summary}
\subsection{Periodic orbits in discrete classical systems}
We consider classical dynamics on a finite discrete phase space
\begin{equation}
    X_N=\{0,\ldots,N-1\},
\end{equation}
consisting of $N$ classical configurations and the evolution is generated by a dynamical map
\begin{equation}
    \mathrm F:X_N\to X_N,
    \qquad
    i_{t+1}=\mathrm F(i_t).
\end{equation}
Throughout this work, we restrict ourselves to reversible dynamics. Hence
$\mathrm F$ is a bijection and can be identified with a permutation of
$X_N$.

\begin{figure*}[t!]
    \centering
    \begin{minipage}[t]{0.6\textwidth}
        \vspace{0pt}
        \raggedright
        \textbf{(a)}\par
        \centering
        \vspace{-5pt}

        \makebox[\linewidth][l]{%
    \hspace*{15pt}%
    \includegraphics[width=\linewidth]{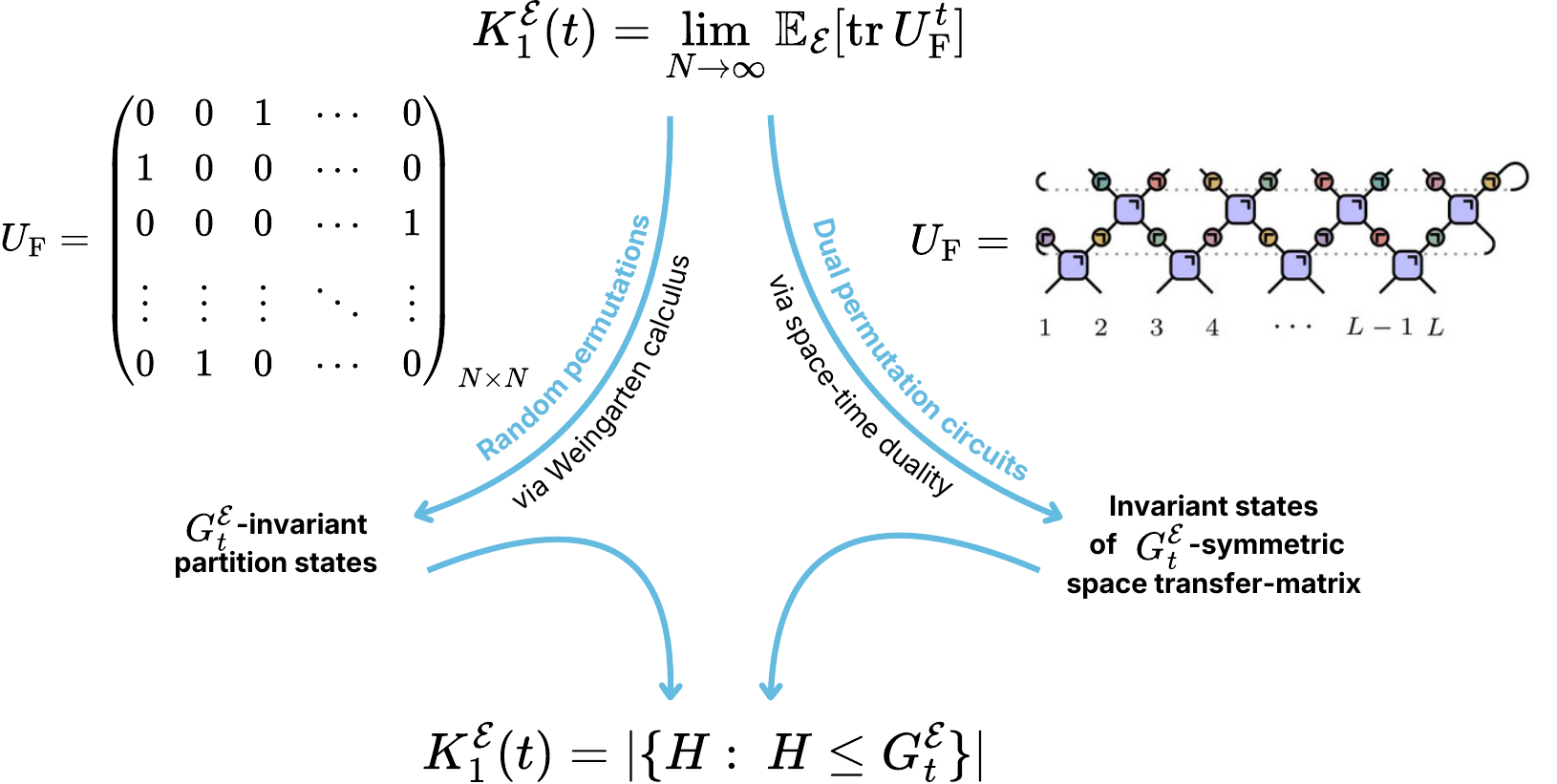}%
}

    \end{minipage}%
    \hfill%
    \begin{minipage}[t]{0.35\textwidth}
        \vspace{0pt}
        \raggedright
        \textbf{(b)}\par
        \vspace{2pt}
        \centering
        \includegraphics[width=\linewidth]
            {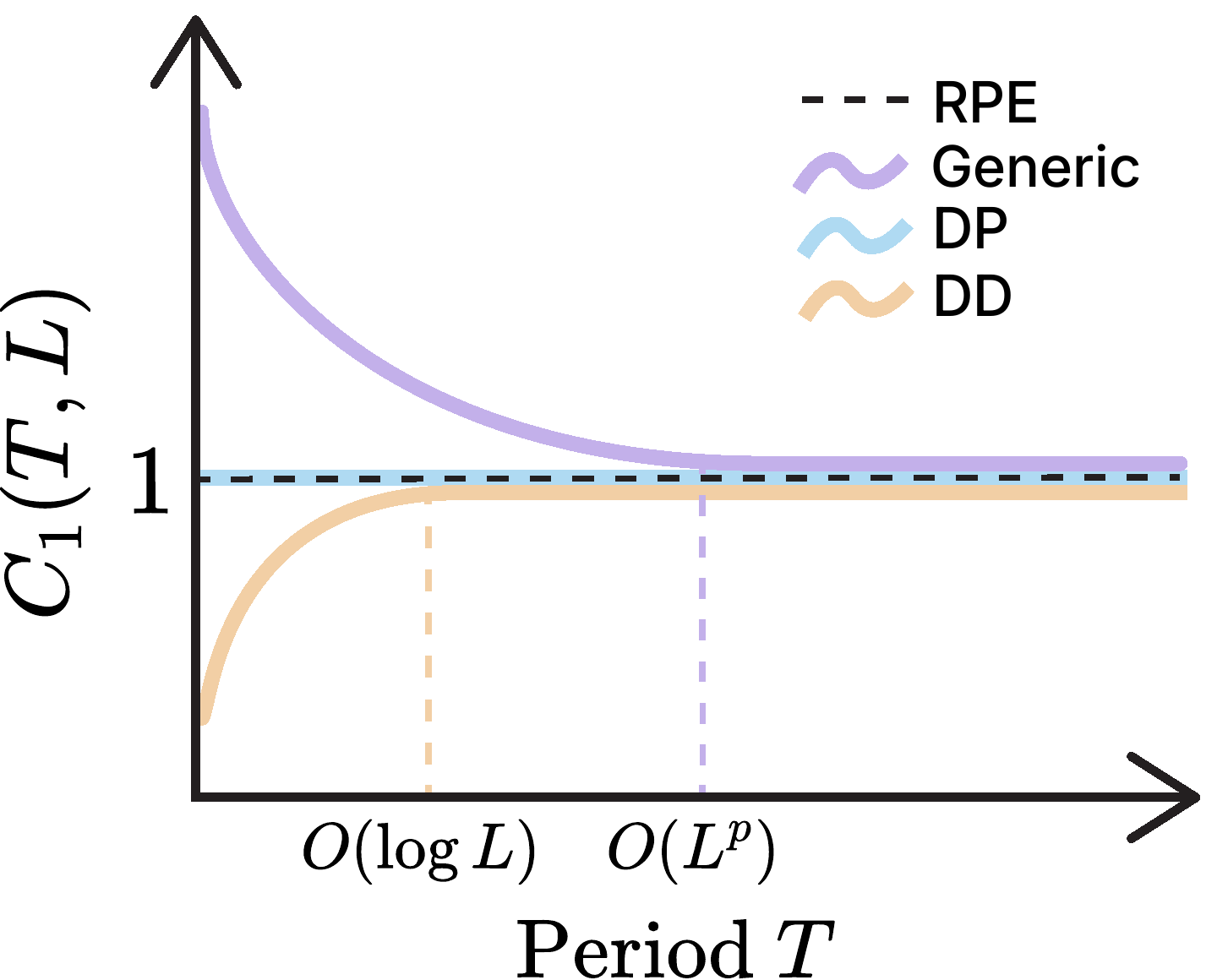}
    \end{minipage}
    \caption{
        {Summary of the main results.}
        (a) Analytic connection between random permutations
        and dual-permutation circuits.
        (b) Statistics of orbits in spectrally chaotic
        permutation circuit ensembles.}
    \label{fig:summary}
\end{figure*}

Since $\mathrm F$ is a permutation of a finite set, it decomposes uniquely into disjoint cycles, which play the role of periodic orbits. We characterize a given map $\mathrm F$ by its \emph{cycle type} $\{n_T\}_{T=1}^{N}$, where $n_T$ denotes the number of periodic orbits of period $T$. These numbers satisfy 
\be
N = \sum_{T=1}^{N} T n_T = \sum_{T=1}^{N} N_T,
\ee
where we introduced the total number of phase-space points belonging to orbits of period $T$
\begin{equation}
    N_T:=T n_T.
\end{equation}
For an ensemble of dynamical maps $\mathcal E$, the quantities $n_T$ and $N_T$ become random variables. Our main objects of interest are their correlation functions. In particular, we focus on the statistics of finite periodic orbits in the large $N$ limit, i.e.\ on fixed $T=O(1)$ as $N\to\infty$. We define the \textit{$n$-point correlation function} as
\begin{equation}\label{cor-functions}
    C_{n}^{\mathcal{E}}(T_1,\ldots,T_n)
    =
    \lim_{N\to\infty}
    \mathbb E_{\mathcal E}
    \left[
        \prod_{k=1}^{n} N_{T_k}
    \right].
\end{equation}
We consider two classes of ensembles. The first consists of unstructured, all-to-all dynamical maps described by random permutations. The second consists of permutation circuits with quenched disorder, describing one-dimensional classical many-body systems with spatially local interactions, see Fig. \ref{fig:summary}. In this case $N = d^{L}$, where $L$ is the system size and $d$ is the number of local states. In the latter case the limit $N \rightarrow \infty$ is equivalent to the thermodynamic limit $L \rightarrow \infty$. 

For spatially local many-body ensembles the limit in Eq.~\eqref{cor-functions} does not need to remain finite. In such cases, we instead study the corresponding large-$L$ asymptotics of the moments.


\subsection{Spectral trace as a probe of orbits statistics}

To any permutation $\mathrm{F} \in S_{N}$ one can associate a unitary matrix $U_\mathrm{F}$ that acts on the Hilbert space $\mathbb{C}^{N} = \text{Span}\{ \ket{i} \}_{i=0}^{N-1}$ as
\begin{equation}
\label{eq:UF}
    U_{\mathrm{F}} = \sum_{i=0}^{N-1} \ketbra{\mathrm{F}(i)}{i}.
\end{equation}
This operator is precisely the Frobenius--Perron operator associated with the dynamical map $\mathrm F$: it updates the probability distribution of the system's configurations by one time step according to the classical dynamics. Since $\mathrm F$ is invertible, $U_{\mathrm F}$ is a permutation matrix and hence unitary. In this way, the symmetric group $S_N$ is naturally embedded into the unitary group $U_N$.

In random-matrix theory, spectral correlations of unitary matrices are commonly characterized through the statistics of the \emph{spectral trace}~\cite{forrester2010log}
\begin{equation}
\label{spectral-trace}
    Z_{\mathrm F}(t)
    = \tr U_{\mathrm F}^{t}.
\end{equation}
In a given ensemble $\mathcal{E}$, the distribution of this random variable can be characterized by its moments
\begin{equation}
\label{SFF-moments}
    K_{n}^{\mathcal{E}}(t,N) = 
    \mathbb{E}_{ 
    \mathcal{E}
    }[ Z_\mathrm{F}^n(t) ].
\end{equation}
The second moment of the spectral trace, known as the \emph{spectral form factor}, is particularly important as it represents a measure of spectral chaos that is analytically tractable also in the many-body setting~\cite{Kos_2018,Bertini_2018,Chan_2018,Chan_2018_2, friedman2019spectral, garratt2021local, bertini2022exact, chan2022many, shivam2023many, riddell2024structural, fritzsch2025eigenstate, yoshimura2025operator, vsuntajs2020quantum}. As we show in Secs.~\ref{sec:random-perm}--\ref{sec:circuits} an appealing feature of the spectral trace moments in our context is that, unlike the moments of $N_T$, they admit an exact group-theoretic formulation in both random permutations and dual-permutation circuits.

Note that for permutations $Z_\mathrm{F}(t)$ is a positive real number, and so all the moments are also real. Specifically, we are interested in the large $N$ behaviour of the spectral moments with $t= O(1)$ and so we define
\begin{equation}
    K_{n}^{\mathcal{E}}(t) = \lim_{N \rightarrow \infty} K_{n}^{\mathcal{E}}(t,N)\,.
\end{equation}

Besides the moments, we also introduce the \emph{cumulants} of the spectral trace $\kappa_n^{\mathcal{E}}(t)$, defined through the moment--cumulant relation
\begin{equation}\label{moment-cumulant}
    K_n^{\mathcal E}(t) =
    \sum_{\rho\in\Pi_n}
    \prod_{B\in\rho}
    \kappa_{|B|}^{\mathcal E}(t),
\end{equation}
where $\Pi_n$ is the set of partitions of $\{1,\ldots,n\}$, $B\in \rho$ denotes a block of the partition $\rho$, and $|B|$ is the number of elements of the set $B$. Cumulants can be understood as the connected part of the moments, and upon suppressing the time-dependence the first three cumulants explicitly read as
\begin{equation}
\begin{aligned}
    \kappa_1^{\mathcal E} &= K_1^{\mathcal E},\\
    \kappa_2^{\mathcal E} &= K_2^{\mathcal E}-(K_1^{\mathcal E})^2,\\
    \kappa_3^{\mathcal E} &= K_3^{\mathcal E}
    -3K_2^{\mathcal E}K_1^{\mathcal E}+2(K_1^{\mathcal E})^3.
\end{aligned}
\end{equation}

For a given permutation $\mathrm{F}$ the spectral trace $Z_{\mathrm{F}}(t)$ counts the number of configurations that recur after time $t$. Therefore, it can be equivalently expressed as
\begin{equation}\label{trace-through-orbits}
    Z_{\mathrm{F}}(t) = \sum_{T|t} N_{T},
\end{equation}
where $T|t$ indicates that $T$ divides $t$. By M\"obius inversion~\cite{apostol1998introduction}, we can recover $N_T$ from the spectral traces at the divisors of $T$
\begin{equation}\label{eq:orbit-count-through-trace}
    N_T=\sum_{t\mid T}\mu(T/t)\,Z_{\mathrm F}(t),
\end{equation}
where $\mu$ denotes the M\"obius function, defined by
\begin{equation}\label{eq:moebius}
  \mkern-16mu
    \mu(n)\!=\!
    \begin{cases}
        1,      & n=1,\\
        (-1)^k, & n = \text{product of } k
                  \text{ distinct primes},\\
        0,      & \text{otherwise}.
    \end{cases}
  \mkern-16mu
\end{equation}

Equations~\eqref{trace-through-orbits} and~\eqref{eq:orbit-count-through-trace} hold for each permutation $\mathrm F$ and therefore relate the correlation functions of the orbit counts to the spectral-trace moments after ensemble averaging. In particular, averaging Eq.~\eqref{eq:orbit-count-through-trace} gives 
\begin{equation}\label{C_1-through-K_1}
    C_1^{\mathcal{E}}(T) = \sum_{t | T} \mu(T/t) K_{1}^{\mathcal{E}}(t). 
\end{equation}
At the same time, the $n$-th moment of the spectral trace in Eq.~\eqref{SFF-moments} encodes correlations of $N_T$ only at specific values of periods that divide the time $t$. To fully reconstruct the higher-point correlation functions from spectral-trace moments, one must introduce the multi-time moments
\begin{equation}\label{eq:multi-time-moments}
    K_n^{\mathcal E}(t_1,\ldots,t_n) = \mathbb E_{\mathcal E} \left[ \prod_{j=1}^n Z_{\mathrm F}(t_j) \right].
\end{equation}
The corresponding $n$-point correlation functions are then obtained by applying M\"obius inversion independently in each time argument
\begin{equation}
 \!\!\!\!C_n^{\mathcal{E}}( T_1, ..., T_n)
 =
 \sum_{t_j\mid T_j}
 \left[\prod_{a=1}^{n}\mu(T_a/t_a)\right]
 K_n^{\mathcal{E}}(t_1, ..., t_n).
 \label{eq:rank_mixed_time_mobius}
\end{equation}

\subsection{Orbits in random permutations}

In Sec.~\ref{sec:random-perm} we introduce two ensembles of random permutations which we dub the \emph{random permutation ensemble} (RPE) and the \emph{time-reversal random permutation ensemble} (TRPE) (see Eqs.~\eqref{RP-ensemble} and \eqref{TRP-ensemble}). As the names suggest, the former is characterised by the lack of time-reversal symmetry and the latter by its presence. The TRPE is in fact not a single ensemble but a two-parameter family: in this summary we only consider the specific TRPE emerging in the permutation circuits we study. The more general case is discussed in Sec.~\ref{sec:random-perm}.

In Sec.~\ref{sec:random-perm} we derive the moments of the spectral trace (cf.~Eq.~\eqref{SFF-moments}) for both ensembles using Weingarten calculus. A central role in the derivation is played by the \emph{temporal symmetry group}, $G^{\mathcal E}_t$, defined by 
\begin{equation}
\label{eq:symmetry-group}
    G_t^{\mathcal E} =
    \begin{cases}
        C_t,  & {\mathcal E}=\text{RPE},\\
        D_t,  &  {\mathcal E}=\text{TRPE}.
    \end{cases}
\end{equation}
Here $C_t$ is the \emph{cyclic group} generated by periodic translations along the temporal contour and $D_t$ is the \emph{dihedral group} generated by periodic translations and reflection. 

In the random-permutation ensembles, the cumulant at arbitrary order $n$ (cf.\ Eq.~\eqref{moment-cumulant}) is given by the following sum over subgroups $H$ of $G_t^{\varepsilon}$,
\begin{equation}
\label{RP-cumulants}
    \kappa_n^{\mathcal E}(t)
    =   \sum_{H\leq G^{\mathcal E}_t}\left[\frac{|G^{\mathcal E}_t|}{|H|}\right]^{n-1}.
\end{equation}
This structure arises because the Weingarten-calculus reduces the computation of the spectral-trace moments to counting temporal states with a prescribed symmetry. In particular, the first cumulant equals the number of subgroups of $G^{\varepsilon}_t$,
\begin{equation}
    \kappa_1^{\mathcal E}(t) = K_1^{\mathcal{E}}(t)
    =
    \left|\{H\leq G^{\mathcal{E}}_t\}\right|.
\end{equation}

Specialising Eq.~\eqref{RP-cumulants} to the cyclic and dihedral groups in Eq.~\eqref{eq:symmetry-group}, one obtains
\begin{equation}
    \kappa_{n}^{\mathcal{E}}(t)  = \begin{cases}
        \sigma_{n-1}(t),& {\mathcal E}=\text{RPE}, \\
        2^{n-1} \sigma_{n-1}(t) + \sigma_n(t),\quad &  {\mathcal E}=\text{TRPE},
    \end{cases}
\end{equation}
where $\sigma_{k}(t)$ is the divisor function defined as 
\begin{equation}
\label{eq:divisorfunction}
    \sigma_k(t) = \sum_{T|t} T^{k}.
\end{equation}
These values of the trace cumulants, together with the multi-time moments Eq.~\eqref{eq:multi-time-moments} (that can be computed via the same technique of Weingarten calculus), are equivalent to the following limiting laws for the orbit counts
\begin{equation}\label{short-orbits-distribution}
N_T \xrightarrow[N\to\infty]{\mathrm{law}}
\begin{cases}
 T A_T,&\mathrm{RPE},\\
 2T A_{2T}+T B,&\mathrm{TRPE},
\end{cases}
\end{equation}
where $A_x$ and $B$ are independent, Poisson-distributed random variables with mean $1/x$ and $1$ respectively. 

An immediate consequence of Eq.~\eqref{short-orbits-distribution} is that any correlation function (cf.~Eq.~\eqref{cor-functions}) with different periods factorises, while the moment generating function for the orbit count $N_T$ is given by
\begin{equation}\label{eq:RP-generating-functions}
   \mkern-14mu
   \mathbb{E}_{\mathcal{E}}[e^{z N_T}]  \!\!\xrightarrow{N\to\infty} \!\!
   \begin{cases}
   \displaystyle \exp\!\!\left[\frac{e^{Tz}-1}{T}\right],
     &\mathrm{RPE},\\[1em]
   \displaystyle \exp\!\!\left[\frac{e^{2Tz}-1}{2T}+e^{Tz}-1\!\right]\!,
     &\mathrm{TRPE}.
   \end{cases}\mkern-14mu
\end{equation}
The RPE orbit law in Eq.~\eqref{short-orbits-distribution} is well-known (see e.g.\ Ref.~\cite{ford2022cycle}), while the corresponding short-cycle law for TRPE was obtained in Ref.~\cite{lugo2009}. The purpose of our Weingarten derivation in Sec.~\ref{sec:random-perm} is to make explicit the role of the temporal symmetry group $G_t$ and to express the spectral-trace cumulants directly through its subgroup structure in Eq.~\eqref{RP-cumulants}. This formulation is crucial below, where the same group structure reappears in the space-transfer matrix description of permutation circuits.

\subsection{Orbits in permutation circuits}\label{sec:summary-circuits}

In Sec.~\ref{sec:circuits}, we introduce two ensembles of local permutation circuits which we dub the \emph{permutation circuit ensemble} (CE) and the \emph{time-reversal-symmetric permutation circuit ensemble} (TCE) and are again respectively characterised by absence and presence of time-reversal symmetry. These circuits provide a minimal classical many-body setting in which $L$ discrete degrees of freedom, each of local dimension $d$, evolve under a brickwork dynamics, see Fig.~\ref{fig:summary}a. The brickwork circuit is built from a two-body permutation $\mathrm f \in S_{d^{2}}$ which encodes the local interaction between neighboring degrees of freedom. To generate an ensemble of systems, we additionally introduce quenched on-site disorder through independently sampled one-body permutations.

A central advantage of the circuit ensembles is that the moments of the spectral trace in Eq.~\eqref{SFF-moments} can be analyzed efficiently using space-time duality~\cite{Bertini_2018,Bertini_2019,Bertini_2026}. For instance, the first moment can be written as
\begin{equation}\label{SFF-transfer-average}
    K_1^{\mathcal E}(t,L)
    =
    \tr\!\left[
        \left(\mathbb T_1^{\mathcal E}(t)\right)^{L/2}
    \right],
\end{equation}
where $\mathbb T_1^{\mathcal E}(t)$ is the disorder-averaged space-transfer
matrix for a single replica. After exchanging the roles of space and time,
this transfer matrix propagates the circuit along the spatial direction while
acting on a temporal lattice of length determined by $t$.

Crucially, the space-transfer matrix inherits the temporal symmetry group introduced in Eq.~\eqref{eq:symmetry-group}. Denoting by $\tilde G_t^{\mathcal E}$ the symmetry group of $\mathbb T_1^{\mathcal E}(t)$ we have 
\be
\tilde G^\text{CE}_t=G^\text{RPE}_t=C_t,\qquad 
\tilde G^\text{TCE}_t=G^\text{TRPE}_t=D_t.
\ee
The main advantage of Eq.~\eqref{SFF-transfer-average} is that characterising the large-$L$ behaviour of $K_1^{\mathcal E}(t,L)$ is reduced to a spectral problem for the space-transfer matrix $\mathbb T_1^{\mathcal E}(t)$. In particular, its leading eigenvalue $\lambda_1(t)$ controls the asymptotic behaviour of the first moment. At the same time, the fact that $\mathbb T_1^{\mathcal E}(t)$ has the temporal symmetry group $G_t^{\mathcal E}$ provides the basis for a correspondence between random permutations and permutation circuits.

\subsubsection{Dual-permutation circuits}

As a more analytically tractable, yet generically strongly interacting, class of circuit ensembles we introduce \emph{dual-permutation} (DP) circuits, which may be viewed as the classical counterpart of dual-unitary quantum circuits~\cite{Bertini_2019,Bertini_2021}. For these circuits, the dynamics remain deterministic and reversible after exchanging the roles of space and time: for every realization of the disorder, the corresponding space-transfer matrix is itself a permutation matrix. Thus, both temporal and spatial propagation can be interpreted as reversible classical dynamics. Consequently, the disorder-averaged space-transfer matrix $\mathbb T_1^{\mathcal E}(t)$ for DP circuits is an average of permutation matrices. This means that its spectrum lies inside the unit disk and the uniform (flat) state is an eigenstate with eigenvalue one. Hence, $\lambda_1(t)=1$ for all $t$, and the thermodynamic-limit value of $K_1^{\mathcal E}(t)$ is determined by the multiplicity $m_1^{\mathcal E}(t)$ of the unit eigenvalue.

The DP property, together with the $G^{\mathcal E}_t$ symmetry of the space-transfer matrix, allows one to construct explicitly a universal family of invariant states (see Sec.~\ref{Sec-DR-circuits}). Their structure is directly related to the $G^{\mathcal E}_t$-invariant partition states appearing in the random-permutation calculation. In particular, this construction yields the bounds
\begin{equation}\label{m1-bound}
    m_1^{\mathrm{CE}}(t)
    \geq
    K_1^{\mathrm{RPE}}(t),
    \qquad
    m_1^{\mathrm{TCE}}(t)
    \geq
    K_1^{\mathrm{TRPE}}(t),
\end{equation}
which hold for any choice of the dual-permutation circuit. 

Whether the bounds in Eq.~\eqref{m1-bound} are saturated depends, in general, on the choice of the local gate. Additional symmetries of the gate may generate extra invariant states of the space-transfer matrix leading to a larger multiplicity of the unit eigenvalue (see Sec.~\ref{sec:numerics} for explicit examples). We define \emph{generic DP gates} to be those where no additional invariant states exist, and the bounds are saturated. Consequently, we have 
\begin{equation}\label{m1-equality}
    K_1^{\mathrm{CE}}(t)
    =
    K_1^{\mathrm{RPE}}(t),
    \qquad
    K_1^{\mathrm{TCE}}(t)
    =
    K_1^{\mathrm{TRPE}}(t).
\end{equation}
This establishes an analytical connection between the spectral statistics of generic dual-permutation circuits and those of the corresponding random-permutation ensembles, see Fig.~\ref{fig:summary}a.

The construction of invariant states extends naturally to higher moments of the spectral trace by considering the $n$-replica space-transfer matrix (see Sec.~\ref{Sec-DR-circuits}). For generic dual-permutation circuits we find the following result 
\begin{equation}\label{K_n-DR}
\begin{aligned}
    K_n^{\mathrm{CE}}(t)
    &= K_n^{\mathrm{RPE}}(t),  && n< d^2,\\
    K_n^{\mathrm{TCE}}(t)
    &= K_n^{\mathrm{TRPE}}(t), && n<d.
\end{aligned}
\end{equation}
This agreement holds at every time $t$. At fixed local dimension $d$, however, deviations persist at sufficiently high moment orders for arbitrarily long times. 

To determine how deviations in higher spectral-trace moments affect
periodic-orbit correlations, we evaluate the moments of the
spectral trace for generic dual-permutation circuits at arbitrary
times and local dimension $d$ (Sec.~\ref{Sec-DR-circuits}). From
these moments we obtain the correlation functions defined in
Eq.~\eqref{cor-functions}. In the CE, the orbit counts $N_T$ at
distinct periods are independent in the limit $L\to\infty$, and
their individual moment-generating functions are given by
\begin{equation}\label{DR-generating-function}
    \mathbb{E}_{\mathrm{CE}}\!\left[e^{zN_T}\right]
    \xrightarrow{L\to\infty}
    E_{\ell_T(d)}\!\left[\frac{e^{Tz}-1}{T}\right].
\end{equation}
Here
\be
E_{\ell}(x)=\sum_{r=0}^{\ell} \frac{x^r}{r!}, 
\ee 
is the truncated exponential series, and we introduced
\begin{equation}\label{eq:cut-off1}
 \ell_T(d)= M_T(d^2)=\frac{1}{T}\sum_{k\mid T}\mu(T/k)d^{2k},
\end{equation}
where $M_T(x)$ is the `necklace polynomial' that counts aperiodic $T$-character strings of $x$ distinct values taking all rotations as equivalent~\cite{Moreau}. 

The result in Eq.~\eqref{DR-generating-function} should be compared with the RPE result in Eq.~\eqref{eq:RP-generating-functions}.
It is then clear that $\ell_T(d)$ determines the order up to which the CE and RPE moments agree. Specifically, in the limit $L\to\infty$, the equal-time correlation functions coincide with their RPE counterparts only up to this order
\begin{equation}
  C_n^{\mathrm{CE}}(T,\ldots,T) = C_n^{\mathrm{RPE}}(T,\ldots,T), \quad  n\leq \ell_T(d).
\end{equation}
Crucially, for fixed ${d>1}$, we have 
\be
\ell_T(d)\sim \frac{d^{2T}}{T}, 
\ee 
as $T\to\infty$. Thus, at any fixed order $n$, these correlation functions agree exactly with the RPE prediction for sufficiently large periods. The spectral trace, however, sums over all periods dividing $t$. In particular, the
period-one contribution, for which $\ell_1(d)=d^2$, is present at
every $t$. Consequently, for $n>d^2$, deviations of $K_n(t)$ from
the RPE prediction persist at arbitrarily long times.

A similar statement can be made for the convergence of the TCE to the TRPE. In both these cases, the counts $N_T$ for distinct periods are again independent, while the moment-generating functions for TCE are given by
\begin{equation}\label{DR-generating-function2}
\begin{aligned}
    &\mathbb{E}_{\text{TCE}}[e^{z N_T}]  \xrightarrow{L\to\infty} \\
    &E_{A_T(d)}\left[ \frac{e^{2Tz}-1}{2T} \right] \left( E_{B_T(d)}\left[ \frac{e^{Tz}-1}{\varepsilon_T} \right] \right)^{\varepsilon_T}.
\end{aligned}
\end{equation}
Here $\varepsilon_T = \text{gcd}(2,T)$ and we introduced
\begin{align}\label{eq:cut-off2}
   A_T(d)=\frac{M_T(d^2)- T M_T(d)}{2},
    \,
    B_T(d)=\frac{T M_T(d)}{\varepsilon_T}.
\end{align}
Comparing this to the TRPE generating function in Eq.~\eqref{eq:RP-generating-functions}
we again find that the moments in TCE and TRPE agree up to order $\text{min}(A_T(d) , B_T(d))$. For fixed $d>1$ and large $T$
we have
\begin{equation}
    \text{min}(A_T(d) , B_T(d)) \sim \frac{d^{T}}{\varepsilon_T}.
\end{equation}
Thus, for sufficiently large periods, the orbit correlations at any fixed order exactly agree with the corresponding random-permutation prediction also in the presence of time-reversal symmetry.

\subsubsection{ Circuits beyond dual-permutations}

In Sec.~\ref{sec:numerics}, we perform an exhaustive numerical characterisation of permutation-circuit ensembles with local dimension $d=3$, focusing on the case of a single replica only. We study the first spectral-trace moment, $K_1(t,L)$, and the finite-size behaviour of the one-point function $C_1(T,L)=\mathbb E[N_T]$ using both the spectrum of the space-transfer matrix and the direct orbit decomposition of the many-body permutation. Besides ensembles whose orbit statistics does not approach the random-permutation prediction, and which therefore do not exhibit spectral chaos, our survey reveals several qualitatively distinct regimes of spectrally chaotic ensembles (see Fig.~\ref{fig:summary}b):

\begin{enumerate}
    \item \textit{Dual-permutation circuits}.\ For generic dual-permutation circuits for which the bounds in Eq.~\eqref{m1-bound} are saturated, the one-point function coincides with the corresponding random-permutation prediction for all periods $T$ (see Sec.~\ref{classes-with-1}).

    \item \textit{Dual-deterministic circuits}. For such circuits, propagation in the spatial direction remains deterministic but is no longer reversible. The leading eigenvalue $\lambda_1(t)=1$ corresponds to the uniform state, while the approach of the orbit statistics to the RPE prediction is controlled by the sub-leading eigenvalue $\lambda_2(t)$, with $|\lambda_2(t)|<1$. At short periods, the mean number of periodic orbits is exponentially suppressed with system size relative to the RPE value, whereas for $T\gtrsim t_{\mathrm{Th}}(L)$ the one-point function approaches the RPE prediction (see Sec.~\ref{classes-with-1}).

    \item \textit{Generic case}. More commonly, the leading eigenvalue satisfies ${\lambda_1(t)>1}$ at short times. In this regime, the mean number of short periodic orbits is exponentially enhanced with system size relative to the RPE prediction. Nevertheless, beyond a Thouless time $t_{\mathrm{Th}}(L)$, the one-point function approaches the random-permutation value (see Sec.~\ref{classes-more-1}).

\end{enumerate}

The dependence of the Thouless time $t_{\mathrm{Th}}(L)$ on system size is non-universal and depends on the particular circuit ensemble. Its scaling can be inferred from the large-$t$ approach of the relevant space-transfer-matrix eigenvalue to unity: the leading eigenvalue $\lambda_1(t)$ in the generic case and the subleading eigenvalue $\lambda_2(t)$ in the dual-deterministic case.  The precise identification of $t_\text{Th}(L)$ is a challenging problem and is beyond the scope of the current work. However, we present a preliminary numerical analysis of the problem that suggests that 
\be
t_\text{Th}(L)\sim O(\log L),
\ee 
for dual deterministic circuits and 
\be
t_\text{Th}(L)\sim O(L^{p}),\qquad p\geq 1\,,
\ee
for generic permutation circuits. It is worth emphasising that, unlike in quantum systems where the Thouless time is commonly inferred from the spectral form factor, here it is extracted directly from the one-point function $C_1(T,L)$. The reason is that $K_1(t,L)$ contains contributions from all orbit periods dividing $t$. Consequently, non-universal short-period contributions may persist in $K_1(t,L)$ even when $C_1(T,L)$ has already reached the random-permutation prediction.

\section{Orbits in Random permutations}
\label{sec:random-perm}

In this section, we introduce the two ensembles of random permutations, RPE and TRPE, that will serve as reference models throughout this work. By means of the Weingarten calculus~\cite{collins2022weingarten}, we derive the moments of the spectral trace in both ensembles and emphasise their group-theoretic interpretation.

\subsection{Ensembles of random permutations}

We define the unconstrained random permutation ensemble, RPE, as the uniform measure on the symmetric group $S_N$
\begin{equation}\label{RP-ensemble}
  \mathrm{F} \sim \text{Unif}(S_N),
\end{equation}
where we used the notation $x\sim P$ to indicate that the random value $x$ follows the distribution $P$ and indicated by $\text{Unif}(S)$ the uniform measure over the set $S$, i.e., the one assigning equal probabilities to all the elements of the set. For the RPE, the probability distribution of orbit counts $\{n_T\}$ can be written explicitly as~\cite{ford2022cycle}
\begin{equation}\label{ewens-distr}
  \text{Prob}_{\text{RPE}}\left(
  \{ n_{T} \}=\{ x_{T} \}
  \right) = \delta_{ \sum T  x_T ,N} \prod_T \frac{T^{-x_T}}{x_{T}!}.
\end{equation}
Next, we introduce the TRPE, i.e., the ensemble of time-reversal-invariant random permutations. We call a permutation $\mathrm{F} \in S_{N}$ time-reversal invariant if it satisfies
\begin{equation}\label{time-reversal}
     \mathrm{Q} \cdot \mathrm{F} \cdot \mathrm{Q} = \mathrm{F}^{-1}
\end{equation} 
for some $\mathrm{Q} \in S_N$ that is an involution, i.e.,  $\mathrm{Q}^2 = \mathrm{id}$, where $\mathrm{id}$ stands for the identity permutation. In fact, since the ensemble explicitly depends on  $\mathrm{Q}$, there are numerous different TRPEs. 

Eq.~\eqref{time-reversal} implies that every periodic orbit $(i_1, \ldots , i_T)$ of the permutation $\mathrm{F}$ is accompanied by its time-reversed orbit $(\mathrm{Q}(i_T), \ldots, \mathrm{Q} (i_{1}))$. Moreover, having a permutation $\mathrm{F} \in S_{N}$ satisfying Eq.~\eqref{time-reversal}, we can define $\mathrm{P} = \mathrm{Q} \cdot \mathrm{F}$, which is also an involution
\be
\mathrm{P}^2 = \mathrm{Q} \cdot \mathrm{F} \cdot \mathrm{Q} \cdot \mathrm{F} = \mathrm{F}^{-1}  \cdot \mathrm{F} = \mathrm{id}.
\ee
This allows us to represent any time-reversal invariant permutation as a product of two involutions
\begin{equation}
\label{eq:FintermsofPQ}
    \mathrm{F} = \mathrm{Q} \cdot \mathrm{P}, \quad \mathrm{Q}^2 = \mathrm{P}^2 = \mathrm{id}.
\end{equation}
Since every involution decomposes into fixed points and transpositions, to define a TRPE we introduce the sets of involutions with a specified number of fixed points
\begin{equation}
I_N^{p} = \{ \sigma \in S_{N} \text{ }| \text{ } \sigma^2 = \mathrm{id} \quad  \text{and} \quad k_{\sigma} = p \},
\end{equation}
where $k_{\sigma}$ denotes the number of fixed points in a permutation $\sigma$
\begin{equation}
    k_\sigma = |\{i:\sigma(i)=i\}|.
\end{equation}
In this way, the TRPE ensemble is defined as
\begin{equation}\label{TRP-ensemble}
    \mathrm{F} = \mathrm{Q} \cdot \mathrm{P} \text{ }\text{ } \text{with} \text{ } \text{ } \mathrm{Q}\sim \text{Unif}(I_{N}^{q}), \text{ } \mathrm{P} \sim \text{Unif}(I_{N}^{p}).
\end{equation}
This ensemble is parametrised by two integers $q$ and $p$ that specify a number of fixed points in involutions $\mathrm{Q}$ and $\mathrm{P}$. Unlike the RPE, no closed-form expression is known for the joint distribution of the cycle counts $\{n_T\}$ in the TRPE.

\subsection{Moments of the spectral trace in random permutations}

In this subsection we evaluate the moments of the spectral trace, see Eq.~\eqref{SFF-moments}, in both the RPE and the TRPE. We begin by deriving the first moment of the spectral trace, $K_1$, emphasising the role played by the temporal symmetry, and then generalise the calculation to higher moments.

\subsubsection{$K_1$ in RPE}

To compute $K_1$, we expand the spectral trace in matrix elements
\begin{equation}
\label{trace-formula}
\begin{aligned}
 Z_{\mathrm F}(t)
 =\sum_{\underline i}
 &\langle i_1|U_{\mathrm F}|i_2\rangle
 \langle i_2|U_{\mathrm F}|i_3\rangle
 \cdots
 \langle i_t|U_{\mathrm F}|i_1\rangle.
\end{aligned}
\end{equation}
Introducing the cyclic shift operator
\begin{equation}
 \hat s\,|i_1,i_2,\ldots,i_t\rangle : = |i_t,i_1,\ldots,i_{t-1}\rangle, 
\end{equation}
and the averaged tensor product
\begin{equation}
\label{eq:projectordefinition}
 \mathbb U_t
 =
 \mathbb E_{\mathrm{RPE}}[U_{\mathrm F}^{\otimes t}]
 =
 \frac1{N!}\sum_{\mathrm F\in S_N}U_{\mathrm F}^{\otimes t},
\end{equation}
the first moment can be written as
\begin{equation}\label{K_1-Weingarten}
 K_1^{\mathrm{RPE}}(t,N)
 =
 \operatorname{tr}[\hat s\,\mathbb U_t].
\end{equation}
The operator $\mathbb U_t$ is the key object of the Weingarten calculus. Averaging over the full symmetric group gives the orthogonal projector onto the subspace of $(\mathbb C^N)^{\otimes t}$ invariant under the diagonal action $U_{\mathrm F}^{\otimes t}$ of $S_N$
\cite{collins2022weingarten}.

This subspace has a basis indexed by set partitions of the tensor positions with at most $N$ blocks. Let the set of partitions of $\{1,\ldots,t\}$ be denoted by $\Pi_t$. Then, for $\pi\in\Pi_t$, define 
\begin{equation}\label{eq:permutationbasis}
 |\pi\rangle
 =
 \sum_{\substack{
       i_1,\ldots,i_t\in\mathbb Z_N\\
       i_{\tau_1}=i_{\tau_2}\ \Longleftrightarrow\ {\tau_1}\sim_\pi {\tau_2}}}
 |i_1,\ldots,i_t\rangle,
\end{equation}
where $a\sim_\pi b$ means that $a$ and $b$ belong to the same block of $\pi$. Thus $\pi$ specifies the complete equality pattern of the indices: those at positions in the same block carry the same value, and those at positions in distinct blocks carry different values.
For example
\begin{equation}
 \pi=\{\{1,3\},\{2,4\}\}
 \implies
 |\pi\rangle
 =
 \sum_{\substack{u,v=0\\u\ne v}}^{N-1}|u,v,u,v\rangle.
\end{equation}
If the number of blocks $|\pi|$ exceeds $N$, $|\pi\rangle=0$.

Configurations with different equality patterns are disjoint, so the partition states in Eq.~\eqref{eq:permutationbasis} are mutually orthogonal
\begin{equation}
 \langle\pi|\pi'\rangle
 =\delta_{\pi,\pi'}\langle\pi|\pi\rangle.
\end{equation}
The nonzero partition states span the invariant subspace, and the projector therefore admits the resolution
\begin{equation}\label{projector-partitions}
 \mathbb U_t
 =
 \sum_{\substack{\pi\in\Pi_t\\|\pi|\le N}}
 \frac{|\pi\rangle\langle\pi|}{\langle\pi|\pi\rangle}.
\end{equation}
To evaluate Eq.~\eqref{K_1-Weingarten}, we first examine how the cyclic shift acts on these states. 
The shift is the permutation of positions $s=(1,\ldots,t)$ with
\begin{equation} \label{eq:singlereplicashift}
  s(\tau) =
  \begin{cases}
    \tau+1,\qquad &\tau\le t-1,\\
    1,&\tau=t.
  \end{cases}
\end{equation}
It sends each block $B$ to the set of
shifted positions $s(B)$, defining
\begin{equation}
 s\cdot\pi:=\{s(B):B\in\pi\},
 \quad
 s(B):=\{s(\tau):\tau\in B\}.
\end{equation}
Shifting a configuration with equality pattern $\pi$ gives one with equality pattern $s\cdot\pi$. Since the partition
state sums over all configurations with that pattern
\begin{equation}\label{cyclic-on-partition}
 \hat s|\pi\rangle=|s\cdot\pi\rangle.
\end{equation}
For example, for the partition $\pi=\{\{1,3\},\{2,4\}\}$ introduced above,
\begin{equation}
 s\cdot\pi
 =
 \{\{2,4\},\{3,1\}\}
 =
 \{\{1,3\},\{2,4\}\}
 =\pi.
\end{equation}
The shift exchanges the two blocks but preserves the partition, since the blocks have no prescribed ordering. At the level of
the associated state, the right shift gives
\begin{equation}
 \hat s|\pi\rangle=
 \sum_{\substack{u,v=0\\u\ne v}}^{N-1}|v,u,v,u\rangle=
 \sum_{\substack{u,v=0\\u\ne v}}^{N-1}|u,v,u,v\rangle
 =|\pi\rangle\,,
\end{equation}
where second equality follows by exchanging the summation variables $u$ and $v$, which leaves the summation domain
unchanged. Thus individual configurations are exchanged by the shift, while their flat sum is invariant.

Using Eq.~\eqref{projector-partitions} and orthogonality, we can therefore express $K_1^{\mathrm{RPE}}$ by counting
shift-invariant partitions with at most $N$ blocks
\begin{equation}
\begin{aligned}
 K_1^{\mathrm{RPE}}(t,N)
 &=
 \sum_{\substack{\pi\in\Pi_t\\|\pi|\le N}}
 \frac{\langle\pi|\hat s|\pi\rangle}{\langle\pi|\pi\rangle}\\
 &=
 \bigl|\{\pi\in\Pi_t:|\pi|\le N,\ s\cdot\pi=\pi\}\bigr|\,,
\end{aligned}
\end{equation}
where shift invariance means that the shift preserves the collection of blocks, although it may exchange individual blocks. The requirement of shift-invariance immediately allows us to count the number of contributing partitions. Namely, shift invariance forces each block to consist of positions separated by a common spacing $T$, which must divide the temporal length $t$; the other blocks are its translates. Conversely, each divisor ${T\mid t}$ gives exactly one such partition, with $T$ blocks, so for $N\geq t$ their number is 
\be
\label{eq:K1RPE}
K_1^{\mathrm{RPE}}(t)=\sigma_0(t),
\ee
where $\sigma_0(t)$ is the divisor function in Eq.~\eqref{eq:divisorfunction}. Finally, M\"obius inversion through
Eq.~\eqref{C_1-through-K_1} yields
\begin{equation}
 C_1^{\mathrm{RPE}}(t)=1.
\end{equation}

The counting problem admits a group-theoretic formulation that also underlies the extensions to higher moments and time-reversal symmetry. The central idea is to relate partitions preserved by the symmetries of the temporal positions appearing in the trace formula to the subgroup structure of the symmetry group, thereby reducing their enumeration to a group-theoretic counting problem. We introduce the necessary concepts and notation through the example under consideration, which is RPE and is, in fact, the simplest example admitting a cyclic symmetry.

The cyclic shift generates the cyclic group $C_t$
\begin{equation}
 C_t=\{s^k:0\le k<t\}.
\end{equation}
Each element $g=s^k$ acts on positions by $k$ successive shifts. Its action on positions and partitions is defined in the same way
as for a single shift
\begin{equation}
 g\cdot\pi:=\{g(B):B\in\pi\},
 \quad
 g(B):=\{g(a):a\in B\}.
 \label{eq:position_permutation_on_partition}
\end{equation}
On partition states, the corresponding operator $\hat g=\hat s^k$ satisfies
\begin{equation}
 \hat g|\pi\rangle=|g\cdot\pi\rangle.
\end{equation}
The action of $C_t$ on temporal positions is \emph{regular}: for any two points $a,b \in \{1,\ldots,t\}$ there is exactly one $g\in C_t$ such that $g(a)= b$. For a regular action, invariant partitions correspond bijectively to subgroups $H\leq C_t$. Explicitly, choosing position $1$ as reference, the subgroup $H$ determines the partition
\begin{equation}
 \pi_H
 =
 \bigl\{\{ g\cdot h(1):h\in H\}:g\in C_t\bigr\},
\end{equation}
with repeated blocks included only once. These blocks are the position-space images of the left cosets of $H$, so their number is $|C_t|/|H|$. Conversely, each invariant partition uniquely determines $H$ as the subgroup preserving its block containing position $1$.

The subgroups of $C_t$ are labelled by divisors of $t$
\begin{equation}\label{cyclic-subgroups}
 H_T =\{s^0,s^T,s^{2T},\ldots,s^{t-T}\},
 \qquad T\mid t.
\end{equation}
Since $H_T$ has $t/T$ elements, its coset partition has exactly $T$ blocks. The finite-$N$ restriction is therefore  $T\le N$, and
\begin{equation}
 K_1^{\mathrm{RPE}}(t,N)
 =
 \sum_{\substack{T\mid t\\T\le N}}1,
\end{equation}
which, for $N\geq t$, gives 
\be
\label{eq:K1RPErep}
K_1^{\mathrm{RPE}}(t)=\sigma_0(t).
\ee

\subsubsection{$K_1$ in TRPE} 

The group-theoretic formulation becomes particularly useful in the time-reversal-invariant case: it makes it transparent to find invariant partitions and reduces their enumeration to a subgroup-counting problem. The derivation follows the same principle as for RPE, but, as we shall see, the relevant temporal symmetry is associated with the dihedral group $D_t$.

Since each permutation from the TRPE (cf.\ Eq.~\eqref{TRP-ensemble}) is a product of two involutions with prescribed fixed-point numbers, any realisation can be obtained by conjugating a fixed pair of involutions by two uniformly random permutations. Due to the cyclic property of the trace in Eq.~\eqref{spectral-trace} we can fix one of those random permutations to identity and consider
\begin{equation}
    U_\mathrm{F} = V U_{\mathrm{Q}} V^{T} U_{\mathrm{P}},
\end{equation}
where $V$ is a permutation matrix uniformly sampled from $S_N$, while $U_{\mathrm{Q}}$, $U_{\mathrm{P}}$ are two \textit{fixed} involution matrices with the number of fixed points $q$ and $p$ correspondingly. This form allows us to rewrite the first moment for the TRPE as
\begin{equation}\label{TRP-SFF}
\begin{aligned}
    K_1^{\text{TRPE}}(t, N) = \langle \mathrm{P}^{(t)} | \hat{s}^{(\text{o})} \mathbb{U}_{2t} | \mathrm{Q}^{(t)} \rangle.
\end{aligned}
\end{equation}
Here $\mathbb{U}_{t}$  is defined in Eq.~\eqref{eq:projectordefinition}, $\hat{s}^{(\text{o})}$ acts as a cyclic shift on odd indices
\begin{equation}
    \hat{s}^{(\text{o})}| i_1 i_2 i_3 i_4 \ldots i_{2t-1} i_{2t} \rangle = |i_3 i_2 i_5 i_4  \ldots i_{1} i_{2t}  \rangle,
\label{s^o}
\end{equation}
and we introduced two auxiliary states encoding the pairings of tensor indices imposed by $\mathrm{P}$ and $\mathrm{Q}$
\begin{equation}\label{aux-states}
\begin{aligned}
   & | \mathrm{P}^{(t)} \rangle = \sum_{\underline{i} \in \mathbb{Z}_{N}^{2t}} \prod_{\tau =1}^{t} (U_\mathrm{P})_{i_\tau i_{r(\tau)}} | \underline{i} \rangle,\\
   & | \mathrm{Q}^{(t)} \rangle = \sum_{\underline{i} \in \mathbb{Z}_{N}^{2t}} \prod_{a=1}^{t} (U_\mathrm{Q})_{i_\tau i_{r(\tau)}} | \underline{i} \rangle,
\end{aligned}
\end{equation}
where $r$ denotes the reflection of tensor positions
\begin{equation}
\label{eq:reflection}
    r(\tau) = 2t+1 - \tau.
\end{equation}
Expanding the projector $\mathbb{U}_{2t}$ as per Eq.~\eqref{projector-partitions} yields
\begin{equation}\label{TRP-SFF-sum}
    K_1^{\text{TRPE}}(t,N)  
   \!=\!\!\!\!\sum_{ \pi \in \Pi_{2t}: \, |\pi| \leq N}\!\!\! O_{p,q}(\pi),
\end{equation}
where we denoted the summand as the \textit{overlap} of partition $\pi$
\begin{equation}\label{eq:overlap_def}
  O_{p,q}(\pi)=
  \frac{\langle \mathrm{P}^{(t)} | \hat{s}^{(\text{o})} | \pi \rangle
        \,\langle \pi | \mathrm{Q}^{(t)} \rangle}
       {\langle \pi | \pi \rangle}\,.
\end{equation}
This quantity does not depend on the particular choice of $\mathrm{P}$ and $\mathrm{Q}$ but only on the numbers $p$ and $q$ of their fixed points. 

As in the RPE case, not all partitions contribute to the sum in Eq.~\eqref{TRP-SFF-sum}: the constraints encoded by the states in Eq.~\eqref{aux-states} together with the shift operator strongly restrict the set of contributing partitions. Specifically, a partition state $|\pi\rangle$ can have a nonzero overlap with either $|\mathrm{P}^{(t)}\rangle$ or $|\mathrm{Q}^{(t)}\rangle$ only if its equality pattern is invariant under the reflection $r$, i.e.
\begin{equation}
r \cdot \pi =\pi.
\label{rPi}
\end{equation}
Indeed, since $U_\mathrm{P}$ and $U_\mathrm{Q}$ are permutation matrices, the auxiliary vectors in Eq.~\eqref{aux-states} identify the indices at positions $\tau$ and $r(\tau)$ in a one-to-one fashion. Consequently, equality of the indices at two positions $\tau_1$ and $\tau_2$ should imply equality of those at the reflected positions $r(\tau_1)$ and $r(\tau_2)$. Instead, the shift operator acts on partition states by relabelling the tensor positions, $\hat{s}^{(\text{o})}\ket{\pi} = \ket{s^{(\text{o})}\cdot \pi}$, where $s^{ ( \mathrm o )} = (1,3,\ldots, 2t-1)$ cyclically permutes the odd indexes and leaves the even indexes fixed. Therefore, the two overlaps in Eq.~\eqref{TRP-SFF-sum} can be nonzero only if
\begin{equation}\label{TRP-partition-constraints}
  r\cdot \pi=\pi 
  \quad \text{and} \quad \left(( s^{(\mathrm o ) } )^{-1}  r s^{(\mathrm o)}\right) \cdot \pi=\pi.
\end{equation}
Namely, the contributing partitions must be invariant under two reflections: $r$ and its conjugate by the odd-position shift. The composition of two reflections appearing in Eq.~\eqref{TRP-partition-constraints} generate a dihedral group. To see this, we introduce their product
\begin{equation}\label{eq:defGenC}
c=r ( s^{(\mathrm o ) } )^{-1}  r s^{(\mathrm o)} = (1,3, \ldots , 2t-1)(2,4,\ldots,2t),
\end{equation}
which is the simultaneous cyclic shift of the odd and even indices. The transformations $c$ and $r$ fulfil 
\begin{equation}\label{dihedral-relations}
    c^{t} = \text{id}, \quad r^2 = \text{id}, \quad rcr = c^{-1},
\end{equation}
and thus form the dihedral group of order $2t$
\begin{equation}
D_t= \{c^k\,|\, 0\le k< t\} \cup \{ r c^k\,|\, 0\le k < t\}\,.
\end{equation}
The invariance required by Eq.~\eqref{TRP-partition-constraints} is equivalent to invariance under the generators $r$ and $c$. Consequently, the only partitions that contribute to Eq.~\eqref{TRP-SFF-sum} are the $D_t$-invariant partitions of the set $\{1,\dots,2t\}$
\begin{equation}
    g\cdot \pi = \pi \quad \forall g \in D_{t}.
\end{equation}
Identifying the symmetry of the contributing partitions is not sufficient to evaluate Eq.~\eqref{TRP-SFF-sum}: one must also evaluate their overlaps in Eq.~\eqref{eq:overlap_def}. While these overlaps are analysed in full generality in Appendix~\ref{app:overlap}, here we focus on the scaling limit
\begin{equation}\label{fixed-points-scaling}
    q / \sqrt{N} \rightarrow 1,
    \qquad
     p / \sqrt{N}  \rightarrow 1,
    \qquad
    N \rightarrow \infty .
\end{equation}
This scaling is natural, since for a uniformly sampled involution the number of fixed points is concentrated around $\sqrt{N}$ at large $N$, with relative fluctuations vanishing in the thermodynamic limit. Moreover, the scaling limit in Eq.~\eqref{fixed-points-scaling} will arise naturally in the permutation-circuit setting (cf.~Sec.~\ref{Sec-DR-circuits}).

Considering the limit in Eq.~\eqref{fixed-points-scaling} we find that every $D_{t}$-invariant partition contributes asymptotically with a unit overlap (see Appendix~\ref{app:overlap})
\begin{equation}\label{overlap-TRPE}
    O_{p, q}(\pi) \rightarrow 1 \quad \forall \text{ } D_t\text{-invariant } \pi,
\end{equation}
and, consequently, the first moment of the spectral trace reduces to the number of $D_t$-invariant partitions
\begin{equation}
\begin{aligned}
    K_1^{\text{TRPE}}(t) = | \{ &\pi \in \Pi_{2t} : \, \,  g \cdot \pi  = \pi  \, \,  \forall g \in D_{t}\}|\,.
\end{aligned}
\end{equation} 
As in the RPE case the action of $D_t$ is regular on the set $\{1, \dots ,2t \}$ and invariant partitions are in one-to-one correspondence with the subgroups $H\leq D_t$ (see Appendix~\ref{app:random_permutations} for more details). For the dihedral group $D_{t}$ the subgroups split into two families
\begin{itemize}
\item[a.] \emph{cyclic} subgroups with $T|t$
\be
\notag
H_{T} =  \{c^{T k}\,|\, 0\le k< t/T\},
\ee
\item[b.] \emph{dihedral} subgroups with $T|t$ and $m\in\{0,\ldots,T{-}1\}$
\be
\notag
 H_{T,m} = \{c^{Tk}\,|\, 0\le k< t\} \cup \{ r c^{m+Tk}\,|\, 0\le k < t\}\,.
\ee
\end{itemize}

\noindent Substituting in Eq.~\eqref{TRP-SFF-sum} we then find 
\be
\label{TRP-K1-result}
\!\! K_1^{\mathrm{TRPE}}(t)  = \sum_{T|t}(T+1) \equiv \sigma_{1}(t) + \sigma_0(t).
\ee
By Eq.~\eqref{C_1-through-K_1} this also gives 
\begin{equation}
C_{\text{TRPE}}(T) = T+1.
\end{equation}

\subsubsection{Higher moments}

The previous construction extends naturally to higher moments of the spectral trace. The main new ingredient is that invariant partitions may now connect tensor positions belonging to different replicas. For simplicity, we first illustrate the calculation in the RPE case.

The $n$-th power of the spectral trace, Eq.~\eqref{trace-formula}, introduces $n$ labelled replicas of the set of tensor positions
\begin{equation}
\label{RPE-tensor-positions}
 \Omega_{t,n}
 =
 \{(\tau ,a): \tau \in\{1,\ldots,t\},\ a\in\{1,\ldots,n\}\}\,,
\end{equation}
where $j$ denotes the position along the time contour and $a$ labels the replica. Writing $\Pi_{t,n}$ for the set of partitions of $\Omega_{t,n}$, the $n$-th moment takes the form
\begin{equation}
 K_n^{\mathrm{RPE}}(t,N)
=\operatorname{tr}\!\left[
      \mathbb U_{tn}\hat s^{\otimes n}\right]=\sum_{\substack{\pi\in\Pi_{t,n}\\
                    |\pi|\leq N}}
       O_n^{\mathrm{RPE}}(\pi),
\label{eq:RPE_higher_trace}
\end{equation}
where
\begin{equation}
 O_n^{\mathrm{RPE}}(\pi)
 :=
 \frac{\langle\pi|\hat s^{\otimes n}|\pi\rangle}
      {\langle\pi|\pi\rangle}.
\end{equation}
The joint projector $\mathbb U_{tn}$ (cf.\ Eq.~\eqref{eq:projectordefinition}) appears because all replicas contain the same random permutation.

As in Eq.~\eqref{cyclic-on-partition}, the replicated shift acts on partition states by
\begin{equation}
\label{eq:replicatedshift}
 \hat s^{\otimes n}|\pi\rangle
 =
 |s^{(n)}\!\!\cdot\pi\rangle,
 \qquad
 s^{(n)}(\tau,a)=(\tau+1,a),
\end{equation} 
where the sum is mod $t$. Orthogonality of the partition states implies that the overlap is one when $s^{(n)}\cdot\pi=\pi$ and zero otherwise. Consequently we have 
\begin{equation}
\label{K_n-RPE}
K_n^{\mathrm{RPE}}(t,N) =  | \{\pi\in\Pi_{t,n}: |\pi|\leq N,\, s^{(n)}\cdot\pi=\pi\} |.
\end{equation}
To express this result in group-theoretic terms, we introduce the diagonal subgroup of the direct product $G^n$
\begin{equation}
\label{eq:diagonalsubgroup}
 \Delta_n(G)
 =
 \{(g,\ldots,g):g\in G\}
 \leq G^n.
\end{equation}
This subgroup applies the same transformation within every replica, leaving the replica labels unchanged. 

Noting that the simultaneous shift $s^{(n)}$ generates $\Delta_n(C_t)$, we then have that the set in Eq.~\eqref{K_n-RPE} can be expressed as 
\begin{equation}
\label{n-th-RPE}
\{\pi\in\Pi_{t,n}\!: |\pi|\leq N,\,\, h\cdot\pi=\pi,\,\,
 \forall h\in\Delta_n(C_t)\}.
\end{equation}
The same construction applies to TRPE, with the difference that the set of replicated positions is now $\Omega_{2t,n}$ and the relevant group is $D_t$. As in the single-replica case considering the scaling limit in Eq.~\eqref{fixed-points-scaling} we find that all invariant partitions contribute asymptotically with unit weight (see Appendix~\ref{app:overlap} for the explicit calculation). 

The two ensembles can therefore be treated simultaneously introducing the compact notation $G^{\mathcal E}_t$ for the temporal symmetry group (cf.~Eq.~\eqref{eq:symmetry-group}), and 
\be
\Pi_{t,n}^{\mathcal E} = \begin{cases} \Pi_{t,n} & {\mathcal E}= {\rm RPE}\\
 \Pi_{2t,n} & {\mathcal E}={\rm TRPE}\\
\end{cases},
\ee
for the relevant set of partitions. Namely, we have that in the limit $N\to\infty$ with fixed $t,n$ the moment is written as 
\begin{equation}\label{K_n-group-theory}
\begin{aligned}
 \!\! K_n^{\mathcal E}(t) \!=\!\bigl|\{\pi\in\Pi^{\mathcal E}_{t,n}\!\!: h\cdot\pi=\pi, \,\,\forall h\in\Delta_n(G^{\mathcal E}_t)\}\bigr|,
\end{aligned}
\end{equation}
where for $\mathcal E = \mathrm{TRPE}$ the equation holds if the fixed-point scaling follows Eq.~\eqref{fixed-points-scaling}.

Since $G^{\mathcal E}_t$ acts regularly within each replica, these partitions can be constructed explicitly using its subgroup structure. We illustrate the construction in Appendix~\ref{app:random_permutations} while the result reads as 
\be
\label{eq:Kn_subgroup_formula}
 K_n^{\mathcal E}(t)
 =\sum_{\rho\in\Pi_n}\prod_{B\in\rho}a_{|B|}(G^{\mathcal E}_t),
 \ee
with 
\be 
 a_k(G) =\sum_{H\leq G} \left(\frac{|G|}{|H|}\right)^{k-1}.
\ee
Comparing with the moment--cumulant relation~\eqref{moment-cumulant}, we obtain $\kappa_n^{\mathcal E}(t)=a_n(G^{\mathcal E}_t)$, recovering Eq.~\eqref{RP-cumulants}.

This Weingarten-based approach can be further extended to describe the multi-time moments (cf.~Eq.~\eqref{eq:multi-time-moments}) and, therefore, characterise the $n$-point functions in Eq.~\eqref{cor-functions} and recover the results in Eq.~\eqref{eq:RP-generating-functions} of the summary section. The Eq.~\eqref{eq:Kn_subgroup_formula}, however, is sufficient for illustrating the connection between orbit statistics and temporal symmetry. Therefore, we conclude this section with this result.

\section{Permutation circuits and space transfer matrix}
\label{sec:circuits}

As a many-body physical setup, we study brickwork circuits of permutations with 2-body interaction and periodic boundary conditions. The latter are built on the phase space of a chain with $L\in 2 \mathbb{N}$ sites hosting degrees of freedom with $d$ internal states. Namely we consider the phase space 
\begin{equation}
\label{eq:configurationspace}
    X_{L} = \{ (i_1, \cdots, i_{L}) \, | \, i_{a} \in \mathbb{Z}_{d} \} \equiv \mathbb{Z}_{d}^{L},
\end{equation}
which contains $N = d^{L}$ configurations. The dynamics on this phase space are generated by two consecutive brickwork layers 
\begin{equation}
    \mathrm{F}= \mathrm{F}^{(\text{e})} \cdot \mathrm{F}^{(\text{o})}
\end{equation}
with 
\begin{equation}\label{odd-even-F}
   \mathrm{F}^{(\text{e})} = \prod_{j=1}^{L/2} \mathrm{f}_{2j, 2j+1}, \quad \mathrm{F}^{(\text{o})} = \prod_{j=1}^{L/2} \mathrm{f}_{2j-1 , 2j},
\end{equation}
where periodic boundary conditions are understood, i.e., $L+1 \equiv 1$. Here $\mathrm{f}_{j,j+1}$ denotes a map that acts as a fixed permutation $\mathrm{f} \in S_{d^2}$ on the neighbouring sites $j,j+1$ and as an identity elsewhere. The permutation $\mathrm{f}$ therefore plays the role of the local two-site interaction in the system.

The $d^L\times d^L$ permutation matrix associated to $\mathrm{F}$ is then written as 
\be
\label{eq:genpermuprop}
  U_{\mathrm F}=  \mathcal{U}^{(\rm e)} \mathcal{U}^{(\rm o)} := \mathcal{U}(L),  
\ee
with 
\be
 \mathcal{U}^{(\rm e)} = \prod_{k=1}^{L/2} ({U}_{\mathrm f})_{2k, 2k+1},\,\,\, \mathcal{U}^{(\rm o)} =\prod_{k=1}^{L/2} ({U}_{\mathrm f})_{2k-1, 2k}.
\ee
Here, similarly to Eq. \eqref{odd-even-F}, the matrix $({U}_{\mathrm{f}})_{j,j+1}$ acts as ${U}_\mathrm{f}$ (the $d^2\times d^2$ representing the two-site interaction $\mathrm{f}$) on sites $j,j+1$ and as an identity elsewhere. Introducing the standard diagrammatic representation of tensor networks (see, e.g., Ref.~\cite{Bertini_2026}), the matrix $\mathcal{U}(L)$ is depicted as 
\begin{equation} \label{eq:diagramUL}
\mkern-8mu
\mathcal{U}(L) =
\vcenter{\hbox{%
\begin{tikzpicture}[scale=0.7]

\draw[thick,dotted,black!40] (-7.5,-1.3) -- (0.4,-1.3);
\draw[thick,dotted,black!40] (-7.5,-0.15) -- (0.85,-0.15);

\draw[thick]
    (0.725,0.225)
    .. controls (1.10,0.60) and (1.40,-0.15) ..
    (0.85,-0.15);

\draw[thick] (-7.5,-0.15)
    arc[start angle=270,end angle=90,radius=0.15];
\draw[thick] (0.5,-1)
    arc[start angle=45,end angle=-90,radius=0.17];
\draw[thick] (-7.5,-1)
    arc[start angle=90,end angle=270,radius=0.15];

\foreach \i in {1,...,4}{
    \node at ({-8.5+\i},-2.6) {\scriptsize $\i$};
}
\node at (-3,-2.6) {$\cdots$};
\node at (-1.5,-2.6) {\scriptsize $L-1$};
\node at (-0.5,-2.6) {\scriptsize $L$};

\foreach \i in {0,...,3}{
    \draw[thick]
        ({-0.5-2*\i},-1) -- ({0.725-2*\i},0.225);
    \draw[thick]
        ({-0.725-2*\i},0.225) -- ({0.5-2*\i},-1);

    \draw[thick,fill=bertiniblue,rounded corners=2pt]
        ({-0.25-2*\i},-0.25)
        rectangle ({0.25-2*\i},-0.75);

    \draw[thick]
        ({-2*\i},-0.35)
        -- ({-2*\i+0.15},-0.35)
        -- ({-2*\i+0.15},-0.5);
}

\foreach \i in {1,...,4}{
    \draw[thick]
        ({0.5-2*\i},-2)
        -- ({1-2*\i},-1.5)
        -- ({1.5-2*\i},-2);
    \draw[thick]
        ({0.5-2*\i},-1)
        -- ({1-2*\i},-1.5)
        -- ({1.5-2*\i},-1);

    \draw[thick,fill=bertiniblue,rounded corners=2pt]
        ({0.75-2*\i},-1.75)
        rectangle ({1.25-2*\i},-1.25);

    \draw[thick]
        ({1-2*\i},-1.35)
        -- ({1.15-2*\i},-1.35)
        -- ({1.15-2*\i},-1.5);
}

\end{tikzpicture}%
}}\hspace{-.5cm}, 
\mkern-8mu
\end{equation}
where the labels at the bottom are enumerating the sites and the square represents a local time-evolution gate,
\begin{equation}
  U_\mathrm f =\begin{tikzpicture}[baseline=-0.5ex, scale=1]
        \draw[thick] (-0.5,-0.5) -- (0.5,0.5);
        \draw[thick] (-0.5,0.5) -- (0.5,-0.5);
        \draw[thick,fill=bertiniblue,rounded corners=2pt](-0.25,-0.25) rectangle (0.25,0.25);
        \draw[thick](0,0.15) -- (0.15,0.15) -- (0.15,0);
    \end{tikzpicture}. 
\end{equation}

\subsection{Ensembles of circuits}

\subsubsection{Permutation circuit ensemble}
To construct an ensemble of spatially local dynamical maps, we insert quenched random on-site permutation layers after the odd and even brickwork layers. For each site $j\in \{1, \dots, L\}$, let
\begin{equation}\label{disorder}
\mathrm{d}_{j}^{(\mathrm{e})},\mathrm{d}_{j}^{(\mathrm{o})}
{\sim}
\operatorname{Unif}(S_d),
\end{equation}
be independently sampled one-site disorder permutations. The corresponding global disorder layers are
given by the Cartesian product of one-site permutations
\begin{equation}\label{full-disorder}
    \mathrm{D}^{(\alpha)} = \mathrm{d}_{1}^{ (\alpha) } \times \cdots \times \mathrm{d}_{L}^{(\alpha)}, \quad \alpha \in \{ \text{e} , \text{o}  \},
\end{equation}
with the following explicit action on the phase space configurations
\begin{equation}
\mathrm{D}^{(\alpha)}(i_1,\ldots,i_L)=
    \bigl(\mathrm d_{1}^{(\alpha)}(i_1),\ldots,
    \mathrm d_{L}^{(\alpha)}(i_L)\bigr).
\end{equation}
Then, we define the dynamical map from the CE as
\begin{equation}\label{circuit-ensemble}
\mathrm{F} = \mathrm{D}^{(\text{e})} \cdot \mathrm{F}^{(\text{e})} \cdot \mathrm{D}^{(\text{o})} \cdot \mathrm{F}^{(\text{o})}.
\end{equation}
In the following we refer to this ensemble of permutation circuits as the \emph{circuit ensemble} (CE).

The permutation matrix $\mathcal{U}(L)$ associated to the map in Eq.~\eqref{circuit-ensemble} is written as in Eq.~\eqref{eq:genpermuprop}, where each $(U_{\rm f})_{k,k+1}$ is replaced by 
\be
(U_{\rm f})_{k,k+1} \mapsto (U_{{\rm d}^{(\alpha)}_k})_{k} (U_{{\rm d}^{(\alpha)}_{k+1}})_{k+1} (U_{\rm f})_{k,k+1},
\ee
where $\alpha= \text{e(o)}$ for $k=\text{even(odd)}$ and $U_\mathrm d$ represents the disorder permutation $\mathrm d$. Depicting it as 
\be
U_\mathrm d =\begin{tikzpicture}[baseline=-0.5ex, scale=1]
    \draw[thick] ({0},-0.5) -- ({0},.5);
\draw[thick,fill=disorderSage]   (0,0) circle (0.15);
    \draw[thick]  ({-0.1},-0.025) -- ({0},0.1) -- ({0.1},-0.025);
\end{tikzpicture},
\ee
where different colours correspond to different random choice of $\mathrm d$, we can represent permutation matrices of the CE ensemble as 
\begin{equation} \label{eq:diagramFloquet}
  \mkern-16mu
  \mathcal{U}(L) =
\vcenter{\hbox{%
\begin{tikzpicture}[scale=0.7]
\draw[thick,dotted,black!40] (-7.5,-1.3) -- (0.4,-1.3);
\draw[thick,dotted,black!40] (-7.5,-0.15) -- (0.85,-0.15);
\draw[thick]
    (0.725,0.225)
    .. controls (1.10,0.60) and (1.40,-0.15) ..
    (0.85,-0.15);
\draw[thick] (-7.5,-0.15)
    arc[start angle=270,end angle=90,radius=0.15];
\draw[thick] (0.5,-1)
    arc[start angle=45,end angle=-90,radius=0.17];
\draw[thick] (-7.5,-1)
    arc[start angle=90,end angle=270,radius=0.15];
\foreach \i in {1,...,4}{
    \node at ({-8.5+\i},-2.6) {\scriptsize $\i$};
}
\node at (-3,-2.6) {$\cdots$};
\node at (-1.5,-2.6) {\scriptsize $L-1$};
\node at (-0.5,-2.6) {\scriptsize $L$};
\foreach \i in {0,...,3}{
    \draw[thick]
        ({-0.5-2*\i},-1) -- ({0.725-2*\i},0.225);
    \draw[thick]
        ({-0.725-2*\i},0.225) -- ({0.5-2*\i},-1);
    \draw[thick,fill=bertiniblue,rounded corners=2pt]
        ({-0.25-2*\i},-0.25)
        rectangle ({0.25-2*\i},-0.75);
    \draw[thick]
        ({-2*\i},-0.35)
        -- ({-2*\i+0.15},-0.35)
        -- ({-2*\i+0.15},-0.5);
}
\foreach \i in {1,...,4}{
    \draw[thick] ({0.5-2*\i},-2) -- ({1-2*\i},-1.5) -- ({1.5-2*\i},-2);
    \draw[thick] ({0.5-2*\i},-1) -- ({1-2*\i},-1.5) -- ({1.5-2*\i},-1);
    \draw[thick,fill=bertiniblue,rounded corners=2pt] ({0.75-2*\i},-1.75) rectangle ({1.25-2*\i},-1.25);

    \draw[thick] ({1-2*\i},-1.35) -- ({1.15-2*\i},-1.35) -- ({1.15-2*\i},-1.5);
}

\draw[thick,fill=disorderSage]   (-0.5,-1) circle (0.15);
\draw[thick,fill=disorderCoral]  (-1.5,-1) circle (0.15);
\draw[thick,fill=disorderMauve]  (-2.5,-1) circle (0.15);
\draw[thick,fill=disorderOchre]  (-3.5,-1) circle (0.15);
\draw[thick,fill=disorderRose]   (-4.5,-1) circle (0.15);
\draw[thick,fill=disorderSage]   (-5.5,-1) circle (0.15);
\draw[thick,fill=disorderOchre]  (-6.5,-1) circle (0.15);
\draw[thick,fill=disorderMauve]  (-7.5,-1) circle (0.15);

\draw[thick,fill=disorderOchre]  ( 0.5,0) circle (0.15);
\draw[thick,fill=disorderRose]   (-0.5,0) circle (0.15);
\draw[thick,fill=disorderTeal]   (-1.5,0) circle (0.15);
\draw[thick,fill=disorderCoral]  (-2.5,0) circle (0.15);
\draw[thick,fill=disorderSage]   (-3.5,0) circle (0.15);
\draw[thick,fill=disorderOchre]  (-4.5,0) circle (0.15);
\draw[thick,fill=disorderCoral]  (-5.5,0) circle (0.15);
\draw[thick,fill=disorderTeal]   (-6.5,0) circle (0.15);

\foreach \i in {1,...,4}{
    \draw[thick]
        ({-2*\i+1.4},-0.95)
        -- ({-2*\i+1.55},-0.95)
        -- ({-2*\i+1.55},-1.1);

    \draw[thick]
        ({-2*\i+2.4},0.05)
        -- ({-2*\i+2.55},0.05)
        -- ({-2*\i+2.55},-0.1);

    \draw[thick]
        ({-2*\i+1.45},-0.1)
        -- ({-2*\i+1.45},0.05)
        -- ({-2*\i+1.6},0.05);

    \draw[thick]
        ({-2*\i+0.45},-1.1)
        -- ({-2*\i+0.45},-0.95)
        -- ({-2*\i+0.6},-0.95);
}

\end{tikzpicture}%
}}\hspace{-.5cm}.\mkern-16mu
\end{equation}

\subsubsection{Time-reversal-symmetric permutation circuit ensemble}
To impose a time-reversal symmetry, we restrict the two-site gate $\mathrm{f}$ to be an involution
\begin{equation}\label{TR-interaction}
\mathrm{f}^2=\mathrm{id}.
\end{equation}
Since the gates within each brickwork layer act on disjoint bonds, Eq.~\eqref{TR-interaction} implies
\begin{equation}
\mathrm{F}_{\mathrm{o}}^2 = \mathrm{F}_{\mathrm{e}}^2 =\mathrm{id}.
\end{equation}
For each site $j\in \{ 1, \dots , L \}$, let $\mathrm{d}_j {\sim}
\operatorname{Unif}(S_d)$ be independently distributed. We then again define the disorder layer as
\begin{equation}
    \mathrm{D} = \mathrm{d}_1 \times \cdots \times \mathrm{d}_{L},
\end{equation}
while the dynamical map is given by
\begin{equation}\label{TR-circuit-ensemble}
\mathrm{F} = \mathrm{D} \cdot \mathrm{F}_{\text{e}} \cdot \mathrm{D}^{-1} \cdot \mathrm{F}_{\text{o}}.
\end{equation}
In the following we refer to this ensemble of permutation circuits as the \emph{time-reversal circuit ensemble} (TCE). 

In contrast to the dynamical map of CE (cf.~Eq.~\eqref{circuit-ensemble}) the two on-site disorder layers in Eq.~\eqref{TR-circuit-ensemble} are not sampled independently but are related by inversion. This is consistent with time-reversal symmetry as it ensures that the dynamical map in Eq.~\eqref{TR-circuit-ensemble} can be written as the product of two involutions $\mathrm{F} = \mathrm{Q} \cdot \mathrm{P}$ with
\begin{equation}\label{circuit-involutions}
    \mathrm{Q} =  \mathrm{D} \cdot \mathrm{F}_{\text{e}} \cdot 
    \mathrm{D}^{-1}  \quad \text{and} \quad \mathrm{P} = \mathrm{F}_{\text{o}}.
\end{equation}
The number of fixed points in both $\mathrm{Q}$ and $\mathrm{P}$ is given by
\begin{equation}
    q = p  = k_\mathrm{f}^{L/2},
\end{equation}
where $k_\mathrm{f}$ is the total number of fixed points in an involution $\mathrm{f}$.

The permutation matrix corresponding to Eq.~\eqref{TR-circuit-ensemble} is again represented as in Eq.~\eqref{eq:diagramFloquet} with the only difference that the colours of the circles on the two rows are not independent (to account for the fact that the matrices are related by inversion).

Note that both CE and TCE form families of ensembles parametrised by the local two-body interaction $\mathrm f$. As we will see in the following sections, their properties vary substantially with the choice of this local map.

\subsection{Spectral trace moments via space time duality}
\label{sec:duality}

\subsubsection{Space transfer matrix and its symmetry}

\begin{figure*}[t!]
    \centering
    \includegraphics[width=\textwidth]{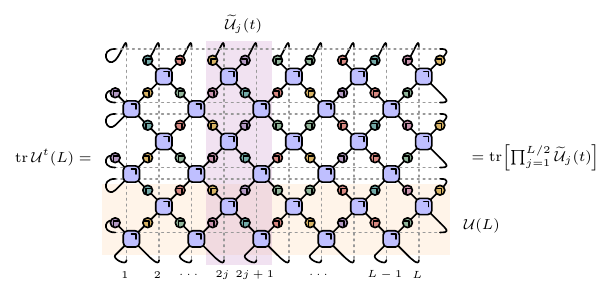}
    \caption{{Illustration of the space-time duality. For permutation circuits, the spectral trace $Z_F(t) = \operatorname{tr} \mathcal{U}^{t}(L)$ is a contraction of the tensor network with periodic boundary conditions in both space and time. Contraction along time gives the trace of the $t$-step evolution operator. Contraction along space gives the same quantity as the trace of an ordered product of space transfer matrices. Note that due to inhomogeneous disorder, the space transfer matrix $\widetilde{\mathcal{U}}_j(t)$ depends explicitly on the spatial position $j$.}}
    \label{fig:space-time-duality}
\end{figure*}

Our main objective is to characterize the statistics of periodic orbits in the permutation-circuit ensembles introduced above. To this end, we begin by investigating the first moment of the spectral trace
\begin{equation}\label{circuits-SFF}
    K_1^{\mathcal{E}}(t,L) = \mathbb{E}_{ \mathcal{E} }[ \tr \mathcal{U}^{t} (L)  ], \quad \mathcal{E} \in \{ \text{CE} , \text{TCE} \}.
\end{equation}
In spatially local circuits this quantity admits a useful representation in terms of a transfer matrix propagating in the spatial direction~\cite{Bertini_2018, Bertini_2021, Bertini_2026, bertini2026nonequilibrium}. To construct it, we introduce the space-time dual, $\widetilde U_\mathrm{f}$, of the local two-site permutation gate $U_\mathrm{f}$ by means of the following index reshuffling
\begin{equation}\label{eq:dual-gate}
    \langle k l \vert \widetilde{U}_{\mathrm f} \vert i j \rangle
    =
    \begin{tikzpicture}[baseline=-0.5ex, scale=1]
    
    
        \draw[thick] (-0.5,-0.5) -- (0.5,0.5);
    
        \draw[thick] (-0.5,0.5) -- (0.5,-0.5);
    
        \draw[thick,fill=bertiniblue,rounded corners=2pt](-0.25,-0.25) rectangle (0.25,0.25);
    
    
        \draw[thick](0,0.15) -- (0.15,0.15) -- (0.15,0);
    
    
        \node[above,inner sep=2pt] at (-0.5,0.5){\small $i$};
    
        \node[above,inner sep=2pt] at (0.5,0.5){\small $k$};
    
    
        \node[below,inner sep=2pt] at (-0.5,-0.5){\small $j$};
    
        \node[below,inner sep=2pt] at (0.5,-0.5){\small $l$};
    
    \end{tikzpicture}
    =
    \langle i k \vert U_{\mathrm f} \vert j l   \rangle .
\end{equation}
As illustrated in Fig.~\ref{fig:space-time-duality}, using the space-time dual matrix $\widetilde U_\mathrm{f}$ we can rewrite Eq.~\eqref{circuits-SFF} as 
\begin{equation}
\label{space-T-SFF}
    K_{1}^{\mathcal{E}}(t,L) = \mathbb{E}_{\mathcal{E}}  [ \tr \prod_{j=1}^{L/2} \widetilde{\mathcal{U}}_j^{\mathcal{E}}(t)].
\end{equation}
Here we introduced the \emph{space transfer matrix}, $\widetilde{\mathcal{U}}_j^{\mathcal{E}} (t)$, that acts on a temporal lattice of $2t$ sites and takes the following brickwork form
\begin{equation}
\label{eq:transfer-matrix}
 \widetilde{\mathcal{U}}_j^{\mathcal{E}}(t) = \widetilde{\mathcal U}^{(e)}(t)  \mathcal D_{2j-1}^{\mathcal{E}}(t) \widetilde{\mathcal U}^{(o)}(t)  (\mathcal D_{2j}^{\mathcal{E}}(t))^T, 
\end{equation}
where we introduced the product operator 
\be
 \mathcal D_j^{\mathcal{E}}(t) = \begin{cases} 
\displaystyle  \prod_{k=1}^{t} (U^{\phantom{T}}_{d^{(\rm e)}_{j}})_{2k} (U^T_{d^{(\rm o)}_{j}})_{2k-1} & {\mathcal{E}}={\rm CE} \\
\displaystyle  \prod_{k=1}^{2t} (U_{d_{j}})_k & {\mathcal{E}}={\rm TCE}
\end{cases},
\ee
encoding the disorder and the disorder-free brickwork matrices 
\be
\!\!\widetilde{\mathcal U}^{(e)}(t) \!=\! \prod_{k=1}^{t} ( \widetilde{U}_{\mathrm f})_{2k, 2k+1}, \,\,\, \widetilde{\mathcal U}^{(o)}(t) \!=\! \prod_{k=1}^{t} ( \widetilde{U}_{\mathrm f})_{2k-1, 2k}.
\ee
Note that the trace in Eq.~\eqref{circuits-SFF} imposes periodic boundary conditions on the temporal lattice, i.e., we have $2t+1\equiv 1$.

We now turn to identifying the symmetry of the space transfer matrix. The main observation is that in circuit ensembles the disorder is periodic in time, i.e., the same permutation $\mathrm{F}$ is repeated at every Floquet period. Therefore, the disorder appearing in the dual representation is homogeneous along the temporal direction: it repeats itself every other site. Combing this with the brickwork structure of Eq.~\eqref{eq:transfer-matrix}, and with the periodicity of the temporal lattice, we then have that the space transfer matrix is invariant under periodic time translations of two temporal sites. Namely, it fulfils 
\begin{equation}\label{T-cyclic-symmetry}
    [ \widetilde{\mathcal{U}}_{j}^{\mathcal{E}}(t) , \hat{c} ] =0,
\end{equation}
where $\hat{c}$ is the two-site shift operator acting on basis states as  
\begin{equation}\label{two-site-translation}
    \hat{c} | i_1 i_2 \ldots i_{2t-1} i_{2t} \rangle = |i_{2t-1} i_{2t} i_1 i_2 \ldots i_{2t-3} i_{2t-2} \rangle.
\end{equation}
This operator generates a cyclic group $C_{t}$. 

The TCE space transfer matrix possesses an additional invariance. Since the local interaction $\mathrm f$ is an involution, its permutation matrix is symmetric, $U_{\mathrm{f}}^{T} = U_{\mathrm{f}}$, and the dual gate is \emph{reflection symmetric}, i.e.
\begin{equation}\label{dual-parity-symmetry}
    \langle ij | \widetilde{U}_\mathrm{f} | kl \rangle = \langle ji | \widetilde{U}_\mathrm{f} |lk \rangle\,.
\end{equation}
This means that
\be
 [ \widetilde{\mathcal{U}}^{(\rm o)}(t) , \hat{r} ] =  [\widetilde{\mathcal{U}}^{(\rm e)}(t) , \hat{r} ] =0,
\ee
where we introduced the $2t$ sites reflection operator acting on basis states as 
\begin{equation}
    \hat{r} | i_1 i_2 \ldots i_{2t-1} i_{2t} \rangle = | i_{2t}  i_{2t-1}  \ldots  i_2  i_1  \rangle.
\end{equation}
Since the matrix $\mathcal D_j^{\mathrm{TPC}}(t)$ is also reflection symmetric, together with Eq.~\eqref{T-cyclic-symmetry}, the TCE space transfer matrix fulfils 
\begin{equation}\label{T-dihedral symmetry}
[ \widetilde{\mathcal{U}}_j^{\text{TCE}}(t) , \hat{r} ] = 0.
\end{equation}
The operators $\hat{c}$ and $\hat{r}$ satisfy the relations in Eq.~\eqref{dihedral-relations}, and, therefore, generate the Dihedral group $D_{t}$. Hence, the time-reversal symmetry enlarges the symmetry of the space transfer matrix from $C_t$ to $D_t$. 

Putting everything together we conclude that the symmetry group $\tilde G^{\mathcal E}_t$ of the space transfer matrix fulfils
\begin{equation}
\tilde G^\text{CE}_t=G^\text{RPE}_t=C_t,\qquad 
\tilde G^\text{TCE}_t=G^\text{TRPE}_t=D_t.
\end{equation}
Namely, it coincides with the group $G^{\mathcal E}_t$ in Eq.~\eqref{eq:symmetry-group}.

\subsubsection{Spectral trace moments via space-transfer-matrix spectrum}

The main advantage of the space-transfer-matrix representation is that the disorder permutations in different spatial unit cells are independent. Consequently, the disorder average factorises along the spatial direction. We therefore introduce the disorder-averaged space transfer matrix
\begin{equation}\label{averaged-space-transfer}
    \mathbb{T}_1^{\mathcal{E}} (t) = \mathbb{E}_{\mathcal{E}} [ 
    \widetilde{\mathcal{U}}^{\mathcal{E}}_j(t)], \quad \mathcal{E} \in \{ \text{CE}, \text{TCE} \}, 
\end{equation}
in terms of which the first moment of the spectral trace takes the simple form
\begin{equation}
\label{eq:SFF-transfer-averagerep}
    K_1^{\mathcal E}(t,L)
    =
    \tr\!\left[
        \left(\mathbb T_1^{\mathcal E}(t)\right)^{L/2}
    \right].
\end{equation}
Note that the average in Eq.~\eqref{averaged-space-transfer} does not depend on the choice of $j$  since the disorder is identically distributed along the system.

Using Eq.~\eqref{eq:SFF-transfer-averagerep} one can see that the large $L$ behaviour of the $K_1^{\mathcal{E}}(t,L)$ is controlled by the spectrum of the averaged space transfer matrix. Let
\begin{equation}
    \text{Spec}(\mathbb{T}_{1}^{\mathcal{E}}(t)) = \{ \lambda_{i}(t) \}. 
\end{equation}
where the eigenvalues are ordered according to their magnitude. Eq.~\eqref{eq:SFF-transfer-averagerep} then gives
\begin{equation}
    K_{1}^{\mathcal{E}}(t,L) = \sum_{i} \lambda_{i}^{L/2}(t).
\end{equation}
We distinguish two cases:
\begin{enumerate}
 \item The eigenvalue $1$ has multiplicity $m_1(t)$, while all remaining eigenvalues lie strictly inside the unit circle
    \begin{equation}
        \lambda_1 = \ldots = \lambda_{m_1} = 1, \quad |\lambda_{m_1+1}|<1.
    \end{equation}
In this case, the thermodynamic limit $L\rightarrow \infty$ of $K_1$ exists and is given by
    \begin{equation}\label{eq:K1-m1}
        K_1^{\mathcal{E}}(t) = \lim_{L \rightarrow \infty} K_1^{\mathcal{E}} (t,L) = m_1(t).
    \end{equation}
\item The leading eigenvalue is non-degenerate in modulus. At large $L$, the $K_1$ then behaves as
    \begin{equation}\label{K_1-asymptotics}
        K_1^{\mathcal{E}}(t,L) \sim \lambda_{1}^{L/2}(t).
    \end{equation}

\end{enumerate}
Although these two cases do not exhaust all possible scenarios, they
are the only ones relevant for the analysis in the following sections.

A similar approach can be used to analyse the higher moments of the spectral trace. In that case one defines an $n$-replica averaged space transfer matrix via
\begin{equation}
\label{n-replica-space-transfer}
    \mathbb{T}_{n}^{\mathcal{E}} (t) = \mathbb{E}_{\mathcal{E}} [  ( \widetilde{\mathcal{U}}_j^{\mathcal{E}} (t))^{\otimes n}  ], \quad \mathcal{E} \in \{ \text{CE} , \text{TCE}  \}.
\end{equation}
Then, similarly to Eq.~\eqref{eq:SFF-transfer-averagerep}, the $n$-th moment of the spectral trace is given by
\begin{equation}
    K_n^{\mathcal{E}}(t,L) = \tr  [ ( \mathbb{T}_{n}^{\mathcal{E}}(t) )^{L/2}  ]
\end{equation}
Thus, the problem of computing the moments of the spectral trace can be reduced to the spectral analysis of the averaged space transfer-matrices in Eq.~\eqref{n-replica-space-transfer}.

\section{Orbits in dual permutation circuits}
\label{Sec-DR-circuits}

Let us now specialise the treatment to a special type of local permutation circuits: \emph{dual permutation circuits}. We define the latter as the local permutation circuits where also the dual gate $\widetilde{U}_{\mathrm{f}}$ (cf.\ Eq.~\eqref{eq:dual-gate}) is a permutation matrix. This means that we can write 
\begin{equation}
\label{dual-for-DR}
    \widetilde{U}_{\mathrm{f}} = U_{\widetilde{ \mathrm{f} }  }  = \sum_{i,j} | \widetilde{ \mathrm{f} } (i,j) \rangle \bra{i,j},
\end{equation}
for some permutation map $\widetilde{\mathrm f}  \in S_{d^2}$. As it is obvious from the above condition, the dual-permutation property is imposed on the level of a single two site permutation $\mathrm f$: we call \emph{dual permutations} the $\mathrm f \in S_d^2$ fulfilling Eq.~\eqref{dual-for-DR} and \emph{dual-permutation gates} the corresponding matrices $U_{{\mathrm{f}}}$. For circuits made of such gates, the dynamics in both the space and time directions are represented by a deterministic reversible evolution. Note that for the circuit ensembles CE and TCE to be restricted to dual permutations one just needs to impose the constraint $ \widetilde{U}_{\mathrm{f}} = U_{\widetilde{ \mathrm{f}}}$ on the disorder free part. The addition of on-site disorder cannot break the dual-permutation property.

For DP circuits each space transfer matrix $\widetilde{\mathcal{U}}_j^{\mathcal{E}}(t)$ is a permutation matrix. Therefore, the spectrum of the average space transfer matrix $\mathbb{T}_1^{\mathcal{E}}(t)$ must lie inside the unit circle
\begin{equation}
    \text{Spec}\left( \mathbb{T}^{\mathcal{E}}_1 (t) \right) \subset \{ z \in \mathbb{C} : |z|\leq1 \}.
\end{equation}
This means that for DP circuits the computation of $K_1^{\mathcal{E}}(t)$ reduces to identifying the eigenvectors of $\mathbb{T}^{\mathcal{E}}_1 (t)$ corresponding to unit-magnitude eigenvalues. The DP property, together with the symmetry of the space transfer matrix, is enough to explicitly construct a universal set of such vectors: this yields universal lower bounds on the multiplicity of invariant states for any dual-permutation circuit ensemble. Whether these bounds are saturated depends on the particular choice of $\mathrm f$ as additional symmetries of the local gate may generate extra invariant states (we provide explicit examples in Sec.~\ref{sec:numerics}).
We remind the reader that we call a dual-permutation gate \textit{generic} if the states constructed from the temporal symmetries of its space transfer-matrix span the entire invariant subspace. For such generic gates the bounds are saturated, and the first spectral-trace moment coincides with the corresponding random-permutation prediction. 

In the following subsections we explicitly determine these bounds. We first focus on the one-replica case and show that the bounds on the averaged spectral trace in random permutation circuits coincide with the random permutation results discussed in Sec.~\ref{sec:random-perm}. We then extend the construction to the $n$-replica case and determine the conditions under which the correspondence with random permutations persists for higher moments of the spectral trace. Importantly, we find that strict agreement ceases to exist for a fixed local dimension above a specific replica number. Finally, we explicitly count the number of independent invariant states and show that, unlike the moments of the spectral trace, the bounds on orbit correlation functions agree with the random permutations predictions at sufficiently large times, for any finite local dimension $d$ and replica number $n$.

Before describing the construction of invariant states, let us first identify what is the corresponding random-permutation ensemble for the case of dual-permutation TCE. As discussed in Secs.~\ref{sec:random-perm} and~\ref{sec:circuits}, in the presence of time-reversal symmetry both the circuit ensemble and the random permutation ensemble depend on two non-trivial parameters. Namely, the numbers $p$ and $q$ of cycles of the two involutions forming the global permutation operator. The latter should be fixed to the same values before comparing the two ensembles. It is easy to find $p$ and $q$ for the TCE of dual permutations. Indeed, on the level of $U_\mathrm f$, the fixed point condition is equivalent to 
\begin{equation}
\label{eq:fixedpointlocal}
    U_\mathrm f | ik\rangle = | ik  \rangle \quad \Leftrightarrow \quad \widetilde U_\mathrm f | kk \rangle =| ii \rangle.
\end{equation}
Recalling that time-reversal symmetry implies that the dual gate is reflection symmetric (see Sec.~\ref{sec:circuits}), we have that the second equality in Eq.~\eqref{eq:fixedpointlocal} holds for all $k\in \mathbb Z_d$. Therefore, all dual-permutation gates with time reversal symmetry have exactly $d$ fixed points and circuits constructed from such gates have 
\begin{equation}
    q = p = d^{L/2} = \sqrt{|X_{L}|},
\end{equation}
where $X_{L}$ is the circuit's phase space. For $L\to\infty$ these values follow the scaling limit in Eq.~\eqref{fixed-points-scaling}.

\subsection{Averaged Spectral Trace in Dual-Permutation Circuits}\label{invariant-vectors-1replica}

We begin with the first moment of the spectral trace in dual-permutation circuits. The construction of invariant states relies on a simple observation: whenever a permutation maps a set of configurations onto itself, it leaves the flat sum of the corresponding basis states invariant, since it merely reorders the terms in the sum. The simplest example is a flat sum over the full configuration space $\mathbb{Z}_d^{2t}$. In a dual-permutation circuit, the space transfer matrix $\widetilde{\mathcal{U}}_j^{\mathcal{E}}$ is a permutation matrix for every disorder realisation. Hence
\begin{equation}\label{eq:full-space-state}
    \widetilde{\mathcal{U}}_j^{\mathcal{E}}
    \sum_{\underline{i}\in\mathbb{Z}_d^{2t}} \ket{\underline{i}}
    =
    \sum_{\underline{i}\in\mathbb{Z}_d^{2t}} \ket{\underline{i}}.
\end{equation}
Since the same state is invariant for every disorder realization, it is also
invariant under the disorder-averaged space transfer matrix,
\begin{equation}\label{eq:full-space-state-averaged}
    \mathbb{T}_1^{\mathcal{E}}(t)
    \sum_{\underline{i}\in\mathbb{Z}_d^{2t}} \ket{\underline{i}}
    =
    \sum_{\underline{i}\in\mathbb{Z}_d^{2t}} \ket{\underline{i}}.
\end{equation}
The construction above uses only the permutation structure of the space transfer matrix. Its temporal symmetry given in Eq.~\eqref{eq:symmetry-group}, however, also holds for every disorder realisation and allows us to identify additional invariant states. The idea is that, because of the symmetry, the space transfer matrix only connects together subsets of configurations and a flat sum over each distinct subset gives us an invariant state as in Eq.~\eqref{eq:full-space-state-averaged}.

To formalise this intuition we introduce the \emph{stabiliser} $\operatorname{Stab}_{\mathcal{E}}(\underline{i})$ of a given configuration $\underline{i}\in\mathbb{Z}_d^{2t}$, which is defined as the maximal subgroup of the temporal symmetry group $G_t^{\mathcal{E}}$ that leaves $\underline{i}$ invariant. Namely 
\begin{equation}
    \operatorname{Stab}_{\mathcal{E}}(\underline{i})
    = \bigl\{g\in G_t^{\mathcal{E}} :
             g(\underline{i})=\underline{i}\bigr\}.
\end{equation}
Every disorder realisation of the space transfer matrix preserves this stabiliser. Indeed, let $\underline{i}'$ be the image of $\underline{i}$ under the permutation induced by $\widetilde{\mathcal{U}}_j^{\mathcal{E}}$. Since the transfer matrix commutes with the action of $G_t^{\mathcal{E}}$, we have
\begin{equation}
    \hat{g}\ket{\underline{i}'}
    = \widetilde{\mathcal{U}}_j^{\mathcal{E}}
      \hat{g}\ket{\underline{i}},
    \qquad g\in G_t^{\mathcal{E}}.
\end{equation}
Hence, $g$ fixes $\underline{i}'$ if and only if it fixes $\underline{i}$. Thus each realisation $\widetilde{\mathcal{U}}_j^{\mathcal{E}}$ permutes the configurations with a given stabiliser among themselves. Summing them together we then find an invariant state. 

Specifically, for each subgroup $H\leq G_t^{\mathcal{E}}$, we define the \emph{exact-stabiliser state} as the flat sum over all configurations whose stabiliser is exactly $H$
\begin{equation}
\label{eq:exact-stab-stateMT}
    \ket{e_H^{\mathcal{E}}}
    = \sum_{\substack{\underline{i}\in\mathbb{Z}_d^{2t}\\
        \operatorname{Stab}_{\mathcal{E}}(\underline{i})=H}}
      \ket{\underline{i}}.
\end{equation}
Each such sum is invariant under every realisation and hence under the disorder-averaged space transfer matrix
\begin{equation}\label{T1-exact-stab}
 \widetilde{\mathcal{U}}_j^{\mathcal{E}}(t)\ket{e_H^{\mathcal{E}}} = \mathbb{T}_1^{\mathcal{E}}(t)\ket{e_H^{\mathcal{E}}}=\ket{e_H^{\mathcal{E}}},
    \quad \forall H\leq G_t^{\mathcal{E}}.
\end{equation}

Note that exact-stabiliser states associated with distinct subgroups have disjoint supports. Therefore they are orthogonal, and they give a symmetry-resolved decomposition of the full flat state in
Eq.~\eqref{eq:full-space-state-averaged}
\begin{equation}
    \sum_{\underline{i}\in\mathbb{Z}_d^{2t}}\ket{\underline{i}}
    = \sum_{H\leq G_t^{\mathcal{E}}}\ket{e_H^{\mathcal{E}}}.
\end{equation}
The dimension of their span is thus equal to the number of nonzero states.

For the CE, the states in Eq.~\eqref{eq:exact-stab-stateMT} admit an explicit expression. To present it, let us group adjacent indices into two-site cells
\be
\label{eq:cells}
x_\tau=(i_{2\tau-1},i_{2\tau})\in\mathbb{Z}_d^2
\ee 
so that the generator $c$ (cf.\ Eq.~\eqref{eq:defGenC}) shifts the configuration by one cell. Now consider the subgroup $H_T\leq C_t$ generated by $c^T$, with ${T\mid t}$. A configuration is invariant under $H_T$ if and only if it consists of $t/T$ repetitions of $x=(x_1,\ldots,x_T)$, so that 
\be
\ket{\underline{i}}=\ket{x}^{\otimes t/T}.
\ee 
Its stabiliser is exactly $H_T$ if and only if the smallest period of $x$ under cyclic shifts is $T$. Denoting this period by $\operatorname{per}(x)$, we obtain
\begin{equation}
    \ket{e^{\mathrm{CE}}_{H_T}}
    =
    \sum_{\substack{x\in(\mathbb{Z}_d^2)^T\\
                    \operatorname{per}(x)=T}}
    \ket{x}^{\otimes t/T}.
\end{equation}

Similarly, for the TCE, each subgroup $H\leq D_t$ gives a nonzero exact-stabiliser state for $d\geq2$. This can be verified by explicit construction (and follows from our discussion in Sec.~\ref{sec:ranksec}). Thus, for both ensembles, the exact-stabiliser states yield the following lower bounds on the dimension of the invariant subspace
\begin{equation}\label{eq:boundm1secCE}
\begin{aligned}
    m_1^{\mathrm{CE}}(t)
    &\geq \bigl|\{H\leq C_t\}\bigr| = K_1^{\mathrm{RPE}}(t),\\
    m_1^{\mathrm{TCE}}(t)
    &\geq \bigl|\{H\leq D_t\}\bigr| = K_1^{\mathrm{TRPE}}(t).
\end{aligned}
\end{equation}
where $K_1^{\mathrm{RPE}}(t)$ and $K_1^{\mathrm{TRPE}}(t)$ are the all-to-all random permutation results discussed in Sec.~\ref{sec:random-perm} (cf.\ Eqs.~\eqref{eq:K1RPE} and \eqref{TRP-K1-result}). 

Assuming that there are no other unimodular eigenvalues of $\mathbb{T}_{1}^{\mathcal{E}}$ besides those corresponding to the constructed states (i.e. that the map $\rm f$ is generic) we then find 
\begin{equation}\label{eq:asyCE}
\begin{aligned}
    \lim_{L\to\infty}K_1^{\mathrm{CE}}(t,L)
    &= K_1^{\mathrm{RPE}}(t),\\
    \lim_{L\to\infty}K_1^{\mathrm{TCE}}(t,L)
    &= K_1^{\mathrm{TRPE}}(t).
\end{aligned}
\end{equation}

\subsection{Higher Moments}\label{sec:higher-moments}

To apply the same construction for higher moments of the spectral trace, we first need to identify the symmetry group of the $n$-replica space-transfer matrix. First, we note that the $n$-replica space-transfer matrix $(\widetilde{\mathcal U}_j^{\mathcal E})^{\otimes n}$ inherits the temporal symmetries of each replica. In particular, it commutes with independent transformations $(g_1,\ldots,g_n)\in (\tilde G_t^{\mathcal E})^n$, where $g_a$ acts in replica $a$. Since the same transfer matrix acts in every replica, it also commutes with permutations of the replicas. For $\sigma\in S_n$, the corresponding operator acts as
\begin{equation}
 \hat\sigma
 \bigl(|\underline i_1\rangle\otimes\cdots
       \otimes|\underline i_n\rangle\bigr)
 =|\underline i_{\sigma^{-1}(1)}\rangle\otimes\cdots
       \otimes|\underline i_{\sigma^{-1}(n)}\rangle,
\end{equation}
on a basis of the replicated space (we recall that $\underline{i}_a \in \mathbb{Z}_{d}^{2t}$). Permuting the replicas also permutes their individual temporal transformations, as expressed by the conjugation relation
\begin{equation}
 \hat\sigma
 (\hat g_1\otimes\cdots\otimes\hat g_n)
 \hat\sigma^{-1}
 =\hat g_{\sigma^{-1}(1)}\otimes\cdots
       \otimes\hat g_{\sigma^{-1}(n)}.
\end{equation}
These are generically the only symmetries of the replicated transfer matrix. Therefore, we have that the full symmetry group of the $n$-replica space-transfer matrix is given by~\footnote{Note that, since these operations do not commute, the full symmetry group $W^{\mathcal E}_{t,n}$ is given by a semi-direct product rather than a direct one.} 
\begin{equation}
 W^{\mathcal E}_{t,n}=(\tilde G_t^{\mathcal E})^n\rtimes S_n. 
\end{equation}
This symmetry also survives disorder averaging because it holds for each realisation.

Having identified the symmetry group we are again in a position to construct a universal set of invariant states via the exact-stabiliser states of the subgroups $H \leq W^{\mathcal E}_{t,n}$. For a multi-replica configuration
$\boldsymbol{i}=(\underline{i}_1,\ldots,\underline{i}_n)$ with
$\underline{i}_a\in\mathbb{Z}_d^{2t}$ we denote its stabilizer as
\begin{equation}
    \operatorname{Stab}_{\mathcal{E}}(\boldsymbol{i})
    = \{w\in W_{t,n}^{\mathcal{E}}: w(\boldsymbol{i})=\boldsymbol{i}\},
\end{equation}
while the exact-stabilizer state for a subgroup $H \leq W_{t,n}^{\mathcal{E}}$ is given by
\begin{equation}\label{multi-exact-stab-state}
    |e^{\mathcal{E}}_H\rangle
    = \sum_{\substack{\boldsymbol{i}\in(\mathbb{Z}_d^{2t})^n\\
                      \operatorname{Stab}_{\mathcal{E}}(\boldsymbol{i})=H}}
      \ket{\boldsymbol{i}}.
\end{equation} 
For $n=1$, this definition reduces to Eq.~\eqref{eq:exact-stab-stateMT}. 

As before, these states are invariant under the disorder-averaged space-transfer matrix
\begin{equation}
    \mathbb{T}_n^{\mathcal{E}}(t) | e_{H}^{\mathcal{E}}\rangle = | e_{H}^{\mathcal{E}}\rangle, \quad \forall H \leq W_{t,n}^{\mathcal{E}},
\end{equation}
and the invariant subspace has size
\be
\bigl|\{H\leq W_{t,n}^{\mathcal E} :
               \ket{e_H^{\mathcal E}}\neq 0\}\bigr|.
\ee
Here we used that, as in the one-replica case, states associated with distinct subgroups have disjoint supports and are hence linearly independent whenever they do not vanish. Note that, differently from the one-replica case, for $n>1$ it is not true that every subgroup of $W_{t,n}^{\mathcal E}$ can be a stabiliser~\footnote{For example, consider the CE and the subgroup $H_{\sigma}=C_t^n\rtimes\langle\sigma\rangle
    \leq W_{t,n}^{\mathrm{CE}}$,
where $\langle\sigma\rangle\leq S_n$ is generated by the cyclic permutation $\sigma=(1\,2\,\cdots\,n)$ of the replica labels. For a given configuration (cf.~Eq.~\eqref{eq:cells})
$\bm{x}=(\underline{x}_1,\ldots,\underline{x}_n),
    \quad \underline{x}_a\in(\mathbb Z_d^2)^t$,
to be invariant under $H_{\sigma}$ one needs: (i) $\underline{x}_a=(\alpha_a,\ldots,\alpha_a)$ for some $\alpha_a\in\mathbb Z_d^2$ (because of $C_t^n$); (ii) $\alpha_1=\cdots=\alpha_n$ (because of $\langle\sigma\rangle$). Thus every configuration fixed by $H_{\sigma}$ is also fixed by $W_{t,n}^{\mathrm{CE}}=C_t^n\rtimes S_n$. Since, for $n\geq 3$, $H_{\sigma}$ is a proper subgroup of $W_{t,n}^{\mathrm{CE}}$ we have that in this case the stabiliser state corresponding to $H_{\sigma}$ vanishes for every local dimension $d$.}. 

Once again, this means that for generic $\rm f$ we expect
\begin{equation}
    \lim_{L\to\infty}K_n^{\mathcal E}(t,L)
    = \bigl|\{H\leq W_{t,n}^{\mathcal E} :
               \ket{e_H^{\mathcal E}}\neq 0\}\bigr|. 
\end{equation}
For fixed $n$ and large enough $d$ it is again true that the r.h.s.\ of the above equation equals the $n$th spectral-trace moment of the corresponding random-permutation ensemble (TRPE in the presence of time-reversal symmetry and RPE in its absence). For finite $d$ and large enough $n$, however, some additional stabiliser states vanish causing the moments of permutation circuits to be strictly smaller than those of random permutation ensembles.

To illustrate this, consider the CE and the subgroup
\begin{equation}
    H_\rho=C_t^n\rtimes S_\rho\leq W_{t,n}^{\mathrm{CE}},
    \quad
    S_\rho=\prod_{B\in\rho}S_B,
\end{equation}
where $\rho\in\Pi_n$ is a partition of the replica labels $\{1,\ldots,n\}$ and $S_B$ is the full symmetric group on the labels in $B$. Invariance under $C_t^n$ requires each replica to be constant in its two-site cells, $\underline{x}_a=(\alpha_a,\ldots,\alpha_a)$ with $\alpha_a\in\mathbb Z_d^2$. The replica permutations that fix such a configuration are precisely those that permute replicas carrying the same cell value among themselves. Its stabiliser is therefore exactly $H_\rho$ if and only if
\begin{equation}
    \alpha_a=\alpha_b
    \quad\Longleftrightarrow\quad
    a\sim_\rho b.
\end{equation}
Each block of $\rho$ must thus carry a distinct cell value. Since there are $d^2$ such values, the exact-stabilizer state associated with $H_\rho$ is nonzero if and only if $|\rho|\leq d^2$. 

For the TCE, one can follow a similar reasoning by considering 
\begin{equation}
    H_\rho=D_t^n\rtimes S_\rho\leq W_{t,n}^{\mathrm{TCE}}.
\end{equation}
Since $D_t$ acts transitively on the $2t$ positions of each replica, invariance under $D_t^n$ requires all positions within replica $a$ to carry a single value $\alpha_a\in\mathbb Z_d$. There are therefore only $d$ values available to distinguish the blocks of $\rho$, and the corresponding exact-stabilizer state is nonzero if and only if $|\rho|\leq d$.

In the next subsection, we explicitly count all non-vanishing stabiliser states and provide an explicit formula for their rank for arbitrary value of $t$, the local dimension $d$ and the replica number $n$
\begin{equation}
\label{eq:rank-definition}
r_n^{\mathcal E}(t,d)
    :=\bigl|\{H\leq W_{t,n}^{\mathcal E} :
               \ket{e_H^{\mathcal E}}\neq 0\}\bigr|.
\end{equation}

\subsection{Rank formula: main idea and result}
\label{sec:ranksec}

To obtain a closed-form expression for the rank in Eq.~\eqref{eq:rank-definition}, we introduce the group of permutations of the temporal configuration space $X_{2t}=\mathbb Z_d^{2t}$ that commute with the action of $G_t^{\mathcal{E}}$
\begin{equation}\label{eq:sym-perm-main}
\begin{aligned}
    \operatorname{Sym}_{\mathcal{E}}(X_{2t})
    =
    \bigl\{
        \mathrm{F} \in \operatorname{Sym}(X_{2t}) : \quad
        \mathrm{F}(g\underline{i}) = g\mathrm{F}(\underline{i}), \\
        \quad \forall\, g \in G_t^{\mathcal{E}},\
        \forall\, \underline{i} \in X_{2t}
    \bigr\}.
\end{aligned}
\end{equation}
Here $\operatorname{Sym}(X_{2t})$ denotes the set of all possible permutations of the temporal configuration space $X_{2t}$. Note that for dual-permutation circuits the space transfer matrix $\widetilde{\mathcal{U}}_j$ is a permutation matrix that commutes with $G_t^{\mathcal{E}}$. Thus, its action on configurations defines an element of $\operatorname{Sym}_{\mathcal{E}}(X_{2t})$.

The key observation is that two $n$-replica configurations have the same stabiliser in $W_{t,n}^{\mathcal{E}}$ if and only if they can be mapped one to another by a $G_{t}^{\mathcal{E}}$-symmetric permutation. Namely, we have 
\begin{lemma}
\label{lm:main-lemma}
For two given configurations $\boldsymbol{i},\boldsymbol{i}'\in X_{2t}$ these two facts are equivalent: 
\begin{itemize}
\item[a)] $\operatorname{Stab}_{\mathcal{E}}(\boldsymbol{i})= \operatorname{Stab}_{\mathcal{E}}(\boldsymbol{i}')$. 
\item[b)] ${\exists\, \mathrm{F} \in \operatorname{Sym}_{\mathcal{E}}(X_{2t})}$ such that 
    ${\mathrm{F}^{\times n}(\boldsymbol{i}) = \boldsymbol{i}'}$.
\end{itemize}
\end{lemma}
Here we set $\mathrm{F}^{\times n}(\boldsymbol{i}) = (\mathrm{F}(\underline{i}_1),\ldots,\mathrm{F}(\underline{i}_n))$. Lemma~\ref{lm:main-lemma} extends Lemma~3 of Ref.~\cite{Castillo_Ramirez_2017} to the multi-replica case and its proof is provided in Appendix~\ref{app:proof-of-the-rank}.

Lemma~\ref{lm:main-lemma} implies that each nonzero exact-stabiliser state $|e_H^{\mathcal{E}} \rangle$ can be expressed by applying all elements from $\text{Sym}_{\mathcal{E}}(X_{2t})$ on some configuration with stabiliser $H$. Choosing any representative $\boldsymbol{i}$ with $\operatorname{Stab}_{\mathcal{E}}(\boldsymbol{i})=H$, we obtain
\begin{equation}\label{eq:stabilizer-Symorbit}
    |e_H\rangle
    \propto
    \sum_{\mathrm{F} \in \operatorname{Sym}_{\mathcal{E}}(X_{2t})}
    U_{\mathrm{F}}^{\otimes n} |\boldsymbol{i}\rangle,
\end{equation}
where $U_{\mathrm{F}}$ is the permutation matrix representing $\mathrm{F}$. Since $\widetilde{\mathcal{U}}_j$ represents an element of this group, $\widetilde{\mathcal{U}}_j^{\otimes n}$ permutes the terms in the sum and thus obviously leaves such state invariant.

We can now count the number of distinct states of the form in Eq.~\eqref{eq:stabilizer-Symorbit} by noting that, within each replica, $G_t^{\mathcal{E}}$-symmetric permutations can exchange isomorphic $G_t^{\mathcal{E}}$-orbits of the configuration space or act within each such orbit separately (cf.~Theorem~3 of \cite{Castillo_Ramirez_2017} or Eq. \eqref{eq:action-of-F}). The resulting formula for $r_n^{\mathcal E}(t,d)$, reported in Eq.~\eqref{eq:rank-counting-formula}, depends only on the subgroup structure of $G_t^{\mathcal{E}}$ and the multiplicities of the corresponding orbit types. A more compact expression of the result can be obtained considering the \emph{exponential generating function} of the rank, i.e., 
\begin{equation}
    \mathcal{R}^{\mathcal{E}}_z(t,d)
    = \sum_{n=0}^{\infty} r_n^{\mathcal{E}}(t,d)\frac{z^n}{n!},
    \qquad r_0^{\mathcal{E}}(t,d)\equiv1.
\end{equation}
For this quantity we obtain the following explicit expressions
\begin{align}
  \mathcal{R}^{\mathrm{CE}}_z(t,d) &= \prod_{T\mid t} E_{\ell_T(d)}\!\!\left[\frac{e^{Tz}-1}{T}\right],\label{eq:rank-CE}\\
  \mathcal{R}^{\mathrm{TCE}}_z(t,d) &= \prod_{T\mid t} \!E_{A_T(d)}\!\!\left[\frac{e^{2Tz}-1}{2T}\right]\! \left(E_{B_T(d)}\!\! \left[\frac{e^{Tz}-1}{\varepsilon_T}\right]\right)^{\varepsilon_T}\mkern-16mu.\notag
\end{align}
Here we set ${\varepsilon_T=\gcd(2,T)}$, used $E_l(x)$ to denote the truncated exponential series,
\begin{equation}
E_l(x)=\sum_{k=0}^{l}\frac{x^k}{k!},
\end{equation}
and introduced the cut-offs $\ell_T(d)$, $A_T(d)$ and $B_T(d)$ as in Eqs.~(\ref{eq:cut-off1},\ref{eq:cut-off2}).

For generic dual-permutation circuits in the limit $L\to\infty$, the
rank generating function coincides with the moment-generating function
of the spectral trace
\begin{equation}
    \mathcal{R}^{\mathcal{E}}_z(t,d)
    = \lim_{L\to\infty}
      \mathbb{E}_{\mathcal{E}}\!\left[e^{zZ_{\mathrm{F}}(t)}\right].
\end{equation}
Moreover, one can show that for dual-permutations the orbit counts $N_T$ at distinct periods are independent (it follows from a calculation of the multi-time spectral-trace moments in Eq.~\eqref{eq:multi-time-moments} analogous to the one described here). Therefore, recalling  $Z_{\mathrm{F}}(t)=\sum_{T\mid t}N_T$, we can identify the factors indexed by $T$ in Eq.~\eqref{eq:rank-CE} with the moment-generating functions of $N_T$ recovering Eq.~\eqref{DR-generating-function} and Eq.~\eqref{DR-generating-function2}.

\subsection{Connection to random permutations from the perspective of Weingarten calculus}

To conclude this section, let us point out a direct correspondence between the calculation discussed here and the one of spectral-trace moments for random permutations. To make the connection more direct let us introduce the group average 
\begin{equation}
    \mathbb{U}_{t,n}^{\mathcal{E}}
    =
    \frac{1}{|\operatorname{Sym}_{\mathcal{E}}(X_{2t})|}
    \sum_{\mathrm{F}\in\operatorname{Sym}_{\mathcal{E}}(X_{2t})}
    U_{\mathrm{F}}^{\otimes n},
\end{equation}
as a direct analogue of Eq.~\eqref{eq:projectordefinition}. This operator is the orthogonal projector onto the invariant subspace of the diagonal action of $\operatorname{Sym}_{\mathcal{E}}(X_{2t})$. Due to Lemma~\ref{lm:main-lemma}, the nonzero exact-stabiliser states form an orthogonal basis of this subspace (and its dimension gives their rank) just like the orthogonal partition states in Eq.~\eqref{eq:permutationbasis} provide the decomposition in Eq.~\eqref{projector-partitions}. Thus, the spectral moment in generic dual-permutation circuits can be written as
\begin{equation}
    K_{n}^{\mathcal{E}}(t) = \operatorname{tr} ( \mathbb{U}_{t,n}^{\mathcal{E}} ), \quad \mathcal{E} \in \{\text{CE}, \text{TCE} \}.
\end{equation}
This formula is a direct analog of Eq.~\eqref{eq:RPE_higher_trace} for random permutations.
Thus, one can see that the calculations of spectral-trace moments for random permutations and dual-permutation circuits differ only in how temporal symmetry enters. For random permutations, the average runs over the full permutation group, and the cyclic symmetry arises from the index contractions in the spectral trace in Eq. \eqref{eq:RPE_higher_trace}. In contrast, for dual-permutation circuits, temporal symmetry enters directly through the averaging group, which consists of the permutations of $X_{2t}$ that commute with $G_t^{\mathcal{E}}$. The same correspondence holds between dual-unitary circuits and random unitaries upon replacing the permutation-group averages by the corresponding Haar averages over unitary groups.

\section{Numerical analysis of orbits in permutation circuits}
\label{sec:numerics}

In this section we proceed with the numerical study of periodic orbits in the ensembles of permutation circuits defined in Sec.~\ref{sec:circuits}. For concreteness, we focus on the non-time reversal case~\footnote{The same analysis can be carried out for circuits with time-reversal symmetry, although the TRPE benchmark then exhibits a finite-size crossover. Equation~\eqref{short-orbits-distribution} gives the prediction for $N\to\infty$ at fixed $T$. However, the orbit of a uniformly sampled configuration in the time-reversal case has typical period of order $\sqrt{N}$ (see Ref.~\cite{Roberts_2009} for a derivation of the period distribution for fixed $T/\sqrt{N}$). Thus, when increasing $T$ at large but finite $N$, the value of $\mathbb{E}[N_T]$ crosses over from the fixed-period to the $T\propto \sqrt{N}$ behaviour.}. We look at two observables: the average number of points participating in the period-$T$ motion, i.e., the one-point function of $N_T$ (cf.\ Eq.~\eqref{cor-functions})
\begin{equation}
    C_{1}(T,L) = \mathbb{E}[N_T], 
\end{equation}
and the first moment of the spectral trace 
\begin{equation}
\label{c_1_k_1-numerics}
K_1(t,L) = \sum_{T|t} C_1(T,L). 
\end{equation}
To study them numerically we combine two methods:
\begin{itemize}
    \item[-] \textit{Spectral analysis of the disorder-averaged space transfer matrix} $\mathbb{T}_1(t)$, see Eq.~\eqref{averaged-space-transfer}. This approach allows us to determine the asymptotic behaviour of $K_1(t)$ at large system size $L$. Its main limitation is the exponential growth with $t$ of the dimension of $\mathbb{T}_1(t)$. In our simulations we reach up to $t=11$.  
    \item[-] \textit{Full orbit decomposition of the permutation circuit}. This approach allows us to compute $C_1(T,L)$ directly for a range of system sizes and subsequently extrapolate the results to the thermodynamic limit. Its main limitation is the exponential growth with $L$ of the phase-space dimension of the permutation circuit. In our simulations we reach up to $L=14$.
\end{itemize}
Since the permutation circuit ensemble is fully specified by a two-body permutation $\mathrm f\in S_{d^2}$, there are only finitely many such circuit ensembles for a given local dimension $d$. This makes it possible to perform an exhaustive classification of all interaction maps, at least for sufficiently small $d$.

Due to the particular implementation of the one-body disorder, however, not all two-body permutations $\mathrm f$ give rise to inequivalent ensembles. Indeed, combining $\mathrm f$ with products of one-body permutations
\begin{equation}
    \mathrm d^{(l)} = \mathrm d_1^{(l)} \times \mathrm d_2^{(l)},
    \qquad
    \mathrm d^{(r)} = \mathrm d_1^{(r)} \times \mathrm d_2^{(r)},
\end{equation}
according to
\begin{equation}
    \mathrm f
    \longrightarrow
    \mathrm d^{(l)}\cdot \mathrm f \cdot \mathrm d^{(r)}, 
\end{equation}
does not change the PC ensemble for arbitrary $\mathrm d_{1,2}^{(l)}, \, \mathrm d_{1,2}^{(r)}\in S_d$. \footnote{Note that this is true only for the case of the uniform disorder defined in \eqref{disorder} and \eqref{full-disorder}. }. In addition, inversion and parity transformations leave the orbit type of the circuit invariant. We therefore introduce the equivalence relation $\sim$ on $S_{d^2}$ as the equivalence relation generated by
\begin{equation}\label{equivalence-relation}
    \mathrm f \sim \mathrm d^{(l)} \cdot \mathrm  f \cdot \mathrm d^{(r)}, \quad \mathrm f \sim \mathrm f^{-1} , \quad \mathrm  f \sim \mathcal{R} \cdot \mathrm f \cdot \mathcal{R},
\end{equation}
where $\mathcal{R}(i,j) = (j,i)$ denotes a reflection. The set $S_{d^2}$ is thereby partitioned into equivalence classes labelling distinct ensembles of circuits. We denote the latter as  
\begin{equation}
    [ \mathrm f ] = \{ \mathrm h \in S_{d^2}: \, \, \mathrm h \sim \mathrm f \},
\end{equation}
so that we can write the quotient ensemble as 
\begin{equation}
  \mathfrak{F}_d =  S_{d^2} / \sim = \{ [ \mathrm f ]: \, \mathrm f \in S_{d^2} \}. 
\end{equation}
An exhaustive enumeration for the first few local dimensions gives the following numbers of equivalence classes 
\begin{equation}
    |\mathfrak{F}_2|=4,
    \quad
   |\mathfrak{F}_3|=124,
    \quad
  |\mathfrak{F}_4|=15\,829\,832,
\label{NumberOfDREquvClasses}    
\end{equation}
which is much smaller than the total number $(d^2)!$ of two-body permutations. It turns out that the equivalence classes can be combined into two groups: those where the magnitude of the leading eigenvalue $\lambda_1$ of the averaged space transfer matrix is equal to one, $|\lambda_1(t)|=1$, and those where it is bigger than one, $|\lambda_1(t)| > 1$. In the following we consider these two cases separately focussing on the case $d=3$. In the end, we also briefly comment on the cases of $d=2$ and $d=4$. 

\begin{figure*}[t!]
    \centering
    \includegraphics[width=\textwidth]{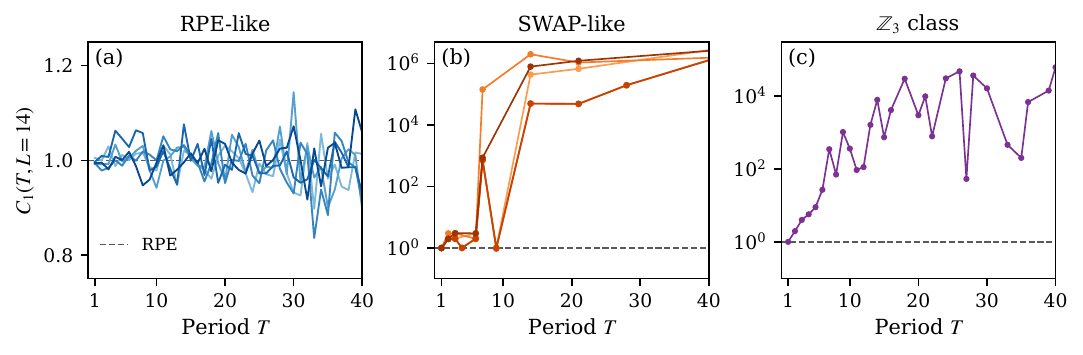}
    \caption{Orbit statistics for $d=3$ dual-permutation circuits.
    We compute $C_1(T,L)$ from the full orbit decomposition of each circuit realization for all gate equivalence classes listed in Table~\ref{tab:q=3}, with $L=14$ and $N_{\mathrm{samples}}=1.5\times10^{4}$.
    (a) For the RPE-like classes, $C_1(T,L)$ is close to the RPE prediction, with finite-size deviations controlled by the spectral gap of the space transfer matrix $\mathbb{T}_1(t)$.
    (b),(c) The SWAP-like classes and the exceptional $\mathbb{Z}_3$ class both exhibit substantially larger values of $C_1(T,L)$ than the RPE prediction.}    \label{fig:q=3classes}

\end{figure*}

\subsection{Equivalence classes with $|\lambda_1|=1$}
\label{classes-with-1}

For $d=3$, we find that $32$ out of $124$ equivalence classes have the property $|\lambda_1(t)| =1$. For all such classes the circuit permutation $\mathrm f$ can be chosen in such a way that the dual gate $\widetilde{U}_{\mathrm f}$ has the form in Eq.~\eqref{dual-for-DR}. However we have two distinct cases: the dual map $\widetilde{\mathrm{f}}: \mathbb{Z}_{d^2} \rightarrow \mathbb{Z}_{d^2}$ can either be reversible, i.e.\ $\widetilde{ \mathrm{f} }  \in S_{d^2}$, or irreversible, i.e.\ $\widetilde{ \mathrm{f} }  \notin S_{d^2}$. The former are the dual-permutation maps analysed in Sec.~\ref{Sec-DR-circuits} while we dub the latter \emph{dual deterministic} (DD) maps.

\subsubsection{Dual-permutation gates}
\label{sec:dualpermutationnum} 

\renewcommand{\arraystretch}{1.1}

\begin{table}[t!]
  \begingroup
\centering
\renewcommand{\arraystretch}{1.15}
\setlength{\tabcolsep}{7pt}

\hspace*{-1mm}
\begin{tabular}{c @{\hspace{8pt}} c @{\hspace{5pt}} c *{5}{c}}

\toprule
\# & Representative gate
& \multicolumn{6}{c}{Invariant space dimension} \\

$t$ & & & $2$ & $3$ & $4$ & $5$ & $6$ \\
\midrule

\fullrowcolor{Refcolor}
$\sigma_0(t)$ & -
& {} & $2$ & $2$ & $3$ & $2$ & $4$ \\

\midrule

\fullrowcolor{RMTcolor}
\multicolumn{8}{l}{
    \textbf{RPE-like classes}
    \quad
    \textit{(random-permutation statistics)}
} \\

\fullrowcolor{RMTcolor!55}
1 & $037426815$
& \multicolumn{6}{c}{} \\

\fullrowcolor{RMTcolor!55}
2 & $036472581$
& \multicolumn{6}{c}{} \\

\fullrowcolor{RMTcolor!55}
3 & $036148527$
& {} & $2$ & $2$ & $3$ & $2$ & $4$ \\

\fullrowcolor{RMTcolor!55}
4 & $036185274$
& \multicolumn{6}{c}{} \\

\fullrowcolor{RMTcolor!55}
5 & $036175824$
& \multicolumn{6}{c}{} \\

\midrule

\fullrowcolor{SWAPcolor}
\multicolumn{8}{l}{
    \textbf{SWAP-like classes}
    \quad
    \textit{(solitonic conserved quantities)}
} \\

\fullrowcolor{SWAPcolor!55}
6 & $036147582$
& {} & $3$ & $5$ & $14$ & $17$ & $87$ \\

\fullrowcolor{SWAPcolor!55}
7 & $036147258$
& {} & $4$ & $11$ & $60$ & $337$ &  $2546$ \\


\fullrowcolor{SWAPcolor!55}
8 & $036174528$
& {} & $3$ & $5$ & $13$ & $17$ & $67$ \\

\fullrowcolor{SWAPcolor!55}
9 & $036147285$
& {} & $3$ & $5$ & $13$ & $17$ & $67$ \\

\fullrowcolor{SWAPcolor!55}
10 & $036471825$
& {} & $3$ & $6$ & $15$ & $17$ & $127$ \\

\midrule

\fullrowcolor{Specialcolor}
\multicolumn{8}{l}{
    \textbf{Exceptional class}
    \quad
    \textit{(additional $\mathbb{Z}_3$ symmetry)}
} \\

\fullrowcolor{Specialcolor!55}
11 & $048561723$
& {} & $3$ & $5$ & $15$ & $14$ & $55$ \\

\bottomrule
\end{tabular}
\makeatletter
\global\let\CT@row@color\relax
\makeatother
\endgroup
\caption{
Equivalence classes of $d=3$ dual-permutation gates.  We group the 11 equivalence classes according to the invariant states of the space transfer matrix $\mathbb{T}_1(t)$ at short times.
In the RPE-like classes the invariant states described in Sec.~\ref{Sec-DR-circuits} exhaust the whole invariant space.
In the SWAP-like classes, solitonic charges give rise to additional invariant states.
The exceptional class has a $\mathbb{Z}_3$ type symmetry that also leads to additional invariant states.}
\label{tab:q=3}

\end{table}

For $d=3$ we find 11 equivalence classes of dual permutation circuits: all of them are reported in Table~\ref{tab:q=3} together with the number of unimodular eigenvalues of the space transfer matrix for short times. 

The first 5 classes saturate the lower bound in Eq.~\eqref{eq:boundm1secCE}. A numerical sampling of $C_{1}(T,L)$ for these rules is reported in the Fig.~\ref{fig:q=3classes}(a): we see that it matches the prediction from random permutation theory up to finite-size effects. Another 5 equivalence classes have a larger number of invariant states due to the presence of solitonic charges (cf.\ Ref.~\cite{Sharipov_2026, Holden_Dye_2025}). These charges are associated with inert (segments of) configurations, aka gliders, which retain their pattern after arbitrary collisions. The simplest example of such a rule is SWAP with $\mathrm f_{\text{SWAP}}(i,j) = \mathcal{R}(i,j) = (j,i)$.  The statistics of orbits for these classes are plotted in the Fig.~\ref{fig:q=3classes}(b). The number of orbits for such rules is much larger than one predicted by the RPE. Finally, we find one exceptional equivalence class. The orbit statistics of the latter, reported in the Fig.~\ref{fig:q=3classes}(c), exhibits qualitatively different behaviour from both the RPE-like and the SWAP-like classes. While the dynamics from general initial configurations show similar features to that of the RPE-like class, the orbit statistics deviates from it. The origin of the deviation from RPE predictions is a hidden $\mathbb{Z}_3$ symmetry of the \emph{disorder-averaged} transfer matrices. In Appendix~\ref{Z3App}, we construct the corresponding $\mathbb{Z}_3$ charges, demonstrate that they commute with the transfer matrices, and show that they give rise to extra eigenstates with unimodular eigenvalues.

\subsubsection{Dual-deterministic gates}

\begin{figure}[h]

    \centering

    \includegraphics[width=0.9\columnwidth]{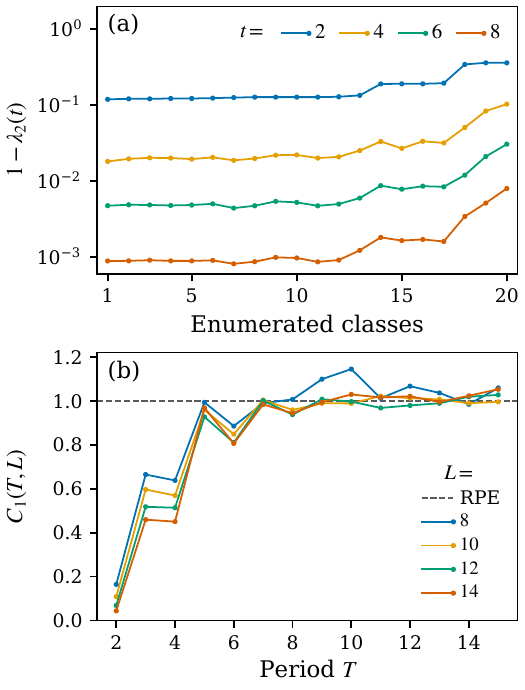}

    \caption{Analysis of $d=3$ dual-deterministic classes. (a) The subleading eigenvalue $\lambda_2(t)$ for dual-deterministic classes in a range of time $t$. For an exceptional class $012453867$ the data is not shown.  (b) One-point function $C_1(T,L)$ for dual-deterministic class with the rule $012436587$ in a range of system size $L$.}
    \label{fig:DDexample}
\end{figure}

For $d=3$ we find $21$ classes of dual-deterministic circuits. In these circuits, the dynamics in both space and time directions are deterministic, however, the space evolution is not reversible. The space transfer matrix $\mathbb{T}_1 (t)$ for these circuits has the following properties: First, since $\mathbb{T}_1(t)$ comes from an average of deterministic maps, its spectrum lies inside the unit circle. Second, its leading eigenvalue is equal to $1$ for any time $t$ and the corresponding left eigenvector is the flat state
\begin{equation}
    \sum_{\underline{i} \in \mathbb{Z}_d^{2t}} \bra{\underline{i} } \mathbb{T}_1 (t)  = \sum_{ \underline{i}  \in \mathbb{Z}_d^{2t}} \bra{ \underline{i} }.
\end{equation}
For $d=3$ in 20 out of 21 classes of dual deterministic circuits the sub-leading eigenvalue $\lambda_2(t) \in \mathbb{R}$ approaches $1$ exponentially fast (see Fig.~\ref{fig:DDexample}(a)), namely
\be
\label{eq:scalinglambda2}
\lambda_{2}(t)  \simeq 1- e^{-a t}, \qquad a>0. 
\ee 
Similarly, we see that for a fixed system size $L$ the short-time statistics of orbits deviates from the RPE prediction (the amount of short orbits is smaller) but for long times it approaches the RPE value, see Fig.~\ref{fig:DDexample}(b). We refer to the crossover scale $t_{\mathrm{Th}}(L)$ as the Thouless time. 

One class does not follow the this phenomenology as it features additional unit-magnitude eigenvalues of $\mathbb{T}_1(t)$. The latter are probably due to an extra symmetry similar to the previously discussed exceptional class of DP circuits. The representative gate of this class is given by 012453867 or
\be
\mathrm f (i,j) = (i, i+j \text{ mod } 3).
\ee

\subsection{Equivalence classes with $\lambda_1>1$}
\label{classes-more-1}

\begin{figure*}[t!]

    \centering

    \includegraphics[width=0.9\textwidth]{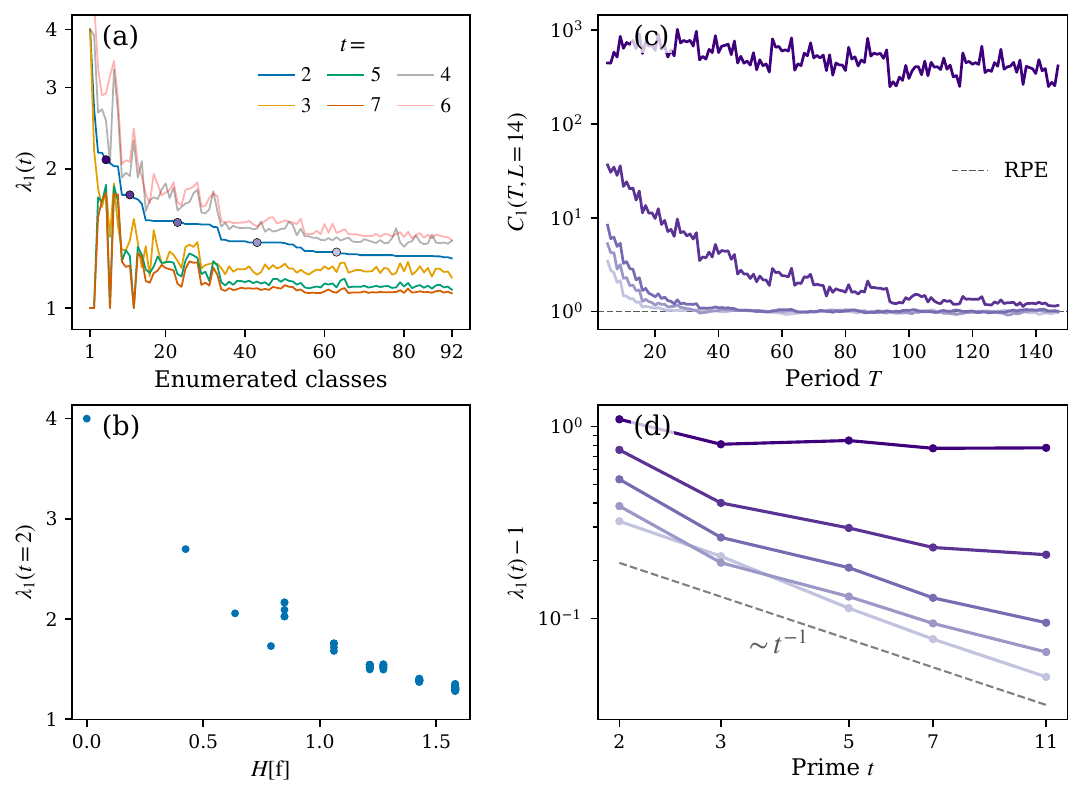}

    \caption{ {Equivalence classes with $\lambda_1>1$ for $d=3$.} (a) Leading eigenvalue of the space transfer matrix $\lambda_1(t)$ at different times $t$ for all classes. The classes are enumerated by the value of $\lambda_1(t=2)$. (b) The eigenvalue $\lambda_1(t=2)$ as a function of the cross-entropy $H[\mathrm{f}]$ of the 2-body permutation $\mathrm f$. (c) One-point function $C_1(T,L)$ with $L=14$ for a sequence of classes with decreasing value of $\lambda_1(t=2)$ (this sequence is labeled on (a) with the same colors). I used a bit of time averaging by the way. (d) Decay of $\lambda_1(t)$ to unity at prime times for the same sequence of classes. The rules of the sequence are: \textcolor{purpleFive}{012346875}, \textcolor{purpleFour}{012356748}, \textcolor{purpleThree}{013276584}, \textcolor{purpleTwo}{013257684} , \textcolor{purpleOne}{013528746}.}
\label{fig:q=3classesnonDP}
\end{figure*}

For ${d=3}$, we find 92 equivalence classes for which the leading eigenvalue of $\mathbb{T}_1(t)$ has magnitude strictly larger than one: we refer to them as \emph{generic permutation circuits}. The numerical value of $\lambda_1(t)$ for all the 92 classes, at times $t=2,\ldots,6$, is displayed in Fig.~\ref{fig:q=3classesnonDP}(a) (the classes are ordered according to their value of $\lambda_1(2)$). The class with the largest value of $\lambda_1(2)$ is the one with no two-body interaction, i.e., $\mathrm f=\mathrm{id}$. In this case, all degrees of freedom are completely decoupled, and the first moment of the spectral trace factorises as
\begin{equation}\label{K1-identity}
    K_1(t,L) = \left(k_1(t)\right)^{L}, \qquad k_1(t) = \sum_{\substack{T\mid t, \text{ } T\le d}} 1.
\end{equation}
Here $k_1(t)$ is simply the first moment of the spectral trace for a single
degree of freedom. Consequently, the only nontrivial eigenvalue of the space
transfer matrix is
\begin{equation}
    \lambda_1(t)=k_1^2(t).
\end{equation}
As expected, for this noninteracting ensemble the orbit statistics remain
different from the RPE prediction at all times.

To quantify the amount of interaction encoded in the two-body gate, and its relation to $\lambda_1(2)$, we introduce the
\emph{cross-coupling entropy}
\begin{equation}
    H [\mathrm f] := H(i'|i) + H(j' | j), \qquad \mathrm{f}[(i,j)] = (i',j'),
\end{equation}
where the input pair $(i,j)$ is sampled uniformly and $H(i'|i)$ denotes the
conditional entropy of $i'$ given $i$, i.e.,
\begin{equation}
H(i'|i) = - \frac{1}{d} \sum_{a=0}^{d-1} \sum_{b=0}^{d-1} p_a(b) \operatorname{ln} p_a(b),\\
\ee
with 
\be
p_a(b) = \frac{1}{d}  |\{j: i=a, i'=b \}|.
\ee
$H[\mathrm f]$ is a property of a given universality class (it does not depend on the representative $\mathrm f$) and satisfies
\be
H[\mathrm f]=0  \, \Longleftrightarrow \, [\mathrm f]=[\mathrm{id}].
\ee 
Fig.~\ref{fig:q=3classesnonDP}(b) shows the dependence of $\lambda_1(2)$ on the cross-coupling entropy $H[\mathrm f]$.

Fig.~\ref{fig:q=3classesnonDP}(c) shows the one-point function $C_1(T,L=14)$ for a sequence of equivalence classes with decreasing values of $\lambda_1(2)$. The same classes are highlighted in the ${t=2}$ curve of Fig.~\ref{fig:q=3classesnonDP}(a) using matching colours. The general behaviour is that $C_1(T,L)$ approaches the RPE value $C_1=1$ as the period $T$ increases or, more precisely, for $T$ larger than a Thouless time $t_{\mathrm{Th}}(L)$. At short periods, $T\lesssim t_{\mathrm{Th}}(L)$, the one-point function exhibits non-universal deviations from the RPE prediction. Importantly, the Thouless time $ t_{\mathrm{Th}}(L)$ depends not only on the system size $L$, but also on the choice of the equivalence class. Finally, in Fig.~\ref{fig:q=3classesnonDP}(d), we report the dependence of $\lambda_1(t)$ on $t$ restricting the attention to prime times. We see that the approach of $\lambda_1(t)$ to unity is consistent with a polynomial decay
\be
\label{eq:scalinglambda1}
\lambda_{2}(t)  \simeq 1+ A t^{-b}, \quad A,b>0. 
\ee

\subsection{Scaling of the Thouless Time}

The prime-time scaling of the leading eigenvalues of $\mathbb{T}_1(t)$ can be used to extract the scaling of the Thouless time $t_{\mathrm{Th}}(L)$ with the system size for both dual-deterministic and generic permutation circuits. Our starting point is the M\"obius inversion formula in Eq.~\eqref{C_1-through-K_1}, which, at prime times, reads as 
\be
C_1(t,L) = K_1(t,L) - K_1(1,L) =  {\rm tr}\!\left[ \mathbb{T}_1(t)^{L/2}\right] - 1\,.
\ee
Now we note that, for DD circuits, one has $\lambda_1(t)=1$. Therefore, for large $L$ we have 
\be
C_1(T,L) \simeq \lambda_2^{L/2}(T),\qquad \text{DD}. 
\ee 
Instead, for generic circuits we have $|\lambda_1(t)|>1$ and in the large $L$ limit we find 
\begin{equation}
C_1(T,L)\simeq \lambda_1^{L/2}(T),\qquad \text{generic}.
\end{equation}
In both cases the relevant eigenvalues approach unity as the prime time $t$ increases (respectively from below and above). Therefore we have 
\begin{equation}
    C_1(T,L)
    \simeq \begin{cases}
    \exp\!\left[\frac{L}{2} (1-\lambda_2(T))\right] & \text{DD} \\
     \exp\!\left[\frac{L}{2} (\lambda_1(T)-1)\right] & \text{generic}
    \end{cases}.
\end{equation}
Defining the Thouless time as the time at which 
\be
C_1(t_{\text{Th}},L) \simeq 1,
\ee
and using the scaling of $\lambda_2(T)$ in Eq.~\eqref{eq:scalinglambda2} we find
\be
t_{\text{Th}}(L) \sim a^{-1} \log L,\qquad \text{DD}. 
\ee
Analogously, using the power law scaling in Eq.~\eqref{eq:scalinglambda1} we find 
\be
t_{\text{Th}}(L) \sim L^{1/b},\qquad \text{generic}. 
\ee
We emphasise, however, that this analysis is only based on the prime-time behaviour of $C_1(T,L)$ and should be verified against the full $T$-dependence of $C_1(T,L)$.

\subsection{Dual permutations with local dimensions $d=2$ and $d=4$}

We have performed an analysis of dual permutations similar to that in Sec.~\ref{sec:dualpermutationnum} also for local dimensions $d=2$ and $d=4$. First, we have identified all the dual-permutation gates and determined all the equivalence classes. Our findings are summarised in in Table~\ref{tab:dif_q}: for $d=2$ we find that 12 out of the 24 two-body permutations are dual permutations, while for $d=4$ we found that there are approximately $1.03\times10^9$ dual two-body dual-permutations out to the total of $(16!) \approx 2 \times 10^{13}$ two-body permutations ($\approx 0.005\%$ 
of the total). The numbers of equivalence classes of dual permutations in the two cases are instead $2$ ($50\%$ of the total) and $1332$ ($\approx0.008\%$ of the total) respectively. 

Then, we have studied their spectral chaos. Specifically, to test whether a dual permutation class exhibits RPE-like behaviour, we compared the multiplicity of $\lambda_1=1$ with $\sigma_0(t)$. At $d=2$ we found no classes agreeing with the RPE result, while at $d=4$, we found that $1266$ out of $1332$ do. Some rules, however, develop excess invariant states only at later times, and numerical calculations can only probe a finite range of $t$ which was restricted to $t_\text{max}=4$ in our investigations due to the large Hilbert space dimensions appearing for $d=4$. Consequently, $1266$ is only an upper bound on the number of RPE-like classes.

In summary, we have found that the fraction of dual permutation circuits (both of actual gates and of equivalence classes) strongly decreases as $d$ increases. Within the accessible time ranges, however, we saw that also the fraction of dual permutation classes with detected deviations from RPE decreases as $d$ increases. This observation is consistent with RPE-like behaviour becoming more prevalent among dual permutation classes at larger local dimension. Whether and how this trend is modified for higher replicas is an interesting question for future research.

\renewcommand{\arraystretch}{1.1}

\begin{table}[t!]
\begingroup
\centering
\renewcommand{\arraystretch}{1.15}
\setlength{\tabcolsep}{7pt}
\begin{tabular}{l @{\hspace{8pt}} ccc}
\toprule
Local dimension $d$ & $2$ & $3$ & $4$ \\
\midrule

\fullrowcolor{Refcolor}
\multicolumn{4}{l}{\textbf{Dual-permutation gates}} \\

\fullrowcolor{Refcolor!55}
Fraction of all two-site gates
    & $50\%$ & $2.42\%$ & $0.005\%$ \\
\fullrowcolor{Refcolor!55}
Number of equivalence classes
    & $2$ & $11$ & $1332$ \\
\midrule

\fullrowcolor{RMTcolor}
\multicolumn{4}{l}{\textbf{RPE-like classes}
    \quad \textit{(random-permutation statistics)}} \\

\fullrowcolor{RMTcolor!55}
Number of equivalence classes
    & $0$ & $5$ & $1266$ \\
\bottomrule
\end{tabular}
\makeatletter
\global\let\CT@row@color\relax
\makeatother
\endgroup
\caption{ Dual-permutation gates at different local dimensions.
For each $d$, we report the fraction of all two-site permutations
that are dual permutations, the number of equivalence classes of
dual permutations, and the number of RPE-like classes.}
\label{tab:dif_q}
\end{table}

\section{Conclusion}\label{sec:concl}

In this work we extended the concept of \emph{spectral chaos}, i.e.\ the emergence of random-matrix correlations in the spectrum of the time-evolution operator, to the classical realm. Considering classical systems with discrete phase space that are defined on a spatial lattice and evolve in discrete time, we have shown that the moments of the trace of the Frobenius–Perron operator (the classical analogue of the spectral form factor's moments), encode correlations between the numbers of orbits of a given period and, when the dynamics are sufficiently generic, they eventually approach an appropriate `random matrix' form. This establishes spectral chaos as a common language to describe chaos in both discrete classical and quantum systems. 

As `classical counterparts' of the standard random matrix ensembles we proposed two \emph{random-permutation ensembles} distinguished by their behaviour under time-reversal symmetry (one is invariant the other not). We computed the relevant trace moments by means of Weingarten calculus and showed how their values reflect the underlying temporal symmetry.

To investigate whether generic local classical dynamics gives rise to spectral chaos we considered the setting of permutation circuits: a class of reversible cellular automata where the updates (i.e.\ the interactions) are strictly local. We have found that the number of orbits with a fixed short period can either exceed or fall short of the random-permutation prediction by a factor that grows exponentially with system size. At longer periods, however, the orbit statistics cross over to the random-permutation result. This crossover defines a classical Thouless time, analogous to the one governing the onset of random-matrix behaviour in quantum systems. Finally, we have identified a special class of permutation circuits, the \emph{dual permutation circuits}, where the dynamics remain deterministic and reversible also when exchanging the roles of space and time (i.e.\ they are the direct classical analogues of dual-unitary circuits~\cite{Bertini_2019}). In these systems, orbit correlations can be characterised analytically for arbitrary local dimension (number of local states) and, for long times, they match exactly the ones in random permutations even in the thermodynamic limit.

This work raises many questions for future research. A first class of questions concerns further aspects of spectral chaos in the spatially extended classical systems considered in this work. For instance, our analysis of the Thouless time in permutation circuits is purely numerical and it would be valuable to develop an analytical understanding of it as done in the quantum case~\cite{friedman2019spectral}. Another direction is to study how additional conservation laws affect orbit statistics and whether their influence can be fully removed by resolving to a single sector. Finally, while we have considered reversible classical dynamics, it would be interesting to extend our results to non-reversible ones.

A second class of questions concerns going beyond the simple spectral observables considered in this work, i.e., the trace moments. Indeed, as it is the case for the spectral form factor~\cite{prange1997spectral}, also the trace moments considered here are not self-averaging: their values substantially fluctuate between realisations and one needs an ensemble average to extract their characteristic behaviour. This limits their use as chaos diagnostics in individual systems. While in quantum systems alternative, self-averaging probes are known, e.g.\ the level-spacing statistics, it is an open question whether analogous quantities exists for classical systems.

Another appealing direction is to explore the crossover between classical and quantum behaviour in the moments of the spectral trace~\cite{trunin2026crystalline}. Our work suggests that an analytical handle could be found by considering the crossover between dual permutation and dual unitary circuits.

Finally, a key conceptual challenge is to extend our results to classical systems with continuous phase space. Indeed, as discussed in the introduction, a benchmark for spectral chaos analogous to random matrix theory is currently missing in the continuous setting. Nevertheless, periodic-orbit theory provides a detailed account of the distribution of periodic orbits in chaotic classical systems. In particular, the prime orbit theorem for mixing hyperbolic flows gives an explicit orbit-counting law that differs from the one for random permutations~\cite{ChaosBook}. Understanding the origin of the differences between discrete and continuous classical dynamics remains an important open question.

\section*{Acknowledgments}

PO thanks Enej Ilievski for stimulating discussions and for collaboration on related topics. This work has been supported by the Royal Society through the University Research Fellowship No. 201101 (BB and DXH), the European Research Council under the Consolidator Grant No.~101231030 - DREAM (BB) and the Advanced Grant No.~101096208 - QUEST (TP), and by the Slovenian Research and Innovation Agency (ARIS) through the Research Program P1-0402 and Grant No.~N1-0368 (TP).\\  

\emph{AI use disclosure.} The authors used Anthropic’s Claude Opus 4.6 and models from OpenAI’s GPT-5.6 and GPT-6 families to help calculate the partition overlaps in Appendix B, derive the rank formula in Appendix C, and optimise the numerical simulation code. The authors reviewed and verified both calculations and the resulting code changes and take full responsibility for the final manuscript.

\appendix

\section{Constructing diagonal invariant partitions}
\label{app:random_permutations}

In Sec.~\ref{sec:random-perm}, we expressed the moments of the spectral trace in random permutation ensembles in terms of the number of partitions invariant under the diagonal group $\Delta_n(G_t^{\mathcal{E}})$. Here we construct these partitions explicitly and compute their number in terms of the subgroups of $G_t^{\mathcal{E}}$. To this end, we first show that the problem of constructing a $\Delta_n(G_t^{\mathcal{E}})$-invariant partition of the replicated position space is equivalent to the one of finding diagonal invariant partitions of $n$ copies of the group itself and then proceed to characterise the latter. To aid the explanation we begin by considering the simpler case of $n=1$ and then extend the construction to $n>1$.  

\subsection{The single replica case $n=1$}

For a single replica, the index set is given by
\begin{equation}
 \Omega_{t,1}^{\mathcal E}=
 \begin{cases}
 \{1,\ldots,t\},&\mathcal E=\mathrm{RPE},\\
 \{1,\ldots,2t\},&\mathcal E=\mathrm{TRPE}.
 \end{cases}
\end{equation}
In both cases, the action of $G_t^{\mathcal{E}}$ on $\Omega_{t,1}^{\mathcal E}$ is regular: for any two points, there is exactly one group element mapping the first to the second. Consequently, the map
\begin{equation}
 \phi:G_t^{\mathcal{E}}\longrightarrow\Omega_{t,1}^{\mathcal E},\qquad
 \phi(g)=g(1)
 \label{bijection-map}
\end{equation}
is a bijection. Moreover, since
\begin{equation}
 h(\phi(g))=h(g(1))=\phi(hg),
\end{equation}
we see that the bijection identifies the action of the group on $\Omega_{t,1}^{\mathcal E}$ with left multiplication on $G_t^{\mathcal{E}}$. The above facts imply that one can equivalently classify all $G_t^{\mathcal{E}}$-invariant partitions of $\Omega_{t,1}^{\mathcal E}$ or all partitions of $G_t^{\mathcal{E}}$ invariant under left multiplication by elements of $G_t^{\mathcal{E}}$. We focus on the latter task from now on. Specifically, we show that the partitions of $G_t^{\mathcal{E}}$ invariant under left multiplication are in one-to-one correspondence with the subgroups of $G_t^{\mathcal{E}}$.

We begin by observing that every subgroup $H\leq G_t^{\mathcal{E}}$ defines a left-multiplication-invariant partition through the set of its left cosets
\begin{equation}
 \pi_H:= G_t^{\mathcal{E}}/H = \{gH:g\in G_t^{\mathcal{E}}\}.
 \label{eq:single}
\end{equation}
Distinct left cosets are disjoint and cover $G_t^{\mathcal{E}}$, therefore they define a partition. To prove its invariance we note 
\be
 h\cdot \pi_H=\{h gH:g\in G_t^{\mathcal{E}}\} = \{gH:g\in G_t^{\mathcal{E}}\} =  \pi_H,
\ee
for all $h$ in $G_t^{\mathcal{E}}$. The corresponding blocks in $\Omega_{t,1}^{\mathcal E}$ are simply given by $\phi(gH)$.

Conversely, let $\pi$ be a left-multiplication-invariant partition of $G_t^{\mathcal{E}}$, and let $H$ be the block containing the identity $e$. For every $h\in H$, invariance implies that $hH$ is also a block. Both $H$ and $hH$ contain $h=he$, so they coincide:
\begin{equation}
 hH=H\qquad \forall h\in H.
\end{equation}
This shows that $H$ is a subgroup. Indeed, if $g,h\in H$, then $gh\in gH=H$. Moreover, $e\in H=hH$ implies that $h g=e$ for some $g\in H$, and so $h^{-1}\in H$. Together with $e\in H$, these properties establish that $H\leq G_t^{\mathcal{E}}$.

For any other block $B \in \pi$, choose $g\in B$. The translated block $gH$
contains $g=ge$ and therefore coincides with $B$:
\begin{equation}
 B=gH.
\end{equation}
Thus $\pi=\pi_H$, with $H$ uniquely determined by the block containing $e$. This establishes the claimed bijection between subgroups of $G_t^{\mathcal{E}}$ and left-multiplication-invariant partitions of $G_t^{\mathcal{E}}$.

\subsection{The multi-replica case $n\geq 1$}

The map in Eq.~\eqref{bijection-map} identifies the replicated position space
\be
 \!\!\!\Omega_{t,n}^{\mathcal E}
 \!\!=\!\!
 \begin{cases}
 \{(\tau ,a): \tau \in[t],\ a\in[n]\} &\mathcal E=\mathrm{RPE},\\
  \{(\tau ,a): \tau \in[2t],\ a\in[n]\} &\mathcal E=\mathrm{TRPE},
 \end{cases}
\ee
where we used the short-hand notation 
\be
[x]=\{1,2,\ldots,x\},
\ee
with $n$ disjoint copies of $G_t^{\mathcal{E}}$. Namely, we have 
\begin{equation}\label{eq:indeces-multireplica}
 \Omega_{t,n}^{\mathcal E}\simeq G_t^{\mathcal{E}}\times[n]
 =\bigcup_{a=1}^n\bigl(G_t^{\mathcal{E}}\times\{a\}\bigr).
\end{equation}
The diagonal action (cf.\ Eq.~\eqref{eq:diagonalsubgroup}) becomes simultaneous left multiplication
\begin{equation}
 h\cdot(g,a)=(hg,a),\qquad \forall h\in G_t^{\mathcal{E}}, \quad \forall a\in[n].
\end{equation}
Therefore, the problem of classifying the partitions of $\Omega_{t,n}^{\mathcal E}$ that are left invariant under the diagonal action of the group is equivalent to that of classifying the partitions of $G_t^{\mathcal{E}}\times[n]$, i.e., $\Pi(G_t^{\mathcal{E}}\times[n])$, invariant under simultaneous left multiplication. We first construct a class of such partitions and then prove its completeness.

\subsubsection{Fully connected partitions}

We call a partition \emph{fully connected} if every block contains points from every replica. Choose a subgroup $H\leq G_t^{\mathcal{E}}$ and a right coset $Hg_a$ for each $a=2,\ldots,n$, fixing $g_1=e$. Define
\begin{equation}
 B=\bigcup_{a=1}^n\bigl(Hg_a\times\{a\}\bigr),
 \quad
 gB=\bigcup_{a=1}^n\bigl(gHg_a\times\{a\}\bigr).
 \label{eq:connected-blocks}
\end{equation}
The resulting fully connected partition is
\begin{equation}
 \pi^{\mathrm{conn}}(H;Hg_2,\ldots,Hg_n)
 =\{gB:g\in G_t^{\mathcal{E}}\},
 \label{connected-partition}
\end{equation}
where repeated blocks are included only once.

For each fixed $a$, the distinct sets $gHg_a$ partition $G_t^{\mathcal{E}}$, since right multiplication by $g_a$ maps the left-coset partition bijectively. If two blocks intersect in replica $a$, then $gHg_a\cap g'Hg_a\ne\varnothing$, implying $gH=g'H$ and hence $gB=g'B$. The blocks are therefore disjoint and cover the whole $G_t^{\mathcal{E}}\times[n]$. Invariance under left multiplication follows from
\begin{equation}
\!\! h\cdot\pi^{\mathrm{conn}}
\! =\!\{hgB:g\in G_t^{\mathcal{E}}\}
 \!=\!\{gB:g\in G_t^{\mathcal{E}}\}
 =\pi^{\mathrm{conn}}\!\!.
\end{equation}
Since the choice of subgroup and of the elements $g_2, \ldots, g_n$ is arbitrary, the number of fully connected partitions produced by this construction is
\begin{equation}
 a_n(G_t^{\mathcal{E}})=\sum_{H\leq G_t^{\mathcal{E}}}[G_t^{\mathcal{E}}:H]^{n-1},
 \label{eq:connected-count}
\end{equation}
where $[G_t^{\mathcal{E}}:H]=|G_t^{\mathcal{E}}|/|H|$ is the number of right or left cosets.

\subsubsection{Partitions with several connected components}

To build a larger class of invariant partitions we proceed as follows. We consider a partition $\rho\in\Pi_n$ of the replica labels. For each block  $A\in\rho$, we construct a fully connected partition on $G_t^{\mathcal{E}}\times A$. To this end, we choose a subgroup $H_A\leq G_t^{\mathcal{E}}$, fix $a_A=\min A$, construct right cosets $H_Ag_a$ for $a\in A$, with $g_{a_A}=e$, and define
\begin{equation}
\!\!\!\!B_A\!=\!\bigcup_{a\in A}\bigl(H_Ag_a\times\{a\}\bigr),\,\,
 gB_A\!=\!\bigcup_{a\in A}\bigl(gH_Ag_a\times\{a\}\bigr).
 \label{eq:component-blocks}
\end{equation}
The full partition is then given by 
\begin{equation}
 \pi=\bigcup_{A\in\rho}\{gB_A:g\in G_t^{\mathcal{E}}\}.
 \label{construction}
\end{equation}
In this partition each component is diagonally invariant, and distinct components involve disjoint replica sets. Therefore, their union defines a diagonally invariant partition of $G_t^{\mathcal{E}}\times[n]$.

For a fixed replica partition $\rho\in\Pi([n])$, the fully connected partitions on its parts can be chosen independently, giving
$\prod_{A\in\rho}a_{|A|}(G_t^{\mathcal{E}})$ distinct invariant partitions. Summing over $\rho$ yields
\begin{equation}
 \sum_{\rho\in\Pi_n}\prod_{A\in\rho}a_{|A|}(G_t^{\mathcal{E}}).
\end{equation}

\subsubsection{Completeness of the construction.}

Let $\pi$ be any diagonally invariant partition of $G_t^{\mathcal{E}}\times[n]$. We want to prove that it has the form in Eq.~\eqref{construction}. For a block $B \in \pi$, define its replica support as
\begin{equation}
 S(B)=\{a\in[n]:B\cap(G_t^{\mathcal{E}}\times\{a\})\ne\varnothing\}.
\end{equation}
The supports of any two blocks are either equal or disjoint. To see this, suppose $a\in S(B)\cap S(C)$ and choose $(g,a)\in B$ and $(h,a)\in C$. The translated block $(hg^{-1})B$ contains $(h,a)$, so it coincides with $C$. Since translation preserves replica labels, however, we must have $S(B)=S(C)$. Therefore, the distinct block supports form a partition $\rho\in\Pi_n$ of replica labels $[n]$. All blocks supported on a given $A\in\rho$ contain elements from every replica in $A$, and no block joins different parts of $\rho$.

Fix $A\in\rho$, and let $B_A$ be the block containing $(e,a_A)$, where $a_A=\min A$. We can define
\begin{equation}
 H_A=\{h\in G_t^{\mathcal{E}}:(h,a_A)\in B_A\}.
\end{equation}
For $h\in H_A$, the blocks $hB_A$ and $B_A$ both contain $(h,a_A)$,
so $hB_A=B_A$. Conversely, $hB_A=B_A$ implies $(h,a_A)\in B_A$.
Therefore
\begin{equation}
 H_A=\{h\in G_t^{\mathcal{E}}:hB_A=B_A\}
\end{equation}
is a subgroup.

Choose $(g_a,a)\in B_A$ for each $a\in A$, taking $g_{a_A}=e$. The component of $B_A$ in replica $a$ is exactly $H_Ag_a$. Indeed, $hB_A=B_A$ implies $(hg_a,a)\in B_A$ for every $h\in H_A$. Conversely, if $(x,a)\in B_A$, then $(xg_a^{-1})B_A$ and $B_A$ both contain $(x,a)$ and hence coincide. Thus $xg_a^{-1}\in H_A$, or equivalently $x\in H_Ag_a$. Consequently,
\begin{equation}
 B_A=\bigcup_{a\in A}\bigl(H_Ag_a\times\{a\}\bigr),
\end{equation}
as in Eq.~\eqref{eq:component-blocks}.

Finally, every block $C$ supported on $A$ contains some $(g,a_A)$. The block $gB_A$ contains the same point, so $C=gB_A$. All blocks supported on $A$ are therefore translates of $B_A$, and the full partition has the form~\eqref{construction}. This proves completeness. Moreover, the supports determine $\rho$ uniquely, while each block $B_A$ determines $H_A$ and the right cosets $H_Ag_a$. The construction therefore involves no overcounting.

Putting all together, we finally obtain the following expression for the $n$-th moment of the spectral trace
\begin{equation}
 K_n^{\mathcal E}(t)
 =\sum_{\rho\in\Pi_n}\prod_{A\in\rho}a_{|A|}(G_t^{\mathcal{E}}).
 \label{eq:total-partition-count}
\end{equation}

\section{Partition overlaps in the time-reversal-invariant ensemble}
\label{app:overlap}
\label{app:overlap_reduction}

In this appendix we first show that for TRPE, the spectral trace moments can be written as a sum of overlaps also for $n>1$. Afterwards, we derive partition overlaps and analyse their behaviour for different fixed-point prescriptions with particular focus on the case $p(N)/\sqrt N\longrightarrow1$, and $q(N)/\sqrt N\longrightarrow1$.

Throughout this appendix, $t$ and $n$ are fixed while $N\to\infty$. Recall that the involutions $\mathrm P$ and $\mathrm Q$ (cf.\ Eq.~\eqref{eq:FintermsofPQ}) permute the $N$ distinct configurations, while $U_{\mathrm P}$ and $U_{\mathrm Q}$ are the matrix representations of these involutions with $p$ and $q$ fixed points, respectively.
Thus $0\leq p,q\leq N$, with $N-p$ and $N-q$ even.

When writing objects with indices, note that each tensor index takes values in the configuration labels $\{0,\ldots,N-1\}$, and we call a choice of these labels at all $2tn$ tensor positions an \emph{index assignment}, denoting it by $\underline i=(i_{\tau,a})$. Finally, we denote the overlaps by $O^{(n)}_{p,q}(\pi)$, leaving their dependence on $N$ implicit. As we shall see, an important finding simplifying the overlap analysis is that, for invariant partitions, overlaps depend only on $N$, $p,q$, and the numbers of blocks preserved or exchanged in pairs by the position reflections associated with the two involution factors.

\subsubsection{Rewriting the trace formula by overlaps}

Let us begin by the trace formula
\begin{equation}
  K_n^{\mathrm{TRPE}}(t,N)
  =\frac{1}{N!}\sum_{V\in S_N}
  \left[
    \operatorname{tr}
    \bigl((VU_{\mathrm{Q}}V^TU_{\mathrm{P}})^t\bigr)
  \right]^n\,,
\label{Trace^n_TRE}
\end{equation} for the $n$-th power and introduce
$n$ labelled copies within the trace contraction, all
containing the same random permutation matrix $V$.

To order tensor factors replica by replica we define
\begin{equation}
\begin{aligned}
  |\mathrm A^{(t,n)}\rangle
    &=\bigl(|\mathrm A^{(t)}\rangle\bigr)^{\otimes n},
    \qquad \mathrm A=\mathrm{P},\mathrm{Q},\\
  \hat{s}_{t,n}^{(\mathrm{o})}
    &=\bigl(\hat{s}_t^{(\mathrm{o})}\bigr)^{\otimes n},
\end{aligned}
\label{eq:replicated_aux_states}
\end{equation}
as simple tensor products of the corresponding one-replica objects (cf. Eq.~\eqref{aux-states}) and recall that $\hat{s}_t^{(\mathrm{o})}=\hat{s}^{(\mathrm{o})}$ implements a cyclic shift on odd-tensor positions within a replica as claimed by Eq. \eqref{s^o}.
The A-vectors read explicitly as
\begin{align}
  |\mathrm A^{(t,n)}\rangle
  ={}&
  \sum_{\underline i\in\{0,\ldots,N-1\}^{\Omega}}
  \left[
    \prod_{a=1}^{n}\prod_{\tau=1}^{t}
    (U_{\mathrm A})_{i_{\tau,a},\,i_{2t+1-\tau,a}}
  \right]\notag\\
  &\qquad\times
  \bigotimes_{a=1}^{n}
  |i_{1,a},\ldots,i_{2t,a}\rangle.
\label{eq:replicated_aux_components}
\end{align}
We took the tensor-product structure into account by assigning two labels $(\tau,a)$ to the summation indices corresponding to position $\tau$ in replica $a$. These tensor positions trivially form a $2t$ times $n$ rectangular lattice
\begin{equation}
  \Omega=\Omega^{\text{TRPE}}_{t,n}=[2t]\times[n],
  \qquad [m]=\{1,\ldots,m\}\,.
\end{equation}

Now, for each fixed $V$, applying the one-replica contraction to every trace and using the auxiliary vectors in Eq.~\eqref{eq:replicated_aux_components} gives
\be
   \operatorname{tr}
   \bigl((VU_{\mathrm Q}V^TU_{\mathrm{P}})^t\bigr)^n=
 \langle \mathrm{P}^{(t,n)}|
 \hat{s}_{t,n}^{(\mathrm{o})}
 V^{\otimes2tn}
 |\mathrm{Q}^{(t,n)}\rangle\,.
\label{eq:TRPE_fixed_V_replicas}
\ee
When averaged over the shared permutation, we therefore obtain
\begin{equation}
  K_n^{\mathrm{TRPE}}(t,N)
  =
  \langle \mathrm{P}^{(t,n)}|
  \hat{s}_{t,n}^{(\mathrm{o})}
  \mathcal U_{2tn}
  |\mathrm{Q}^{(t,n)}\rangle,
\label{eq:TRPE_replicated_contraction}
\end{equation}
where
\begin{equation}
  \mathcal U_{2tn}
  =\frac{1}{N!}\sum_{V\in S_N}V^{\otimes2tn}.
\end{equation}
Importantly, although the auxiliary vectors factorize across replicas,
the shared average gives the joint projector
$\mathcal U_{2tn}$, rather than
$\mathcal U_{2t}^{\otimes n}$.

To proceed with evaluating the spectral moment, let us also recall the expansion of $\mathcal{U}$ in Eq. \eqref{projector-partitions}, which in the current case  reads
\begin{equation}\label{projector-partitions-n}
 \mathcal U_{2tn}
 =
 \sum_{\substack{\pi\in\Pi_{2tn}\\|\pi|\le N}}
 \frac{|\pi\rangle\langle\pi|}{\langle\pi|\pi\rangle}=\sum_{\substack{\pi\in\Pi(\Omega)\\|\pi|\le N}}
 \frac{|\pi\rangle\langle\pi|}{\langle\pi|\pi\rangle}\,,
\end{equation}
where we took into account the indexing convention and that the partitions of $[2nt]$ and $\Omega$ are in one-to-one correspondence.
In particular, the partition states in the multi-replica case read
\begin{equation}\label{eq:permutationbasis-multireplica}
 |\pi\rangle
 =
 \sum_{\substack{
       i_{1,1},\ldots,i_{t,n}\in\mathbb Z_N\\
       i_{(\tau_1,a_1)}=i_{(\tau_2,a_2)}\ \Longleftrightarrow\ {(\tau_1,a_1)}\sim_\pi {(\tau_2,a_2)}}}
 |i_{1,1},\ldots,i_{2t,n}\rangle,
\end{equation}
where $\pi$ partitions $\Omega$ containing $D=|\pi|\leq N$ blocks, and the state $|\pi\rangle$ is the unnormalized sum of basis vectors whose index assignments have exactly the equality pattern $\pi$. Equivalently, each block is assigned one configuration label, with distinct blocks receiving distinct labels. Introducing the notation $u^{\underline m}=u(u-1)\cdots(u-m+1)$ and $u^{\underline0}=1$, we can write the number of such assignments as $N^{\underline D}$, and hence the norm reads $\langle\pi|\pi\rangle=N^{\underline D}$.

Using the expansion of $\mathcal U_{2tn}$ in terms of orthogonal partitions eventually gives
\begin{equation}
  K_n^{\mathrm{TRPE}}(t,N)
  =
  \sum_{\substack{\pi\in\Pi(\Omega)\\|\pi|\leq N}}
 O^{(n)}_{p,q}(\pi),
 \label{K-TRE-App-B}
\end{equation}
with the overlaps (with implicit $N$-dependence)
\begin{equation}
  O^{(n)}_{p,q}(\pi)=
  \frac{\expval{\mathrm{P}^{(t,n)}|s^{(\text{o})}\cdot \pi}
        \expval{\mathrm{Q}^{(t,n)}|\pi}}{N^{\underline D}}\,,
  \label{eq:full_overlap_assembly}
\end{equation}
where $D$ depends on $\pi$, and the short-hand $\ket*{s^{(\text{o})}\cdot \pi}$ (abbreviating $\ket*{s_{t,n}^{(\text{o})}\cdot \pi}$) is obtained by applying the odd-position shift to each block of $\pi$. Generally
\begin{equation}
  s^{(\text{o})}(\tau,a)=
  \begin{cases}
    (\tau+2 \,\, \mathrm{ mod } \,\, 2t,a)\quad \text{for odd } \tau,\\
    (\tau,a)\qquad\qquad\qquad \,\, \text{for even } \tau, 
  \end{cases}
\end{equation}
i.e.\ odd positions are shifted cyclically within their replica, while even positions remain fixed. Since this operation is a bijection of the full position set $\Omega$, the image blocks again form a partition, and by construction, its associated state satisfies
\begin{equation}
  \ket*{s^{(\mathrm o)}\cdot \pi}
=
\hat s^{(\mathrm o)}_{t,n}|\pi\rangle.
\end{equation}
Finally, the scalar products in the overlaps can be written as
\begin{equation}
  \langle \mathrm A^{(t,n)}|\pi\rangle
  \!=\!\!\!\!\!\!\!
  \sum_{\substack{\underline i\\
    i_u=i_v\;\Longleftrightarrow\;u\sim_\rho v}}
  \prod_{a=1}^{n}\prod_{\tau=1}^{t}
  (U_{\mathrm A})_{i_{\tau,a},\,i_{2t+1-\tau,a}}.
  \label{Qtn-Pi-Overlap}
\end{equation}
where $\mathrm A$ is either $\mathrm Q$ or $\mathrm P$, and $\rho$ stands for $\pi$ or $s^{(\text{o})}\cdot \pi$.

\subsubsection{Compatibility with the reflections}

As argued in the main text, not every partition contributes to the spectral moments but only those that are  invariant under the action of the dihedral group $D_{t}$. Importantly, invariance under the action of the generators of the group guarantees this requirement. For the multi-replica case, the relevant symmetry group is the diagonal subgroup of the $n$-copy tensor product of $D_{t}$, whose generators are the generators of the one-replica case acting in the same way for all replicas. That is
\begin{equation}
  r(\tau,a)=(2t+1-\tau,a),
  \qquad
  \widetilde r=( s^{(\mathrm o ) } )^{-1}  r s^{(\mathrm o)}.
  \label{r_and_rtilde}
\end{equation}
A partition is invariant under the action of the diagonal subgroup $\Delta_n(D_{t})$  precisely when it is
preserved by both reflections $r$ and $\widetilde{r}$.

The fact that only $r$- and $\widetilde{r}$-invariant partitions contribute follows directly from the structure of the overlaps in Eq.~\eqref{eq:full_overlap_assembly} and the form of the auxiliary vectors in Eq.~\eqref{eq:replicated_aux_components}. The matrix elements defining the auxiliary vectors, are zeros or ones, therefore an index assignment $\underline{i}$ contributes only when $(U_{\mathrm A})_{i_u,i_{r(u)}}=1$, or, since $\mathrm A$ is an involution, $i_u=\mathrm A(i_{r(u)})$ for every reflected pair of positions $u$ -- note that we used that the index prescription in the auxiliary vector can be written via $r$. Applying $\mathrm A$ on both sides and exploiting that it is an involution, this requirement is equivalent to $i_{r(u)}=\mathrm A(i_u)$ at every position. However, the permutation $\mathrm A$ is bijective, therefore this constraint means that two positions are associated with the same configuration if and only if their reflected positions are. Taken into account that the index assignment in $|\pi\rangle$ have exactly the equality pattern of $\pi$, a non-vanishing overlap then requires $r\cdot \pi=\pi$.

That is, we have that both $r\cdot \pi=\pi$ and $r\cdot s^{(0)}\cdot \pi=s^{(0)}\cdot \pi$ must hold. However, the latter requirement is equivalent to $\widetilde{r}\cdot \pi=\pi$ (cf.\ Eq.~\eqref{r_and_rtilde}).

\subsubsection{Evaluating the overlaps by counting non-vanishing index assignments.}

To evaluate the overlap, we need to count the index assignments in $|\rho\rangle$ that also have nonzero coefficients in the auxiliary vector.

Consider either involution matrix $U_{\mathrm{A}}=U_{\mathrm{Q}}$ or $U_{\mathrm{A}}=U_{\mathrm{P}}$, with $f=q$ or $f=p$ fixed points, respectively, and $(N-f)/2$ transposition pairs. We evaluate the overlap between its auxiliary vector, defined in Eq.~\eqref{eq:replicated_aux_components}, and the partition state $|\rho\rangle$. Here $\rho=\pi$ for the $\mathrm Q$-factor and $\rho=s^{(\text{o})}\cdot \pi$ for the $\mathrm P$-factor, and each factor is evaluated separately and is assumed to fulfil $r(\rho)=\rho$.

The reflection $r$ acts on each block $B$ of $\rho$ by reflecting all its positions: $r(B)=\{r(u):u\in B\}$, and compatibility ensures that $r(B)$ is again a block of $\rho$. Since $r^2=\mathrm{id}$, each block is either preserved as a set or exchanged with another block. If there are $s$ preserved blocks and $k$ exchanged pairs, the total number of blocks of the partition is $D=|\rho|=|\pi|=s+2k$. The corresponding partition state $|\rho\rangle$ is a large sum of $N^{\underline D}$ terms. In each summand, indices in the same block coincide and those in different blocks differ. 

As established in the previous subsection, an index assignment
contributes to the scalar product if and only if
\begin{equation}
 i_{r(u)}=\mathrm A(i_u)
 \qquad\text{for every }u\in\Omega.
 \label{irQ}
\end{equation}
Since all positions within a block $B$ carry the same
configuration label, which we denote by $i_B$, and $r$ maps
blocks to blocks, Eq.~\eqref{irQ} can equivalently be written as
\begin{equation}
 i_{r(B)}=\mathrm A(i_B)
 \qquad\text{for every block }B\in\rho.
\end{equation}
Consequently, if a block $B$ is preserved by the reflection, i.e., $r(B)=B$, its configuration label $i_B$ must satisfy $\mathrm A(i_B)=i_B$, hence $i_B$ must be one of the $f$ fixed points of $\mathrm A$. If, on the other hand, $r$ exchanges two distinct blocks $B$ and $B'$ ($r(B)=B'$ and $r(B')=B$), their configuration labels must satisfy
\begin{equation}
 i_{B'}=\mathrm A(i_B),
 \qquad
 i_B=\mathrm A(i_{B'}).
\end{equation}
Since distinct blocks carry distinct configuration labels, neither $i_B$ nor $i_{B'}$ can be a fixed point of $\mathrm A$.
Together, they must constitute one of the $(N-f)/2$ pairs of configurations exchanged by $\mathrm A$.

We can now count the index assignments giving a non-vanishing
contribution to the scalar product. Their number is
\begin{equation}
  F_f(s,k)
  :=
  f^{\underline s}\,2^k
  \left[\frac{N-f}{2}\right]^{\underline k}\,,
  \label{eq:general_overlap}
\end{equation}
assuming that $N \geq D$.
Indeed, assigning distinct fixed points of $\mathrm A$ to
the $s$ preserved blocks gives $f^{\underline s}$ choices.
Similarly, assigning distinct pairs of configurations exchanged
by $\mathrm A$ to the $k$ exchanged pairs of blocks gives
$[(N-f)/2]^{\underline k}$ choices. Within each pair, the two
configuration labels can be assigned to the two blocks in
either order, giving an additional factor of $2^k$.
Each of these admissible index assignment contributes unity to the
scalar product. Finally, note that the count vanishes if $s>f$ or
$k>(N-f)/2$.

For an invariant partition  $\pi$ with $D$ blocks, let $(s_r,k_r)$ describe
the action of $r$ on its blocks, and let $(s_{\widetilde{r}},k_{\widetilde{r}})$ describe
the action of $\widetilde r$, such that
\begin{equation}
s_r+2k_r=D=s_{\widetilde{r}}+2k_{\widetilde{r}}.
  \label{eq:overlap_block_counts}
\end{equation}
Recall that the $\mathrm P$-factor involves the shifted
partition $s^{(\mathrm o)}\cdot \pi$. Since
$r s^{(\mathrm o)}=s^{(\mathrm o)}\widetilde r$,
the blocks of this shifted partition preserved or exchanged
by $r$ correspond precisely to the blocks of $\pi$ preserved
or exchanged by $\widetilde r$, respectively.
Combining the two scalar products according to
Eq.~\eqref{eq:full_overlap_assembly}, we therefore obtain
\begin{equation}
  O^{(n)}_{p,q}(\pi)=
  \frac{F_{q}(s_r,k_r)\,
        F_{p}(s_{\widetilde{r}},k_{\widetilde{r}})}
       {N^{\underline D}}\,.
  \label{eq:full_overlap_explicit}
\end{equation}

\subsubsection{Asymptotic behaviour.}

For fixed $s,k$ with $D=s+2k$, Eq.~\eqref{eq:general_overlap}
gives
\begin{equation}
\begin{split}
  \frac{F_f(s,k)}{N^{D/2}}
  &=
  \prod_{j=0}^{s-1}\frac{f-j}{\sqrt N}
  \prod_{j=0}^{k-1}
  \left(1-\frac{f+2j}{N}\right).
\end{split}
\label{eq:normalized_colour_count}
\end{equation}
If $f/\sqrt N\to1$, every factor tends to one, and given we have finite number of terms in the product $F_f(s,k)/N^{D/2}\to1$. Likewise
\begin{equation}
  \frac{N^{\underline D}}{N^D}
  =
  \prod_{j=0}^{D-1}\left(1-\frac{j}{N}\right)
  \longrightarrow1.
\end{equation}
Using Eq.~\eqref{eq:overlap_block_counts} for both factors in the numerator, the scaling $q/\sqrt{N},p/\sqrt{N}\rightarrow 1$ gives
\begin{equation}
O^{(n)}_{p,q}(\pi)\longrightarrow1
\end{equation}
for every diagonal-$D_t$-invariant partition.

For fixed $t,n$, there are finitely many partitions, each with at most $2tn$ blocks. Thus all partition norms are nonzero for sufficiently large $N$, and the limit can be taken term by term in the overlap sum. Together with Eq.~\eqref{K-TRE-App-B}, this yields
\begin{equation}
\begin{split}
  K_n^{\mathrm{TRPE}}(t)
  =\bigl|\{&\pi\in\Pi(\Omega):\;
     g\pi=\pi\\
     &\text{ for all }g\in\Delta_n(D_t)\}\bigr|.
\end{split}
\end{equation}

The prefactors in the square-root scaling are relevant. For instance, if one assumes $q/\sqrt N\to\alpha$ and
$p/\sqrt N\to\beta$, with $0<\alpha,\beta<\infty$, the same argument gives
\begin{equation}
  O^{(n)}_{p,q}(\pi)\longrightarrow
  \alpha^{s_r} \beta^{s_{\widetilde{r}}}\,,
\end{equation}
for invariant partitions. In particular, $\alpha=\beta=1$
ensures unit weight for every such partition.

The square-root scaling selects a regime in which all invariant partitions contribute finite, nonzero weights to the unnormalised spectral-trace moments. Other fixed-point scalings define equally valid ensembles, but can suppress some contributions or produce moments that grow with $N$. In the latter case, an appropriate rescaling of the observables is needed to obtain finite limiting statistics.

\section{Proof of the rank formula}\label{app:proof-of-the-rank}

\subsection{Setup}
The one-replica basis states on the temporal lattice that we use in Sec.~\ref{Sec-DR-circuits}  for the CE and TCE ensembles are
\begin{equation}\label{eq:temporal-basis}
\begin{aligned}
 &|x_1\cdots x_t\rangle,
 &&x_k\in\mathbb Z_{d^2},
 &&\text{for CE},\\
 &|i_1\cdots i_{2t}\rangle,
 &&i_k\in\mathbb Z_d,
 &&\text{for TCE},
\end{aligned}
\end{equation}
where $x_{\tau} = (i_{2\tau-1}, i_{2\tau}) \in \mathbb{Z}_d^{2}$ is a two-site cell index. The temporal symmetry group
$G_t^{\mathcal E}$ acts regularly on the position set
$\Omega_{t,1}^{\mathcal E}$, which contains $t$ positions for CE and $2t$ positions for TCE. To treat both cases in a unified framework,
we identify temporal positions with group elements through the bijection
\begin{equation}
 \phi:G_t^{\mathcal E}\longrightarrow\Omega_{t,1}^{\mathcal E},
 \qquad \phi(g)=g(1)
\end{equation}
in Eq.~\eqref{bijection-map} of Appendix A. 

We henceforth allow $G$ to be any finite group acting on itself regularly by left multiplication and write $D$ for the number of allowed values at each position. A one-replica configuration can be represented as a function $x:G\to\mathbb Z_D$, and the configuration space as a set of all possible functions $\mathcal X=(\mathbb Z_D)^G$. For instance for CE, we identify each temporal site $a\in\{1,\ldots,t\} $
with $c^{a-1}$, where $c$ generates $C_t$, and represent the configuration $(x_1,\ldots,x_t)$ by the function $x:C_t\to\mathbb Z_D$ defined by $x(c^{a-1})=x_a$.

The induced action of $G$ on configurations is then given by
\begin{equation}\label{eq:rank-group-action}
 (h\cdot x)(g)=x(h^{-1}g).
\end{equation}
Note that taking $(G,D)=(C_t,d^2)$ or $(D_t,d)$ recovers CE or TCE in Eq.\eqref{eq:temporal-basis} respectively.

On the multi-replica configuration $\boldsymbol x=(x_1,\ldots,x_n)\in\mathcal X^n$ the group $W_n=G^n\rtimes S_n$ acts as
\begin{equation}\label{eq:rank-wreath-action}
 ((g_1,\ldots,g_n),\sigma)\cdot\boldsymbol x
 =\bigl(g_1\cdot x_{\sigma^{-1}(1)},\ldots,
        g_n\cdot x_{\sigma^{-1}(n)}\bigr).
\end{equation}
while the corresponding action on $G\times[n]$ is given by
\begin{equation}
 ((g_1,\ldots,g_n),\sigma)\cdot(g,a)
 =(g_{\sigma(a)}g,\sigma(a)).
\end{equation}

The objective of this appendix is to determine explicitly the rank, $r_n(G,D)$, of the following set of states 
\begin{equation}
 \bigl\{|\widetilde{\pi}_H\rangle:H\leq W_n\bigr\}.
\end{equation}

The stabiliser of a multi-replica configuration $\boldsymbol{x}$ under the action of $W_n$ is defined as
\begin{equation}\label{eq:rank-stabilizer}
 \operatorname{Stab}_{W_n}(\boldsymbol x)
 =\{w\in W_n:w\cdot\boldsymbol x=\boldsymbol x\}.
\end{equation}
To separate configurations according to their full stabiliser we define exact-stabiliser states
\begin{equation}\label{exact-stab-state}
 |e_K\rangle
 =\sum_{\substack{\boldsymbol x\in\mathcal X^n\\
           \operatorname{Stab}_{W_n}(\boldsymbol x)=K}}
           |\boldsymbol x\rangle,
 \qquad K\leq W_n.
\end{equation}
If a permutation of $\mathcal X$ commutes with $G$, its diagonal action on $\mathcal X^n$ commutes with $W_n$ and thus does not change the stabiliser by acting on the configurations. Therefore its tensor power leaves $|e_K \rangle$ invariant: the property that we used to construct invariant states of the space transfer matrix of dual permutation circuits in Sec.~\ref{Sec-DR-circuits}.

Every multi-replica configuration has a unique stabiliser. Hence exact-stabiliser states associated with distinct subgroups have disjoint supports and are orthogonal. Some of these states may vanish because their subgroup is not realised as an exact stabiliser. However, those that are non-zero are linearly independent. The objective of this appendix is to determine explicitly the rank of the family of exact-stabiliser states
\begin{equation}\label{eq:rank-realized-stabilizers}
 r_n(G,D)
 =\bigl|\{K\leq W_n:|e_K\rangle\neq0\}\bigr|.
\end{equation}
Specialising this rank to the case of $(G,D) = (C_t, d^{2})$ and $(D_t,d)$ gives the $n$-th moment of the spectral trace in generic CE and TCE dual-permutation circuits, as discussed in Sec.~\ref{Sec-DR-circuits}.

\subsection{Exact-stabiliser states as orbits of $G$-symmetric permutations}

As in Eq.~\eqref{eq:sym-perm-main} in the main text, let $\operatorname{Sym}_{G}(\mathcal X)$ denote the group of permutations of the configuration space that commute with the action of $G$ 
\begin{equation}
\begin{aligned}
 \operatorname{Sym}_{G}(\mathcal X)
 := \bigl\{ \mathrm F\in\operatorname{Sym}(\mathcal X):
 \mathrm F(g\cdot x)=g\cdot \mathrm F(x) \\
 \ \text{for all }g\in G,\ x\in\mathcal X\bigr\}.
\end{aligned}
\end{equation}
Each such permutation acts diagonally on the replicas
\begin{equation}
 \mathrm F^{\times n}(\boldsymbol x)
 =\bigl(\mathrm F(x_1),\ldots, \mathrm F(x_n)\bigr).
\end{equation}
The following lemma identifies the supports of the nonzero exact-stabiliser states with the orbits of this action. Specialising this lemma to the cases of cyclic and dihedral groups gives Lemma~\ref{lm:main-lemma} in the main text. Note that this lemma is a multi-replica extension of Lemma 3 in Ref.~\cite{Castillo_Ramirez_2017}.

\begin{lemma}
\label{lm:main-lemma}
For two given configurations $\boldsymbol{x},\boldsymbol{y}\in \mathcal{X}$ these two facts are equivalent: 
\begin{itemize}
\item[a)] $\operatorname{Stab}_{W_n}(\boldsymbol{x})= \operatorname{Stab}_{W_n}(\boldsymbol{y})$. 
\item[b)] ${\exists\, \mathrm{F} \in \operatorname{Sym}_{G}(\mathcal{X})}$ such that 
    ${\mathrm{F}^{\times n}(\boldsymbol{x}) = \boldsymbol{y}}$.
\end{itemize}
\end{lemma}

\medskip
\noindent\textit{Proof.}
Since $\mathrm F^{\times n}$ is
invertible and $\mathrm F$ commutes with the action of $W_n$, $\boldsymbol x$ and $\mathrm F^{\times n}(\boldsymbol x)$ obviously have
the same stabilser.

Conversely, suppose that $\boldsymbol x$ and $\boldsymbol y$ have
the same stabiliser. We first show that, for all replica labels
$a,b$ and all $g\in G$,
\begin{equation}\label{eq:replica-transporter}
    g\cdot x_a=x_b
    \quad\Longleftrightarrow\quad
    g\cdot y_a=y_b.
\end{equation}
For $a=b$, this follows by considering the element of $W_n$ that
acts by $g$ on replica $a$ and trivially on all other replicas. If $g \cdot x_a = x_a$, such element would belong to the stabiliser of $\boldsymbol{x}$, and thus to the stabiliser of $\boldsymbol{y}$, which gives that $g \cdot y_a = y_a$.

For $a\neq b$, consider the element of $W_n$ that acts on replicas
$a$ and $b$ as
\[
    (x_a,x_b)\longmapsto
    (g^{-1}\cdot x_b,\,g\cdot x_a)
\]
and leaves invariant the remaining replicas. This element fixes $\boldsymbol x$
precisely when $g\cdot x_a=x_b$. Equality of the two stabilisers
therefore gives Eq.~\eqref{eq:replica-transporter}.

Let $\mathcal O_{\boldsymbol x}=\bigcup_{a=1}^n G\cdot x_a$ be the union of the $G$-orbits occupied by $\boldsymbol x$. Here we used the notation for the $G$-orbit
\begin{equation}\label{eq:notation-orbit}
    G \cdot x_{a} = \{ g\cdot x_a: \, g \in G \}.
\end{equation}
Defining $\mathcal O_{\boldsymbol y}$ in an analogous fashion, we introduce 
\begin{equation}
    \mathrm F_0:\mathcal O_{\boldsymbol x}\longrightarrow
        \mathcal O_{\boldsymbol y},
    \qquad
    \mathrm F_0(g\cdot x_a)=g\cdot y_a.
\end{equation}
Indeed, applying Eq.~\eqref{eq:replica-transporter} to $h^{-1}g$
gives
\begin{equation}
    g\cdot x_a=h\cdot x_b
    \quad\Longleftrightarrow\quad
    g\cdot y_a=h\cdot y_b,
\end{equation}
or in terms of the map $\mathrm F_0$
\begin{equation}
    g\cdot x_a=h\cdot x_b
    \quad\Longleftrightarrow\quad
    \mathrm F_0 ( g\cdot x_a ) = \mathrm F_0 ( h\cdot x_b ).
\end{equation}
Thus $\mathrm F_0$ is a well-defined injective map. It is surjective by construction and commutes with the action of $G$.

It remains to define $\mathrm F$ on the orbits outside
$\mathcal O_{\boldsymbol x}$. Fix an orbit type, that is, an
isomorphism class of $G$-orbits. Two orbits $\mathcal{O}$ and $\mathcal{O'}$ belong to the same class if there exists a bijection $\varphi : \mathcal{O} \rightarrow \mathcal{O}'$ such that it commutes with the $G$-action.
\begin{equation}\label{eq:iso-orbits}
    \varphi( g \cdot x) = g \cdot \varphi (x) \quad \forall x \in \mathcal{O}, \, \, \forall g \in G.
\end{equation}
Suppose that $\mathcal X$
contains $m$ orbits of some fixed type. If $k$ of such orbits occur in
$\mathcal O_{\boldsymbol x}$, then exactly $k$ occur in
$\mathcal O_{\boldsymbol y}$, since $\mathrm F_0$ maps each occupied orbit
bijectively onto its image. We may therefore pair
the $m-k$ remaining domain orbits with the $m-k$ remaining target
orbits. For each pair, choose a bijection of type \eqref{eq:iso-orbits}. Such bijection exists because the two orbits have the same type. Doing this for
every orbit type naturally extends $\mathrm F_0$ to a permutation
$\mathrm F\in\operatorname{Sym}_G(\mathcal X)$. By construction,
$\mathrm F(x_a)=y_a$ for every replica $a$, as required.
\hfill$\square$

As a consequence of this lemma, every nonzero $|e_K\rangle$ is a flat sum over a single $\text{Sym}_{G}(\mathcal{X})$-orbit. Equation~\eqref{eq:rank-realized-stabilizers}
therefore becomes
\begin{equation}\label{eq:rank-automorphism-orbits}
 r_n(G,D)=|\mathcal X^n/\text{Sym}_{G}(\mathcal{X})|,
\end{equation}
where the quotient denotes the set of orbits under the action of $\text{Sym}_{G}(\mathcal{X})$.

\subsection{Explicit action of $G$-symmetric permutations}

To count the number of orbits in Eq.~\eqref{eq:rank-automorphism-orbits}, we first describe an explicit action of $G$-symmetric permutations. To this end, we construct the following decomposition of the configuration space $\mathcal{X}$. For a one-replica configuration $x\in\mathcal X$ we denote its orbit under the action of $G$ as $G \cdot x$ (cf.\ Eq.~\eqref{eq:notation-orbit}) and its stabiliser as
\begin{equation}
G_x=\{g\in G:g\cdot x=x\}.
\end{equation}
If $G_x=H$, the map $gH\mapsto g\cdot x$ is a bijection from the left-coset space $G/H$ onto $G\cdot x$ that with the left action of $G$. Since
\begin{equation}
 G_{g\cdot x}=gG_xg^{-1},
\end{equation}
the orbit $G \cdot x$ determines a conjugacy class $[H]=\{gHg^{-1}:g\in G\}$ of stabilisers, independently of the representative element from the orbit. For each conjugacy class of subgroups, we define its orbit multiplicity by
\begin{equation}\label{eq:rank-multiplicity}
 M_{[H]}(D)=\bigl|\{\mathcal O\in\mathcal X/G:
 [G_x]=[H] \, \, \, \forall x\in\mathcal O\}\bigr|,
\end{equation}
where the dependence on the group has been left implicit. We derive an explicit expression for $M_{[H]}(D)$ in Sec.~\ref{sec:rankformulasub}. 

We denote by $\mathcal O_{[H],\alpha}$, with $\alpha \in 1, \ldots, M_{[H]}(D)$, the orbits in the conjugacy class $[H]$. Choosing one subgroup representative $H$ in each conjugacy class $[H]$ we also define a representative configuration $x_{H,\alpha}\in\mathcal O_{[H],\alpha}$ with stabiliser $H$: $G_{x_{H,\alpha}} = H$. 

Putting all together we can write the following decomposition for the configuration space $\mathcal{X}$
\begin{equation}\label{eq:rank-X-decomposition}
 \mathcal X
 =\bigsqcup_{[H]}\bigsqcup_{\alpha=1}^{M_{[H]}(D)}G\cdot x_{H,\alpha}.
\end{equation}

Any $G$-symmetric permutation $\mathrm F \in \text{Sym}_{G}(\mathcal{X})$ has the following properties
\begin{equation}
    \mathrm F(G\cdot x)=G\cdot \mathrm F(x), \quad G_{ \mathrm F(x)}=G_x, \quad \forall x \in \mathcal{X}.
\end{equation}
Thus $\mathrm F$ permutes the orbits $\mathcal{O}_{[H],\alpha}$ within each $[H]$. We can write explicitly the action of $\mathrm F$ on the representatives $x_{H,\alpha}$ as
\begin{equation}\label{F-on-representative}
 \mathrm F(x_{H,\alpha})
 =k_{H,\alpha}\cdot x_{H,\sigma_H(\alpha)},
\end{equation}
where $\sigma_{H} \in S_{M_{[H]}}$ is some permutation and the element $k_{H,\alpha} \in G$ is constrained by the preservation of stabilizer:
\begin{equation}
 H=G_{F(x_{H,\alpha})}
 =k_{H,\alpha}Hk_{H,\alpha}^{-1}.
\end{equation}
The last condition forces $k_{H,\alpha}$ to belong to the normalizer of $H$
\begin{equation}
    N_{G}(H) = \{ k \in G: \, \, k^{-1}Hk = H \}.
\end{equation}
Since, additionally, any change $k_{H,\alpha} \rightarrow k_{H, \alpha} h$ $\forall h \in H$ would lead to the same transformation in Eq.~\eqref{F-on-representative}, the elements $k_{H ,\alpha}$ should belong to $N_{G}(H)/H$. Finally, $G$-symmetry of the permutation $\mathrm F$ fixes its action on arbitrary element as
\begin{equation}\label{eq:action-of-F}
\begin{aligned}
 \mathrm F(g\cdot x_{H,\alpha})
 =gk_{H,\alpha}\cdot x_{H,\sigma_H(\alpha)}, \\
  k_{H,\alpha}\in N_G(H)/H, \, \, \sigma_H \in S_{M_{[H]}}.
\end{aligned}
\end{equation}
This description provides the main ingredient for counting the
orbits in Eq.~\eqref{eq:rank-automorphism-orbits}. Eq.~\eqref{eq:action-of-F} is equivalent to the Theorem 3 of \cite{Castillo_Ramirez_2017}.

\subsection{Count of $\text{Sym}_{G}(\mathcal{X})$-orbits and the rank formula}
\label{sec:rankformulasub}

Each multi-replica configuration $\boldsymbol x\in\mathcal X^n$ determines a partition
$\rho\in\Pi_n$ of the replica labels by
\begin{equation}
 a\sim_\rho b\quad\Longleftrightarrow\quad G\cdot x_a=G\cdot x_b.
\end{equation}
Each block $B\in\rho$ thus corresponds to one occupied $G$-orbit.
Let $\mathcal S_G=\{[H]:H\le G\}$ be the set of conjugacy classes of
subgroups of $G$. Thus, the multi-replica configuration $\boldsymbol{x} = (x_1, \cdots ,x_n)$ also determines a map $\eta:\rho\to\mathcal S_G$ between blocks of partition $\rho$ and conjugacy classes of subgroups via
\begin{equation}
     \eta(B)=[G_{x_a}] \quad \text{for any } a \in B.
\end{equation}
This is well defined because stabilisers within a single $G$-orbit are conjugate. Every $\mathrm F\in \text{Sym}_{G}(\mathcal{X})$ maps distinct $G$-orbits bijectively onto distinct orbits of the same type. Hence both $\rho$ and $\eta$ are constant on each $\text{Sym}_{G}(\mathcal{X})$-orbit. Thus, we can count the orbits for fixed $(\rho,\eta)$ and then sum over.

Let us fix a class $[H]$ and denote $M_{[H]}(D)$ by $M$. First suppose that exactly one block $B$ in $\rho$ belongs to this conjugacy class, i.e. $\eta^{-1}([H]) = B$. Its replica configurations can have only the following form
\begin{equation}\label{block-configuration}
 \boldsymbol x_B=(g_a\cdot x_{H,\alpha})_{a\in B},
 \qquad 1\le\alpha\le M,\quad g_a \in G/H.
\end{equation}
Denoting by $q_H=[G:H]=|G|/|H|$ the number of cosets, we have that, in total, there are $M q_H^{|B|}$ such configurations. Under the action of $F$ in Eq.~\eqref{eq:action-of-F}, the copy label becomes $\sigma_H(\alpha)$ and each coset $g_a$ becomes $g_a k_{H,\alpha}$. Within a given $\sigma_H(\alpha)$, there are $p_H = [N_G(H):H]$ choices for the element $k_{H,\alpha} \in N_{G}(H)/H$.
Each orbit of block configurations therefore has size $M p_H$, giving
\begin{equation}\label{eq:counting-one-block}
 \frac{M q_H^{|B|}}{M p_H}=\frac{q_H^{|B|}}{p_H}
\end{equation}
distinct orbits for this block.

Now suppose $B_1,\ldots,B_m \in \rho$ all have type $[H]$. Distinct blocks occupy
distinct orbits by the definition of $\rho$, so such configurations exist only if
\begin{equation}\label{constraint}
 m=|\eta^{-1}([H])|\le M_{[H]}(D).
\end{equation}
When this condition holds, the $m$ blocks admit
\be
M^{\underline{m}}=\frac{M!}{(M-m)!},
\ee
injective assignments to orbits $\mathcal{O}_{[H],\alpha}$, giving a total number of possible configurations equal to
\be
M^{\underline{m} } \prod_{i=1}^{m} q_H^{|B_i|}. 
\ee 
A single permutation $\sigma_H$ can map any assignment of $G$-orbits to any other, while within each block the element $k_{H,\alpha}$ can be chosen independently. Therefore, each orbit of configurations on those blocks has size $M^{\underline{m}} p_H^{m}$. Dividing the total number of admissible configurations by the size of one orbit gives
\begin{equation}
 \frac{M^{\underline{m}}\prod_{i=1}^{m}q_H^{|B_i|}}{ M^{\underline{m}} p_H^m}
 =\prod_{i=1}^{m}\frac{q_H^{|B_i|}}{p_H}.
\end{equation}
Since for blocks that correspond to different subgroup conjugacy classes the $G$-invariant permutation can be chosen independently, the total number of $\text{Sym}_{G}(\mathcal{X})$-orbits with a given $(\rho,\eta)$ is given simply by a product of factors in Eq. \eqref{eq:counting-one-block}. For each block, let $H_B$ be a representative of $\eta(B)=[H_B]$.
Both $q_{H_B}=[G:H_B]$ and $p_{H_B}=[N_G(H_B):H_B]$ are independent
of this choice. Summing over the admissible assignments $\eta$ and replica
partitions $\rho$ finally yields 
\begin{equation}\label{eq:rank-counting-formula}
 \displaystyle
 r_n(G,D)=\sum_{\rho\in\Pi_n}
 \!\!\!\!\! \sum_{\substack{\eta:\rho\to\mathcal S_G\\
 |\eta^{-1}([H])|\le M_{[H]}(D)\ \forall[H]\in\mathcal S_G}}
\!\!\!\!\! \prod_{B\in\rho}\frac{q_{H_B}^{|B|}}{p_{H_B}}.
\end{equation}
To make this formula explicit we need to count the orbit multiplicity for each conjugacy class in Eq.~\eqref{eq:rank-multiplicity}. Let $n_{K}(D)$ be the number of configurations with exact stabiliser $K$. For any orbit with the conjugacy class $[H]$ such that $K \in [H]$, one can find a configuration $x$ with $G_{x} = K$. Acting on such configuration with elements from $N_{G}(K)/K$ preserves the stabiliser and, in total, gives $[N_G(K):K]$ configurations with stabiliser $K$ that belong to a chosen orbit. Thus, $n_{K}$ with $K \in [H]$ can be expressed as
\begin{equation}\label{eq:nk-mh}
    n_{K}(D) = [N_{G}(K):K] \cdot M_{[H]}(D).
\end{equation}

At the same time, the configuration fixed by subgroup $H \leq G$ satisfies
\begin{equation}
    x(hg) = x(g) \quad \forall h\in H,\,\,g\in G,
\end{equation}
and thus has the same value on the cosets $Hg$. Since there are $[G:H]$ cosets to which one can associate $D$ different values, there are $D^{[G:H]}$ such configurations. This gives 
\begin{equation}\label{eq:nk-d}
    D^{[G:H]} = \sum_{K \geq H} n_{K}(D).
\end{equation}
Combining Eq. \eqref{eq:nk-mh} and Eq. \eqref{eq:nk-d} we find an explicit form for the function $M_{[H]}(D)$, i.e., 
\begin{equation}\label{eq:mh-final}
    M_{[H]}(D) = \frac{1}{[N_{G}(H):H]} \sum_{K\geq H} \mu(H,K) D^{[G:K]},
\end{equation}
where $\mu(H,K)$ is the subgroup Möbius function that is defined recursively via
\begin{equation}\label{eq:rank-mobius-definition}
 \mu(K,K)=1,
 \qquad
 \sum_{K\leq J\leq H}\mu(K,J)
 =\delta_{K,H}.
\end{equation}
Equations \eqref{eq:rank-counting-formula} and \eqref{eq:mh-final} represent the final closed formula for the rank of the family of exact-stabiliser states \eqref{eq:rank-automorphism-orbits}.

The rank formula simplifies for one replica ($n=1$). Indeed, in this case the only partition is $\rho = \{ 1 \}$ while the orbit multiplicity $M_{[H]}(D)\geq 1$ for $D\geq2$.  This leads to
\begin{equation}\label{rank-1replica}
\begin{aligned}
    r_{1}(G,D) &= \sum_{[H]\in \mathcal{S}_G} [G:N_{G}(H)] = \\ 
                      &= \sum_{H \leq G} 1 = |\{ H: \, H \leq G \}| \quad \text{for } D \geq 2,
\end{aligned}
\end{equation}
where we rewrote the sum over all possible subgroups using the fact that the summand is equal to the number of elements in the conjugacy class $[H]$
\begin{equation}
    |\{gHg^{-1}: g \in G\}| = [G:N_G(H)].
\end{equation}
Eq. \eqref{rank-1replica} proves that the invariant vectors constructed in Sec.~\ref{invariant-vectors-1replica} are indeed linearly independent, and thus leads to Eq.~\eqref{eq:asyCE}.

Another simplification is found when considering large values of $D$. In this case $M_{[H]}(D) \sim D^{[G:H]}$ exceeds any finite value of $n$. This means that any assignment of subgroup classes is allowed in Eq.~\eqref{eq:rank-counting-formula}. Then, employing the identity 
\begin{equation}
\begin{aligned}
    \sum_{[H]} \frac{q^{k}_{H}}{p_H} &= \sum_{[H]} [G:N_{G}(H)] [G:H]^{k-1} = \\
     &=\sum_{H \leq G} [G:H]^{k-1}, 
\end{aligned}
\end{equation}
one can rewrite the rank formula as
\begin{equation}
    r_n(G,\infty) = \sum_{\rho \in \Pi_{n}} \prod_{B \in \rho} a_{|B|}(G),
\end{equation}
with 
\be
a_k (G) = \sum_{H \leq  G} [G:H]^{k-1}.
\ee
This expression coincides with the $n$-th moment of the spectral trace in ensembles of random permutations (cf.\ Eq.~\eqref{eq:Kn_subgroup_formula}).

Finally, let us define the generating function for ranks $r_n$ as (with $r_0=1$)
\begin{equation}
    \mathcal{R}_{G,D}(z) = \sum_{n=1}^{\infty} r_{n}(G,D) \frac{z^{n}}{n!}.
\end{equation}
Using the rank formula in Eq.~\eqref{eq:rank-counting-formula} the generating function can be expressed as
\begin{equation}\label{rank-generating-function}
    \mathcal{R}_{G,D}(z) = \prod_{[H] \in \mathcal{S}_G} E_{M_{[H]}(D)} \left( \frac{e^{q_H z}-1}{p_H} \right)
\end{equation}
where 
\be
E_M(x) = \sum_{m=0}^{M} \frac{x^{m}}{m!}
\ee 
is the truncated exponential series. Specifying the last formula for the case of $(G,D) = (C_t, d^2)$ and $(G,D) = (D_t, d)$ leads to Eq.~\eqref{eq:rank-CE} of the main text.

\section{The  properties of the DR rule with $\mathbb{Z}_3$ symmetry}
\label{Z3App}

\subsection{Construction of the $\mathbb{Z}_3$ conserved charge}

In this appendix we demonstrate the existence of a non-trivial non-local charge for the cellular automata in the class represented by the gate $048561723$ (cf.~Tab.~\ref{tab:q=3}). We consider first the 1-body averaged conventional transfer matrix constructed in terms of gates of the class of interest arranged in a brickwork fashion. To construct a non-trivial charge $Q$, we recall the properties of the gate and how it acts on flat superpositions of computational basis states. Given the invariance of the latter under 1-body disorder, we can search for $Q$ as a superposition of products of identities and projectors to this ``flat state''. Denoting by $F$ the local projector to the flat state we have 
\begin{equation}
  F=\frac{1}{3} \begin{bmatrix} 1&1&1\\ 1&1&1 \\ 1&1&1 \end{bmatrix},\qquad
    I=\begin{bmatrix} 1&0&0 \\ 0&1&0 \\ 0&0&1 \end{bmatrix}\,,
\end{equation}
we can immediately say that the trivial operator and the product of projectors to the global flat state,
\begin{equation}
  Q_0=1,\qquad Q_{L}=F_1 F_2\cdots F_{L},
\end{equation}
are both preserved by the (disordered) time-evolution.

To ascertain whether there exists any other operator $Q$ with this property, we define the reduced time-evolution operator by  identifying the states $\ket{0}$ and $\ket{1}$ with the identity and projector to flat state, respectively
\begin{equation}
\label{StOp}
  I \mapsto \sqrt{3} \ket{0},\qquad F\mapsto \ket{1},
\end{equation}
and we introduce the $4\times 4$ gate that implements the action of the original gate on a superposition of $I$ and $F$, followed by the projection to the space spanned by $I$ and $F$, namely
\begin{equation}
P=\Pi_{I,F} U_{\text{F}^{\mathbb{Z}_3}} \,\Pi_{I,F}=\begin{bmatrix}
    1& \frac{\sqrt{3}}{2} & \frac{\sqrt{3}}{2} & 0\\
    0& -\frac{1}{2} & -\frac{1}{2} & 0\\
    0& -\frac{1}{2} & -\frac{1}{2} & 0\\
    0& \frac{\sqrt{3}}{2} & \frac{\sqrt{3}}{2} & 1
  \end{bmatrix}.
\label{ProjectedPermutation}
\end{equation}
It is sufficient to focus on this subspace, since the corresponding states are certainly invariant under 1-body disorder. With this simplification the construction of a conserved charge reduces the problem of finding conserved operators on $L$ qutrits to a problem of finding conserved states on a chain of $L$ qubits: that is, states invariant under the following transfer matrix 
\begin{equation}\label{Z3-conv-transfer}
    \mathbb{T}^{\mathcal{E}}_1(L) = \\ \mathcal{P}_{\text{e}}\mathcal{P}_{\text{0}}
\end{equation}
with
\begin{equation}
   \mathcal{P}_{\text{e}} = \prod_{k=1}^{L/2} P_{2k, 2k+1} \quad \text{and} \quad 
   \mathcal{P}_{\text{o}} = \prod_{k=1}^{t} P_{2k-1, 2k}\,.
\end{equation}

We observe that the local gate fulfils the following property
\begin{equation}
  P
  \begin{bmatrix}
    1 \\ \mathrm{e}^{\ri\varphi} 
  \end{bmatrix}^{\otimes 2}
  = - \mathrm{e}^{2 \ri\varphi}
  \begin{bmatrix}
    1 \\ \mathrm{e}^{-\ri\varphi}
  \end{bmatrix}^{\otimes 2},\qquad
  \text{with } \varphi=\pm \frac{5\pi}{6},
\end{equation}
which immediately implies that the states \begin{equation}
  \ket{Q_{\pm}}=\begin{bmatrix} 1 \\ \mathrm{e}^{\pm \ri\frac{5 \pi}{6}} \end{bmatrix}^{\otimes L},
\end{equation}
are invariant under $\mathbb{T}^{\mathcal{E}}_1(L)$.
Based on this observation and state-operator correspondence in Eq.~\eqref{StOp}, we can immediately construct the charge that commutes with $\mathbb{T}^{\mathcal{E}}_1(L)$ as
\begin{equation}\begin{split}
Q_{\pm}&=\bigotimes_{j=1}^{L}q_{\pm,j}=\bigotimes_{j=1}^{L} \left(I_j+\mathrm{e}^{\pm \ri\frac{5\pi}{6}}\sqrt{3} F_j \right)\\
&=\bigotimes_{j=1}^{L} \left(I_j-F_j+ \omega^{\pm 1}F_j \right)\quad \text{with}\quad \omega=e^{\ri2\pi/3}\,.
\end{split}
\end{equation}
A crucial property of the above operators is
\begin{equation}
Q_{\pm}^3=\mathrm{id}\,,
\end{equation}
that is they can be interpreted as a $\mathbb{Z}_3$ symmetry of the system.

Finally, we show that the same charge (defined on the time lattice) also commutes with the space transfer matrix: both with a particular realisation and the disorder-averaged one. To see this, we can note that the dual gate $\tilde{U}_{\text{F}^{\mathbb{Z}_3}}$ acts as $U_{\text{F}^{\mathbb{Z}_3}}$ on the restricted subspace spanned by $|0\rangle$ and $|F\rangle$, namely
\begin{equation}
  \Pi_{I,F} \tilde{U}_{\text{F}^{\mathbb{Z}_3}} \,\Pi_{I,F}=P
\end{equation}
with $P$ defined in Eq.~\eqref{ProjectedPermutation}. Therefore, defining 
\begin{equation}
\tilde{Q}_{\pm}=\bigotimes_{j=1}^{2t}\tilde{q}_{\pm,j}=\bigotimes_{j=1}^{2t} \left(\tilde{I}_j+\mathrm{e}^{\pm \ri\frac{5\pi}{6}}\sqrt{3} \tilde{F}_j \right)
\end{equation}
we have 
\begin{equation}
  \left[\widetilde{\mathcal{U}}^{\mathbb{Z}_3\text{CE}}_j, \tilde{Q}_\pm\right]=0\,,\quad \left[\mathbb{T}_1^{\mathbb{Z}_3\text{CE}}(t), \tilde{Q}_\pm\right]=0. 
\end{equation}

\subsection{Linear independence of the $\mathbb Z_3$-orbit
of $|\times\rangle$}
\label{lin-indep}

Here we show that, for every $t\geq2$, the three vectors
\begin{equation}
  |\times\rangle,\qquad Q|\times\rangle,\qquad
  Q^2|\times\rangle
\end{equation}
where 
\begin{equation}
  |\times\rangle
  =\sum_{i,j=1}^{3}|i,j,i,j,\ldots,i,j\rangle,
\end{equation}
are linearly independent. For brevity, we write $Q=\tilde Q_+$ and
\begin{equation}
  Q=q^{\otimes2t},
  \qquad q=I-F+\omega F,
  \qquad \omega=\mathrm e^{2\pi\mathrm i/3},
\end{equation}
suppressing the temporal labels on the local operators.

Since $Q^3=I$, its spectral projectors are
\begin{equation}
  \Pi_r=\frac13\sum_{s=0}^{2}\omega^{-rs}Q^s,
  \qquad r=0,1,2,
\end{equation}
with $Q\Pi_r=\omega^r\Pi_r$.
It suffices to show that $|\times\rangle$ has a nonzero
component in each of these three eigenspaces.
Indeed, applying $\Pi_r$ to a linear relation among the
three vectors gives
\begin{equation}
  (\alpha_0+\alpha_1\omega^r+\alpha_2\omega^{2r})
  \Pi_r|\times\rangle=0.
\end{equation}
If all three projected vectors are nonzero, the polynomial
$\alpha_0+\alpha_1z+\alpha_2z^2$ vanishes at all three
distinct cube roots of unity, so all its coefficients vanish.

To establish these nonzero components, consider
\begin{equation}
  c_r=\langle\mathbf1|\Pi_r|\times\rangle,
  \qquad
  \langle\mathbf1|=\langle1,1,\ldots,1|.
\end{equation}
Since $F^2=F$ and $F_{ij}=1/3$, we have
\begin{equation}
  (q^s)_{ij}
  =\delta_{ij}+\frac{\omega^s-1}{3}.
\end{equation}
Writing
\begin{equation}
  a_s=\frac{2+\omega^s}{3},
  \qquad b_s=\frac{\omega^s-1}{3},
\end{equation}
the tensor-product structure and the definition of the
comb vector give
\begin{equation}
  X_s:=\langle\mathbf1|Q^s|\times\rangle
  =\left(\sum_{p=1}^{3}(q^s)_{1p}^{\,t}\right)^2
  =(a_s^t+2b_s^t)^2.
\end{equation}
Here $X_0=1$ and $X_2=\overline{X_1}$, hence
\begin{equation}
\begin{aligned}
  c_r
  &=\frac13\left(1+\omega^{-r}X_1+\omega^{-2r}X_2\right)\\
  &=\frac13\left[1+2\operatorname{Re}(\omega^{-r}X_1)\right].
  \label{Cr}
\end{aligned}
\end{equation}

For $t\geq3$, the identities
$|a_1|=|b_1|=1/\sqrt3$ imply
\begin{equation}
  |X_1|
  \leq\left(|a_1|^t+2|b_1|^t\right)^2
  =3^{2-t}\leq\frac13.
\end{equation}
For $t=2$, direct evaluation gives
\begin{equation}
  X_1=\left(\frac{2+\omega^2}{3}\right)^2,
  \qquad |X_1|=\frac13.
\end{equation}
Thus, for every $t\geq2$ and every $r=0,1,2$
\begin{equation}
  c_r\geq\frac{1-2|X_1|}{3}\geq\frac19>0.
\end{equation}
All three spectral components are therefore nonzero,
which proves the linear independence.

\bibliography{references}
\end{document}